\def\llncs{0}
\def\fullpage{1}
\def\anonymous{0}
\def\draft{1}
\def\submission{0}
\def\fullversion{1}

\ifnum\submission=1
\def\llncs{1}
\def\draft{1}
\def\anonymous{0}
\fi

\ifnum\llncs=1
    \documentclass{llncs}
\else
    \documentclass[letterpaper,hmargin=1.05in,vmargin=1.05in]{article}
    \ifnum\fullpage=1
    \usepackage{fullpage}
    \fi
\fi

\usepackage{verbatim}
\usepackage{authblk}
\usepackage{graphicx} 
\usepackage{physics} 
\usepackage{xcolor} 
\usepackage{amsmath}
\usepackage{amssymb}
\usepackage{mathtools}

\usepackage{amsthm}
\usepackage{enumitem} 
\usepackage{dsfont}
\usepackage[colorlinks=true,linkcolor=magenta,citecolor=blue,pagebackref=true]{hyperref}
\usepackage{dashbox}
\usepackage{fancybox,framed}
\usepackage[skins]{tcolorbox}
\usepackage{subcaption}
\usepackage{relsize}
\usepackage{comment} 
\usepackage[capitalise,nameinlink]{cleveref}
\usepackage{tikz}
\usetikzlibrary{shadings}

\ifnum\draft=1
\newcommand{\minki}[1]{\textcolor{blue}{$\langle\langle$Minki: #1$\rangle\rangle$}}
\newcommand{\keita}[1]{\textcolor{red}{$\langle\langle$Keita: #1$\rangle\rangle$}}
\newcommand{\mor}[1]{\textcolor{red}{$\langle\langle$Tomoyuki: #1$\rangle\rangle$}}
\newcommand{\barak}[1]{\textcolor{red}{$\langle\langle$Barak: #1$\rangle\rangle$}}
\else
\newcommand{\minki}[1]{}
\newcommand{\keita}[1]{}
\newcommand{\mor}[1]{}
\newcommand{\barak}[1]{}
\fi

\ifnum\llncs=0
	\newtheorem{theorem}{Theorem}[section]
	\newtheorem{lemma}[theorem]{Lemma}
	\newtheorem{corollary}[theorem]{Corollary}
	\newtheorem{proposition}[theorem]{Proposition}
	\newtheorem{definition}[theorem]{Definition}
	
	\newtheorem{candidate}{Candidate}
    
    \newtheorem{algorithm}{Algorithm}

	\theoremstyle{remark}
	\newtheorem{claim}[theorem]{Claim}
	\newtheorem{remark}[theorem]{Remark}

	\newtheorem{conjecture}[theorem]{Conjecture}
\else
	\newtheorem{candidate}{Candidate}
\fi

\ifnum\llncs=1
    
\fi

\newcommand{\N}{\mathbb{N}}

\newcommand{\eps}{\varepsilon}

\newcommand{\eqdef}{\vcentcolon=}

\renewcommand{\epsilon}{\varepsilon}
\newcommand{\poly}{\mathsf{poly}}

\DeclareMathOperator*{\Exp}{\mathbb{E}}

\newcommand{\negl}{\mathsf{negl}}

\newcommand{\keygen}{\mathsf{KeyGen}}
\newcommand{\gen}{\mathsf{Gen}}

\newcommand{\PSPACE}{\mathbf{PSPACE}}

\newcommand{\bit}{\{0,1\}}

\newcommand{\Tom}{\mathtt{Tom}}

\newcommand{\rA}{{\mathbf{A}}}
\newcommand{\rB}{{\mathbf{B}}}

\newcommand{\rX}{{\mathbf{X}}}
\newcommand{\rY}{{\mathbf{Y}}}

\newcommand{\cA}{{\mathcal{A}}}

\newcommand{\Ric}{\mathbf{Ric}}

\newcommand{\KeyGen}{\mathsf{KeyGen}}
\newcommand{\Enc}{\mathsf{Enc}}
\newcommand{\Dec}{\mathsf{Dec}}
\newcommand{\Tag}{\mathsf{Tag}}
\newcommand{\Ver}{\mathsf{Ver}}
\newcommand{\StateGen}{\mathsf{StateGen}}
\newcommand{\Samp}{\mathsf{Samp}}
\newcommand{\sk}{\mathsf{sk}}
\newcommand{\sigk}{\mathsf{sigk}}
\newcommand{\ct}{\mathsf{ct}}
\newcommand{\st}{\mathsf{st}}
\newcommand{\ans}{\mathsf{ans}}
\newcommand{\puzzle}{\mathsf{puzz}}
\newcommand{\secp}{\lambda}

\newcommand{\U}{\mathbb{U}}

\ifnum\llncs=1
    
    \spnewtheorem{claim}{Claim}{\bfseries}{\itshape}
    \numberwithin{claim}{section}
    \Crefname{claim}{Claim}{Claims}
\fi

\title{Quantum Cryptography without Entanglement}
\date{}

\ifnum\llncs=1
    \ifnum\anonymous=1
        \author{}
        \institute{}
    \else
        \author{
        Minki Hhan\inst{1} \and
        Tomoyuki Morimae
        \inst{2}
        \and
        Keita Xagawa\inst{3}
        }
        \institute{
        School of Computing, KAIST, Korea\\\email{minkihhan@kaist.ac.kr} 
        \and
        Yukawa Institute for Theoretical Physics, Kyoto University, Japan\\\email{tomoyuki.morimae@yukawa.kyoto-u.ac.jp}
                \and
        Technology Innovation Institute, UAE\\\email{keita.xagawa@tii.ae}
        }
    \fi
\else
    \ifnum\anonymous=1
    \author{}
    \else
    \author[1]{Minki Hhan}
    \author[2]{Tomoyuki Morimae}
    \author[3]{Keita Xagawa}
    \affil[1]{{\small School of Computing, KAIST, Korea}
    \authorcr{\small minkihhan@kaist.ac.kr}}
    \affil[2]{{\small Yukawa Institute for Theoretical Physics, Kyoto University, Japan}
    \authorcr{\small tomoyuki.morimae@yukawa.kyoto-u.ac.jp}}
    \affil[3]{{\small Technology Innovation Institute} 
    \authorcr{\small keita.xagawa@tii.ae}}
    
    \fi
\fi

\begin{document}

\maketitle

\begin{abstract}
One-way functions (OWFs) constitute the minimal assumption in classical cryptography, whereas
this is not necessarily the case in quantum cryptography. 
Pseudorandom unitaries (PRUs) and pseudorandom function-like state generators (PRFSGs) could exist even if OWFs do not, yet enable many applications
including IND-CPA SKE, EUF-CMA MACs, private-key quantum money, non-interactive bit commitments, and multiparty computations.
However, 
Haar random states are typically highly-entangled,
and therefore these quantum cryptographic applications inherently require the manipulation of highly-entangled states,
which poses significant experimental challenges.
This raises a natural question:
Can we realize quantum cryptography without OWFs and without entanglement?   

In this paper, we answer the question in the affirmative.
\begin{enumerate}[nosep]
\item 
We introduce new quantum cryptographic primitives,
which we call
\emph{product pseudorandom unitary functions} ($\otimes$PRUFs)
and 
\emph{product pseudorandom unitaries} ($\otimes$PRUs).  
$\otimes$PRUFs imply $\otimes$PRUs.  
$\otimes$PRUs are a ``tensor-product version'' of PRUs:
A $\otimes$PRU is a family 
of tensor products of single-qubit unitaries such that
they are computationally indistinguishable from a tensor product of single-qubit Haar random unitaries.
(Quantum-accessible) $\otimes$PRUFs are a ``function version'' of $\otimes$PRUs, where
a superposition of bit strings $x$ is taken as an additional input,
and different unitaries are generated for each $x$.
\item 
We show that $\otimes$PRUFs are weaker than quantum-computable PRGs:
We show that
if quantum-computable PRGs exist, then
$\otimes$PRUFs exist.
On the other hand, we show a unitary oracle relative to which $\otimes$PRUFs exist but 
quantum-computable PRGs even allowing negligible errors do not. 
\item We also show that $\otimes$PRUFs are stronger than PRFSGs: We show that if $\otimes$PRUFs exist, then quantum-accessible PRFSGs exist. On the other hand, Kretschmer showed a unitary oracle relative to which PRUs (thereby PRFSGs) exist but ${\sf QMA=BQP}$ so that $\otimes$PRUFs are broken by tomography.
\item
We also define another new primitive, which we call
\emph{product pseudorandom unitary expanders} ($\otimes$PRUEs), which can be considered as a ``unitary version'' of PRGs.
A $\otimes$PRUE takes oracle accesses to $n$ single-qubit unitaries as input, and outputs oracle accesses
to $m$ single-qubit unitaries, where $m>n$, such that these $m$ unitaries are computationally indistinguishable from Haar random unitaries.
We show that classical-accessible $\otimes$PRUFs, only allowing a classical input bit string $x$, can be constructed from $\otimes$PRUs and $\otimes$PRUEs.
\item 
From (classical-accessible) $\otimes$PRUFs or $\otimes$PRUs,
we construct several applications including IND-CPA SKE, one-time SKE, and EUF-CMA MACs.
There, quantum ciphertexts and quantum tags are products of single-qubit states, and therefore they are entanglement-free.
Through efficient tomography, we even obtain classical ciphertexts and tags.
We also show that efficiently-verifiable one-way puzzles (EV-OWPuzzs) are a lower bound of $\otimes$PRUs and $\otimes$PRUFs.
\item 
Finally, we present several candidate constructions and cryptanalysis for $\otimes$PRUs, $\otimes$PRUFs, and $\otimes$PRUEs.
\end{enumerate}
 \end{abstract}
 \ifnum\llncs=1
 \fi

 \ifnum\submission=1
 \else
     \clearpage
     \newpage
     \setcounter{tocdepth}{2}
     \tableofcontents
     \newpage
 \fi

\section{Introduction}

One-way functions (OWFs) constitute the minimal assumption in classical cryptography~\cite{FOCS:ImpLub89}. 
Almost all cryptographic primitives imply OWFs, and OWFs are existentially equivalent to
many fundamental primitives including pseudorandom generators (PRGs), pseudorandom functions (PRFs),
secret-key encryption (SKE),
message authentication codes (MAC), 
and commitments.

In contrast, in quantum cryptography, 
OWFs are not necessarily the minimal assumption~\cite{TQC:Kre21,C:MorYam22,C:AnaQiaYue22}.
There could be a world, so-called \emph{Microcrypt}, where (quantumly-secure) OWFs do not exist, but
quantum analogues of OWFs, PRGs, and PRFs exist~\cite{TQC:Kre21,STOC:KreQiaTal25,STOC:LomMaWri24}.
These quantum analogues imply many applications including
SKE~\cite{C:AnaQiaYue22}, MAC~\cite{C:AnaQiaYue22}, 
commitments~\cite{C:MorYam22,C:AnaQiaYue22}, digital signatures~\cite{C:MorYam22},
multiparty computations~\cite{C:MorYam22,C:AnaQiaYue22}, 
and private-key quantum money~\cite{C:JiLiuSon18}.

However, many central primitives in Microcrypt require highly-entangled states.
For example, a pseudorandom unitary (PRU)~\cite{C:JiLiuSon18},
which is a quantum analogue of PRFs,
is a family $\{U_k\}_k$ of unitaries implementable in quantum polynomial-time (QPT) 
that are computationally indistinguishable from Haar random unitaries.
A pseudorandom state generator (PRSG)~\cite{C:JiLiuSon18},
which is a quantum analogue of PRGs,
is a QPT algorithm that takes a classical key as input and outputs a quantum state that is computationally indistinguishable from
Haar random states.
Because Haar random states are typically highly-entangled~\cite{highentanglement},
these primitives inherently require the manipulation of highly-entangled states.

Manipulating highly-entangled states is experimentally challenging, and therefore we have the following natural question:
\begin{center}
\emph{Can we realize quantum cryptography without 
OWFs and without 
entanglement?}    
\end{center}

\subsection{Our Results}
In this paper, we answer the question affirmatively.
Our contributions are summarized as follows.
(See also \cref{fig:graph}.)
\begin{enumerate}
\item 
We introduce new quantum cryptographic primitives,
which we call
\emph{product pseudorandom unitary functions} ($\otimes$PRUFs)
and 
\emph{product pseudorandom unitaries} ($\otimes$PRUs).  
$\otimes$PRUFs imply $\otimes$PRUs.  
As we will explain later, they are ``tensor-product versions'' of PRUs,
and therefore free from entanglement.
\item
We also define another primitive, which we call
\emph{product pseudorandom unitary expanders} ($\otimes$PRUEs). 
They can be considered as a ``unitary version'' of PRGs.
We show that classical-accessible\footnote{The notions of classical-accessible and quantum-accessible are formally explained later. In this paper, $\otimes$PRUFs are quantum-accessible by default.} $\otimes$PRUFs can be constructed from $\otimes$PRUs and $\otimes$PRUEs.
\item 
From classical-accessible $\otimes$PRUFs or $\otimes$PRUs,
we construct several applications including IND-CPA SKE, one-time SKE, and EUF-CMA MACs.\footnote{In our MACs, the
message length is fixed.} There, quantum ciphertexts and quantum tags are product states, and therefore free from entanglement.
Because the tomography of a single-qubit state can be done efficiently, we even obtain classical ciphertexts and tags. 
From this, we construct efficiently-verifiable one-way puzzles (EV-OWPuzzs), and therefore EV-OWPuzzs are a lower bound of $\otimes$PRUs and $\otimes$PRUFs.
\item 
We show that
if quantum-computable PRGs (QPRGs) exist, then
quantum-accessible $\otimes$PRUFs exist.
Here, a QPRG is a pseudorandom generator (PRG) but the evaluation algorithm is quantum polynomial-time.
Because quantum-computable OWFs (QOWFs) imply QPRGs,
this also means that $\otimes$PRUFs can be constructed from QOWFs.
\item
We also show that the converse does not hold:
there is a unitary oracle relative to which $\otimes$PRUFs exist but QPRGs even allowing negligible errors 
do not exist.
Here, negligible error means that the output of QPRG is almost deterministic for almost all seeds.
In particular, this means that $\otimes$PRUFs and $\otimes$PRUs will not imply quantum-computable OWFs (QOWFs).
\cite{STOC:KreQiaTal25} constructed a world where QOWFs exist but OWFs do not.
Because $\otimes$PRUFs will not imply QOWFs, our world lies below their world.
\item 
We show that if $\otimes$PRUFs exist, then quantum-accessible PRFSGs exist. On the other hand, \cite{TQC:Kre21} showed an oracle world where PRUs (and thereby PRFSGs) exist but ${\sf QMA=BQP}$, where $\otimes$PRU(F)s do not exist.
\item We also present several candidate constructions and cryptanalysis for $\otimes$PRUs, $\otimes$PRUFs, and $\otimes$PRUEs. 
Many of our candidates are based on the compositions of single-qubit random unitaries.
\end{enumerate}

\usetikzlibrary{positioning} 
\usetikzlibrary{calc} 
\usetikzlibrary {quotes}
\tikzset{>=latex} 

\tikzstyle{mysmallarrow}=[->,black,line width=1.6]
\tikzstyle{mydbarrow}=[<->,black,line width=1.6]
\tikzstyle{newarrow}=[->,red,line width=1.6]
\tikzstyle{newsinglearrow}=[->,red,line width=1.6]
\tikzstyle{carrow}=[->,red,line width=1.6]
\tikzstyle{separation}=[dotted,->,black,line width=1.6]
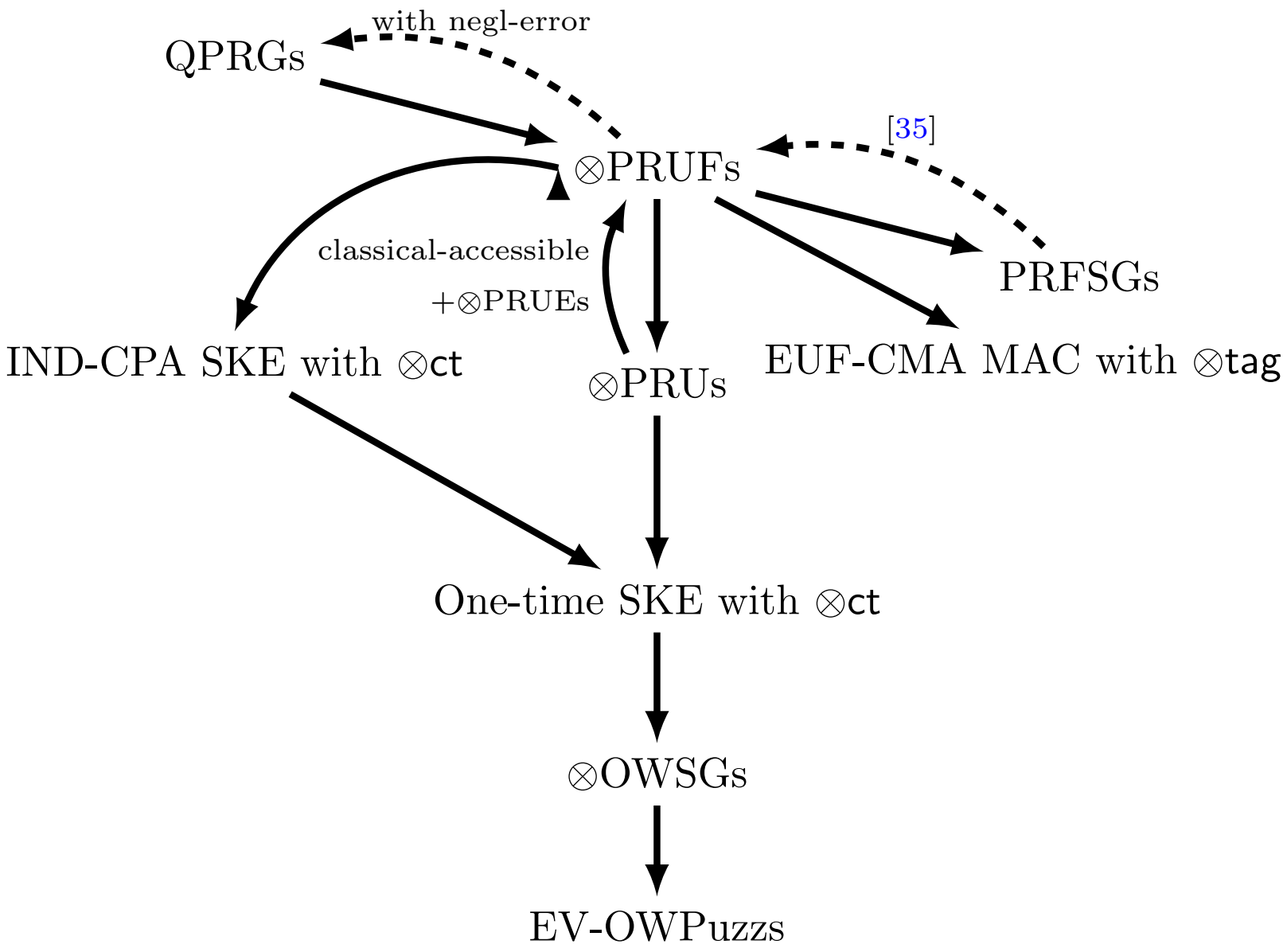
\begin{figure}
\begin{center}
    \begin{tikzpicture}[scale=0.9,every edge quotes/.style = {font=\footnotesize,fill=white}]
      \def\h{-2.0} 
      \def\w{2.6} 

       \node[] (PRFSGs)    at (6*\w  ,1*\h)   {PRFSGs};
       \node[] (QPRGs)     at (3*\w  ,0*\h)   {QPRGs};
       \node[] (PPRUFs)    at (4.5*\w,0.5*\h) {$\otimes$PRUFs};
       \node[] (PPRUs)     at (4.5*\w,1.5*\h) {$\otimes$PRUs};
       \node[] (EUFCMAMAC) at (5.8*\w,1.4*\h) {EUF-CMA MAC with $\otimes\mathsf{tag}$};
       \node[] (INDCPASKE) at (3*\w  ,1.4*\h) {IND-CPA SKE with $\otimes\mathsf{ct}$};
       \node[] (OTSKE)     at (4.5*\w,2.5*\h) {One-time SKE with $\otimes\mathsf{ct}$};
       \node[] (POWSGs)    at (4.5*\w,3.3*\h) {$\otimes$OWSGs};
       \node[] (EVOWPuzzs) at (4.5*\w,4*\h)   {EV-OWPuzzs};


        \draw[mysmallarrow=black] (QPRGs) edge[] (PPRUFs);
        \draw[mysmallarrow=black,dashed] [bend right=25] 
        (PPRUFs) edge[]node [above,midway] {\scriptsize with negl-error}  (QPRGs);
        \draw[mysmallarrow=black] (PPRUFs) edge[] (PRFSGs);
        \draw[mysmallarrow=black,dashed][bend right=25] (PRFSGs) edge[] node [above,midway] {\scriptsize \cite{TQC:Kre21}} (PPRUFs);
        \draw[mysmallarrow=black] (PPRUFs) edge[] (PPRUs);
        \draw[mysmallarrow=black] [bend right=40] (PPRUFs.west) edge[] (INDCPASKE.north);
        \draw[mysmallarrow=black] (PPRUFs) edge[] (EUFCMAMAC);
        \draw[mysmallarrow=black] (PPRUs) edge[] (OTSKE);
        \draw[mysmallarrow=black] (INDCPASKE) edge[] (OTSKE);
        \draw[mysmallarrow=black] (OTSKE) edge[] (POWSGs);
        \draw[mysmallarrow=black] (POWSGs) edge[] (EVOWPuzzs);
        \draw[mysmallarrow=black] ([xshift=-.8em] PPRUs.north) to [bend left=25] node [left,midway,align=right] {\scriptsize classical-accessible\\\scriptsize ~~~~+$\otimes$PRUEs} ([xshift=-.8em] PPRUFs.south);

    \end{tikzpicture}
\end{center}
\caption{A summary of results. 
}
\label{fig:graph}
\end{figure}

In the following, we explain more details of our contributions.

\paragraph{\bf Defining $\otimes$PRUs and $\otimes$PRUFs.}
Our first contribution is introducing new cryptographic primitives which we call
$\otimes$PRUs and $\otimes$PRUFs.

First, we explain $\otimes$PRUs. 
To explain $\otimes$PRUs, let us recall the definition of
PRUs. A PRU $\{U_k\}_k$ is a set of $n$-qubit QPT unitaries that are computationally indistinguishable from $n$-qubit Haar random unitaries.
$\otimes$PRUs are a ``tensor product version'' of PRUs.
A $\otimes$PRU $\{\mathcal{U}_k\}_k$ is a set of 
$n$-qubit unitaries each of which is a tensor product of single-qubit unitaries:
$\mathcal{U}_k\coloneqq \bigotimes_{i=1}^n U_{k,i}$, where $U_{k,i}$ is a single-qubit unitary.
The security requires that $\{\mathcal{U}_k\}_k$ are computationally indistinguishable from 
the $n$-tensor-product of single-qubit Haar random unitaries,
$\mathcal{V}\coloneqq\bigotimes_{i=1}^n V_i$,
where $V_i$ is a single-qubit Haar random unitary. (For each $i$, $V_i$ is independently sampled from the single-qubit Haar measure.)
We also allow the access to the inverse of $\mathcal{U}_k$.\footnote{The conjugate or transpose accesses \cite{C:Zhandry25} can be allowed, but this does not change any result of this paper.}
The formal definition of $\otimes$PRUs is given in \cref{def:PPRUs}.

Next we explain $\otimes$PRUFs. They are a ``function version''
of $\otimes$PRUs. In other words, a $\otimes$PRUF takes a classical bit string $x$ as well as the key $k$ as input,
and for each different $x$, it implements different $\mathcal{U}_{k,x}$, which is a tensor product of single-qubit unitaries:
$\mathcal{U}_{k,x}\coloneqq\bigotimes_{i=1}^n U_{k,x,i}$, where $U_{k,x,i}$ is a single-qubit unitary.
The security requires that no QPT adversary who can choose $x$ (but does not know the key $k$) can distinguish 
$\mathcal{U}_{k,x}$ from $\mathcal{V}_x\coloneqq\bigotimes_{i=1}^n V_{x,i}$,
where $V_{x,i}$ is a single-qubit Haar random unitary. (For each $x$ and $i$, $V_{x,i}$ is independently sampled from the single-qubit Haar measure.)
Again, we allow the query to the inverse of $\mathcal{U}_{k,x}$.
The formal definition of $\otimes$PRUFs is given in \cref{def:PPRUFs}.

We consider two variants of $\otimes$PRUFs: Quantum-accessible and classical-accessible. For the quantum-accessible $\otimes$PRUFs, the adversary can make queries $x$ in superposition. When we just say $\otimes$PRUFs, it denotes the quantum-accessible one.
On the other hand, for the classical-accessible $\otimes$PRUFs, the security holds only for the adversary making classical queries $x$.

Clearly, $\otimes$PRUFs imply $\otimes$PRUs.

\paragraph{\bf Defining $\otimes$PRUEs.}
We also define another new cryptographic primitive, which we call $\otimes$PRUEs.
They are a ``unitary version'' of PRGs. Recall that a PRG is an efficient algorithm that takes an $n$-bit string as input and outputs an $m$-bit string
such that $m>n$ and the $m$-bit string is computationally indistinguishable from a truly random $m$-bit string. 

In contrast, for any $m>n$, an $(m,n)$-$\otimes$PRUE takes \emph{oracle accesses} to $U_1,...,U_n$ (and their inverses), where each $U_i$ is a single-qubit unitary,
and outputs \emph{oracle accesses} to $V_1,...,V_m$ (and their inverses), where each $V_i$ is a single-qubit unitary.
The security requires that if each $U_i$ is independently sampled from the single-qubit Haar random unitary measure,
$V_1,...,V_m$ are computationally indistinguishable from $W_1,...,W_m$, where
each $W_i$ is a single-qubit unitary independently sampled from the single-qubit Haar random unitary measure.

We show that classical-accessible $\otimes$PRUFs can be constructed from $\otimes$PRUs and $\otimes$PRUEs.

\paragraph{\bf Applications.}
We demonstrate that $\otimes$PRUs and $\otimes$PRUFs have several useful applications. For these applications, classical-accessible $\otimes$PRUFs suffice.

We construct IND-CPA SKE with $\otimes\mathsf{ct}$ from $\otimes$PRUFs. Here,
IND-CPA SKE with $\otimes\mathsf{ct}$ is an IND-CPA SKE with a quantum ciphertext, and
the quantum ciphertext is a tensor product of single-qubit states.
The construction is the following: 
The secret key is $k$.
The ciphertext of a message $m$ is $|x\rangle\otimes\mathcal{U}_{k,x}|m\rangle$,
where $x$ is sampled uniformly at random for every encryption. 
To decrypt it, $\mathcal{U}_{k,x}^\dagger$ is applied.

We also construct EUF-CMA MACs with $\otimes\mathsf{tag}$ from $\otimes$PRUFs. Here,
EUF-CMA MACs with $\otimes\mathsf{tag}$ are EUF-CMA MACs with a quantum tag, and
the quantum tag is a tensor product of single-qubit states.
The construction is as follows: 
The secret key is $k$.
For a message $m$, the tag is $\mathcal{U}_{k,m}|0^n\rangle$.
The verification is done by applying $\mathcal{U}_{k,m}^\dagger$ on the state and checking
whether the state is returned to $|0^n\rangle$.

Finally, we construct
one-time SKE with $\otimes\mathsf{ct}$ from $\otimes$PRUs. Here,
one-time SKE with $\otimes\mathsf{ct}$ is a one-time SKE with a quantum ciphertext, and
the quantum ciphertext is a tensor product of single-qubit states.
The construction is simple: 
The secret key is $k$.
The ciphertext of a message $m$ is $\mathcal{U}_k|m\rangle$,
and the decryption is applying $\mathcal{U}_k^\dagger$.

Clearly, these ciphertexts and tags are product states, and therefore entanglement free.
Moreover, because the tomography of a single-qubit state can be done efficiently, we even obtain classical ciphertexts and tags.

We can construct EV-OWPuzzs from these classical ciphertexts/tags primitives, and therefore EV-OWPuzzs are a lower bound of $\otimes$PRUs and $\otimes$PRUFs.

\paragraph{\bf Construction of $\otimes$PRUFs.}
It is known that PRUs and other quantum cryptographic primitives can be constructed from OWFs~\cite{STOC:MaHua25,C:JiLiuSon18}.
As an analogous result to this, we can show the following.
\begin{theorem}[\cref{thm:QPRG_to_OPRUFs}]\label{thm:intro}
If quantum-computable PRGs (QPRGs) exist, then
quantum-accessible $\otimes$PRUFs exist.\footnote{This theorem, contrary to the below separation, requires QPRGs without seed errors. The main reason is the subtlety of uncomputing ancillary registers in the GGM construction in the presence of the seed errors.}
\end{theorem}
Here QPRGs $G$ are a QPT algorithm that takes a classical random seed as input, and outputs a longer classical string that is computationally indistinguishable from true random strings. 
Given the non-deterministic nature of quantum mechanics, the correctness only guarantees that there is an algorithm $A$ such that $A(x)=G(x)$ with overwhelming probability for all $x$.\footnote{Below, we consider another notion QPRGs with (seed) errors, which weaken the last constraints to \emph{almost all} $x$.}

In particular, quantum-computable OWFs (QOWFs) imply QPRGs, and therefore we obtain the following corollary:
\begin{corollary}
If quantum-computable OWFs (QOWFs) exist, then
$\otimes$PRUFs exist.
\end{corollary}

\paragraph{\bf Relation to PRFSGs.}
We have seen that our world where $\otimes$PRUFs and $\otimes$PRUs live lies below the world of \cite{STOC:KreQiaTal25}
where QOWFs exist but OWFs do not.
How is our world related to the world where PRUs live?
Can we show that $\otimes$PRUFs/$\otimes$PRUs imply PRUs?
We do not know the answer, but at least we can show the
following.
\begin{theorem}[\cref{thm:PRFSGs from OPRUFs}]
If quantum-accessible $\otimes$PRUFs exist, then quantum-accessible PRFSGs exist.
\end{theorem}
Our construction uses the following trick: For a single qubit unitary $U$ and $\ket{\alpha}=\frac{\ket{01}-\ket{10}}{\sqrt{2}}$, then it holds that
\begin{align}
    U\otimes U \ket{\alpha} = \det(U) \ket{\alpha}
\end{align}
so that two queries to a Haar random unitary $U$ can be turned into a uniform random phase $\det(U)$. Using different $U_x$ for each $x$, we can construct an approximate random state $\sum_x \det(U_x) \ket{x}$. By slightly tweaking this construction, we obtain PRFSGs.

We conjecture that $\otimes$PRUFs also imply PRUs because of the following reason, but a proof is left as an open problem. As discussed above, $\otimes$PRUFs give random phase gates, denoted by $P$. This naturally gives a candidate PRU $PH...PH$ of a constant iteration of $PH$ with different phases $P$ \cite{C:JiLiuSon18,BHHP25}.

The reverse direction is known to be false at least in the black-box sense. Kretschmer showed the oracle world where PRUs, and therefore PRFSGs, exist, but ${\sf QMA=BQP}$ \cite{TQC:Kre21}. Then, for any $\otimes$PRUs $\{\mathcal U_k\}$, its security is broken by tomography: Given the product unitary instance $\mathcal U$, its 
the polynomial-size tomography ${\sf td}$ can be efficiently computable, and the problem of deciding the existence of key $k$, given ${\sf td}$, such that the unitary corresponding to ${\sf td}$ is close to $\mathcal U_k$ can be decided by ${\sf QMA=BQP}$.

\paragraph{\bf Separations.}
We also prove the converse of \cref{thm:intro} does not hold in a strong sense. We show the following.
\begin{theorem}[\cref{thm:sepfromclassical}]
\label{thm:separation1}
There exists a unitary oracle relative to which $\otimes$PRUFs exist, but no QPRG with $\epsilon$ errors exists for any negligible function $\epsilon$.
\end{theorem}
A QPRG with $\epsilon$ (seed) errors \cite{ITCS:AnaLinYue24} refers to the following version of QPRG $G$: The security requirements are the same as QPRGs; however, it allows an $\epsilon$ error on seeds: $G$ outputs an (almost) deterministic value only for $(1-\epsilon)$-fractions of seeds. 
It is known that logarithmic output length PRSGs imply QPRGs with $1/\poly$ errors.

\cite{STOC:KreQiaTal25} constructed a world where QOWFs exist but OWFs do not.
Because many applications can be constructed from QOWFs, the result of \cite{STOC:KreQiaTal25} already shows a possibility of quantum cryptography
without OWFs and without entanglement. However,
\cref{thm:separation1} shows that $\otimes$PRUFs will not imply QOWFs, 
and therefore it suggests that the world where $\otimes$PRUFs and $\otimes$PRUs live lies below their world.

QPRGs
(with negligible errors) are as useful as PRGs 
in the sense that they imply QPRFs (with negligible errors), and hence imply many other primitives implied by QPRFs.\footnote{Here, a QPRF with negligible errors is a QPT algorithm $F$ that is computationally indistinguishable from truly random functions, while allowing an $\epsilon$ error for keys and inputs.
} 
In contrast, PRSGs with logarithmic output lengths, and similarly $\otimes$PRUs, are only known to imply QPRGs with inverse-polynomial pseudodeterminism errors using tomography~\cite{ITCS:AnaLinYue24}, and their applications are limited or much more complicated and inefficient than classical counterparts \cite{AC:BBOSS25}.

In \cite{ITCS:AnaLinYue24}, the authors show that short PRS(F)Gs imply (arbitrarily small) $1/\poly$-deterministic error QPRGs. 
They asked if this is relaxed to negligible errors, which is answered negatively in \cite{BHMV25}, who showed that this is impossible. 
\cref{thm:separation1} shows that even if we use a variant of short PRSFGs that can apply single-qubit pseudorandom unitaries 
(i.e., unitaries instead of states but reducing the qubit numbers to 1 or $O(1)$), we cannot reduce the errors to negligible.

The high-level idea of this separation is almost the same as the state version \cite{BHMV25}, except that we need a unitary version of the main technical \emph{barrier} lemma, which we proved. The proof of unitary version requires some more differential geometry results because of the technical reason.\footnote{Very roughly, the state barrier lemma from \cite{BHMV25} heavily uses the fact that the space of quantum states is an Einstein manifold to simplify the proof. This is not true for the space of unitaries.}

A high-level idea of this separation is as follows. 
Consider the oracle $O=(U_x)_{x\in \{0,1\}^*}$ that applies independent random single-qubit unitary $U_x$ depending on each string $x$.
This gives a natural $\otimes$PRUFs.

We prove the unitary barrier lemma using differential geometry that roughly shows that any algorithm $G$ extracts a classical string $y_O$ pseudo-deterministically from an oracle $O$ computing the product of single-qubit unitaries, then one of the following must hold:
\begin{itemize}
    \item $\Pr_O[G^O\text{ often outputs wrong values}]$ is inverse-polynomially large or
    \item the output of $y_O$ is the same except for (different) inverse-polynomial fractions of $O$.
\end{itemize}
In the first case, we choose $O$ so that $G^O$ has more than negligible errors.
The second case, we show that $G^O$ is not pseudorandom because of the simulation for most $O$.

We manage to construct the oracle $O$ iteratively, depending on what event happens, while keeping the security of the natural $\otimes$PRUF security. By carefully diagonalizing the oracle QPT $G$'s, we show that relative to $O$ any $G$ is either insecure or not pseudodeterministic.

\paragraph{\bf Candidate constructions.}
Finally, we present several candidate constructions of $\otimes$PRUs, $\otimes$PRUEs, and $\otimes$PRUFs. Our candidates are computed by compositions of the random unitaries.
The simplest $\otimes$PRU computes, given public random product of $n$ single-qubit unitaries $\{\mathcal P_{i,b}\}_{i\in [n],b\in\{0,1\}}$,
\begin{align}
    \left(r \in \{0,1\}^n,\ket{\phi} \right)\to \left(\prod_{i=1}^n \mathcal P_{i,r_i}\right) \ket{\phi}.
\end{align}
This computation path closely resembles the other cryptographic primitives computed by group operations or matrix products~\cite{TCC:CHVW19,EC:BBKK18,C:CheJun03,C:KLCHKP00,C:TilZem94}. We analyze our candidates by adapting the previous cryptanalysis of those primitives.
Based on the analysis, we present the parameter conditions of the candidates for which we are not aware of any efficient attacks.

\paragraph{AI use disclosure.}
Some results of this paper are obtained with the assistance of the large language models. We use {\tt ChatGPT 5.2 Thinking} to derive a isoperimetric barrier lemma 
\ifnum\fullversion=0
(See the full version of this paper) 
\else
(\cref{lem:barrier})
\fi
for the product unitaries. A simpler variant of \cref{lem:conti_to_discrete} was shown by {\tt ChatGPT 5.5 Pro}.
The authors verified and generalized the results obtained by AI. Finally, {\tt ChatGPT 6 Astra} found a bug and fix in the separation proof (the oracle and statements of the all theorems/lemmas are nearly the same). The analysis of nonuniform choice of the oracle now uses the nonuniform security \cite{EC:Liu23} instead of the direct analysis.

\section{Preliminaries}
We use the standard notations of quantum computing and cryptography.
$\secp$ is the security parameter.
$[n]$ is the set $\{1,2,...,n\}$.
For an algorithm $\cA$, $y\gets\cA(x)$ means that the algorithm $\cA$ outputs $y$ on input $x$.
$I$ is the two-dimensional identity operator. For notational simplicity, we often write $I^{\otimes n}$ just as $I$ when
the dimension is clear from the context.
$\sigma_n$ and $\mu_n$ are the distributions of $n$-qubit Haar random states and unitaries, respectively.
More concretely, 
$\mu_n$ denotes the Haar random distribution over the space of unitaries $\mathbb{U}(2^n)$.
We also use the set $\mathbb{SU}(d)$ of $d$-dimensional unitaries with the unit determinant. 

For two quantum states $\phi,\psi$, $\|\phi-\psi\|$ denotes the trace distance between them, which is sometimes denoted by $\|\phi-\psi\|_1$. 
For a matrix $M$, the operator norm of $M$ is defined by
\begin{align}
    \|M\|_{op}:= \sup_{\|\ket{\phi}\|_2=1} \|M\ket{\phi}\|_2.
\end{align}
For $M=\sum_x \ketbra{x} \otimes M_x$, it holds that
\begin{align}\label{eqn:operator_norm_maximum}
	\|M\|_{op} = \max_{x} \|M_x\|_{op}.
\end{align}

For a unitary $U$ and $V$, we define the diamond distance $d_\diamond(U,V)$, sometimes denoted by $\|U-V\|_{\diamond}$, between them by the diamond distance between the induced channels:
\begin{align}
    \|U(\cdot)U^\dagger-V(\cdot)V^\dagger\|_{\diamond}=\sup_{\Tr(\rho)=1,\rho \ge 0} \|U(\rho)U^\dagger - V(\rho)V^\dagger\|_1.
\end{align}

The following relation between the operator and diamond distance is shown by the triangle inequality.
\begin{align}\label{eqn: diamond<operator}
    d_\diamond(U,V)=\|U(\cdot)U^\dagger - V(\cdot )V^\dagger\|_\diamond \le 2 \|U-V\|_{op}.
\end{align}

We fix a universal gate set. 
We recall the Solovay-Kitaev theorem \cite{Kit97} and generalization for qudits \cite{HRC02}. 
\begin{theorem}\label{thm: SK theorem}
    Let $\mathcal G$ be a universal quantum gate set for $\mathbb{SU}(d)$. Let $\epsilon>0$ be given. For any $U\in \mathbb{SU}(d)$, there is a sequence $S$ of gates from $\mathcal G$ of length $\poly \log(1/\epsilon)$ such that $\|S-U\|_{op}< \epsilon$ for a constant $d$. 
    
    Furthermore, for any $d$, there exists a finite universal gate set in $\mathbb{SU}(d)$ such that the same requirement $\|S-U\|_{op}< \epsilon$ holds for $S$ of a length $\poly(d,\log(1/\epsilon))$.
\end{theorem}

We consider the quantum-computable PRGs (QPRGs) and PRFs (QPRFs) with $\epsilon$-errors defined in \cite{ITCS:AnaLinYue24}, especially for $\epsilon=\negl$.
\begin{definition}[Quantum PRGs (QPRGs) with errors]\label{def: QPRG}
For a function $\epsilon:\mathbb{N}\to[0,1]$, an $\epsilon$-error quantum pseudorandom generator ($\epsilon$-QPRGs) is a QPT algorithm $G$ that, on input $k \in \{0,1\}^\lambda$, outputs a bit string of length $\ell(\lambda)$ where $\ell$ is a polynomial such that $\ell(\lambda)>\lambda$ for all $\lambda\in\mathbb{N}$.
As security and $(1-\epsilon)$-pseudodeterminism requirements, the following hold:
\begin{description}
    \item[(Security)] For any QPT algorithm $\cA$ that outputs a bit, it must hold that:
    \begin{align}
        \left|
            \Pr_{k \gets \{0,1\}^\lambda}\left[1\gets \cA(1^\lambda,y):y\gets G(k)\right]
            -
            \Pr_{y\gets \{0,1\}^\ell}\left[1\gets \cA(1^\lambda,y)\right]
        \right|=\negl(\lambda).
    \end{align}
    \item[($(1-\epsilon)$-Pseudodeterminism)] For each $\lambda\in\mathbb{N}$, there exists a set $K_\lambda \subset \{0,1\}^\lambda$ such that
    \begin{enumerate}
        \item $\Pr_{k \gets \{0,1\}^\lambda}[k \in K_\lambda] \ge 1-\epsilon(\lambda)$, and
        \item for any $k\in K_\lambda$, there exists $y_{k} \in \{0,1\}^\ell$ such that
        \begin{align}
            \Pr\left[
                y_k \gets G(k)
            \right]\ge 1-\epsilon(\lambda)
        \end{align}
        where the probability is over the randomness of $G.$
    \end{enumerate}
\end{description}
If $\epsilon$ is a negligible function, we call $G$ QPRG with negligible errors.
If $K_\lambda=\bit^\lambda$ and $\epsilon$ is a negligible function, we call $G$ just QPRG.
\end{definition}

\begin{definition}[Quantum PRFs (QPRFs)]\label{def: QPRFs}
Quantum-computable pseudorandom functions (QPRFs) is a QPT algorithm $G=G_\lambda$ that, on input $k \in \{0,1\}^\lambda$ and $x\in \bit^{m(\lambda)}$, outputs a bit string of length $\ell(\lambda)$ where $m(\lambda)=\omega(\log\lambda)$.
As security and pseudo-determinism requirements, the following hold for some function $F:\bit^\lambda\times \bit^m \to \bit^\ell$:
\begin{description}
    \item[(Security)] For any QPT algorithm $\cA$ with quantum oracle access that outputs a bit, it must hold that:
    \begin{align}
        \left|
            \Pr_{k \gets \{0,1\}^\lambda}\left[1\gets \cA^{F(k,\cdot)}(1^\lambda)\right]
            -
            \Pr\left[1\gets \cA^{H(\cdot)}(1^\lambda)\right]
        \right|=\negl(\lambda)
    \end{align}
    where $H$ is a random oracle.
    \item[(Pseudodeterminism)]
    There exists a negligible function $\epsilon$ such that:
    For each $\lambda\in\mathbb{N}$, and $k\in\bit^\lambda$ and $x$,
        \begin{align}
            \Pr[G(k,x)=F(k,x)]\ge 1-\epsilon
        \end{align}
\end{description}
\end{definition}

Note that we consider the quantum-accessible PRFs by default. The GGM PRF construction works well for QPRGs. The security follows from \cite{FOCS:Zhandry12}, and pseudodeterminism follows because GGM invokes $\poly$ queries to the underlying QPRGs including all the uncomputation, which is $O(\sqrt \epsilon)$-far from the ideal PRGs that outputs $y_k$ instead of $G(k)$ in the operator norm distance.
\begin{theorem}\label{thm: GGMnegl}
    If QPRGs exist, then (quantum-accessible) QPRFs exist.
\end{theorem}

\begin{theorem}[Process Tomography {\cite{HKOT23}}]\label{thm: process_tomography}
There exists a quantum algorithm $\Tom$ 
that takes $d\in\mathbb{N}$ and $\epsilon,\delta\in(0,1)$ as input,
runs in time ${\sf poly}(d,\frac{1}{\epsilon},\log\frac{1}{\delta})$ given oracle access to a $d$-dimensional unitary $Z$, 
and outputs a classical description of a unitary $Z'$ such that
    \begin{align}
        \Pr_{Z'\gets \Tom}
        \left[
            \|Z(\cdot )Z^\dagger - Z' (\cdot) {Z'}^\dagger\|_{\diamond} \le \epsilon
        \right] \ge 1-\delta.
    \end{align}
\end{theorem}

\begin{theorem}[State Tomography \cite{ITCS:AnaLinYue24,Low21}]\label{thm:state_tomography}
There exists a quantum algorithm $\Tom_{\sf state}$ that takes $d\in\mathbb{N}$ and $\epsilon,\delta\in(0,1)$ as input,
runs in time ${\sf poly}(d,\frac{1}{\epsilon},\log\frac{1}{\delta})$ given ${\sf poly}(d,\frac{1}{\epsilon},\log\frac{1}{\delta})$ copies of a $d$-dimensional state $\rho$, and outputs a matrix $M\in \mathbb C^{d\times d}$ that represents another quantum state $\rho'$ such that 
\begin{align}
    \Pr\left[\|\rho'-\rho\|_1\le \epsilon\right]\ge 1-\delta.
\end{align}
\end{theorem}
\begin{remark}
    As explained in \cite[Remark 2.11]{CIC:HMY25},
    the classical description $(\mu_i)_i$ corresponds to the approximation $\mu_i \approx \frac1d\Tr[P_i \rho]$
    of the representation $\rho = \sum_i \frac 1d \sum \Tr[P_i \rho] P_i$.
    Generation of $\rho' = \mu_i P_i$ can be easily done.
    The success probability is larger than $1-\delta$ was implicit in the proof of \cite[Corollary 7.6]{TCC:AGQY22}.
\end{remark}

We use the existence of the efficient \emph{phase-invariant} unitary designs and their properties shown in \cite{BHH16,TQC:Kre21}. We only need the additive error bound stated below, while \cite{TQC:Kre21} shows the stronger multiplicative error bound.
\begin{lemma}[Phase-invariant unitary designs \cite{TQC:Kre21}]
	\label{lem:efficient_unitary_designs}
	For any $n,t\in\mathbb{N}$ and $\eps > 0$, there exist $m =\poly(n,t,\log \frac{1}{\eps})$ and a $\poly(n,t,\log \frac{1}{\eps})$-time classical algorithm $\mathcal{S}$ that takes as input an $m$-bit random string together with $n,t,\epsilon$
    and outputs a description of a quantum circuit on $n$ qubits such that the circuit sampled from $\mathcal{S}$ form a phase-invariant $\eps$-approximate unitary $t$-design over $\mathbb U(2^n)$.

    Furthermore, for any $t$-query quantum algorithm $\cA$ (possibly making controlled queries), it holds that
    \begin{align}
        \left|\Pr_{U \gets \mu_{n}}[\cA^U \to 1 ] - \Pr_{U \gets \mathcal S}[\cA^U \to 1 ]\right| \le \epsilon.
    \end{align}
\end{lemma}

\begin{lemma}[Multiplicative Chernoff bound]\label{lem: Chernoff}
Let $X_1,...,X_n$ be independent random variables over $\{0,1\}$. 
Define $X = \sum_{i=1}^n X_i$ and let $\mu = \Exp[X]$. Then,
\begin{itemize}
    \item $\Pr\left[X \ge (1+\delta)\mu\right]\le \exp\left(-\frac{\mu \delta^2}{2+\delta}\right)$ for $\delta\ge 0$ and
    \item $\Pr\left[X \le (1-\delta) \mu\right] \le \exp \left(-\frac{\mu\delta^2}{2}\right)$ for $0<\delta<1$.
\end{itemize}
\end{lemma}

\begin{lemma}[Concentration inequality for Haar random states]\label{lem: Haar_concentration}
    Let $C(\phi^{\otimes n})$ be a quantum algorithm that takes as input $n$ copies of an $m$-qubit quantum state $\phi$ and outputs a bit $b$. 
    Let $f(\phi) = \Pr[C(\phi^{\otimes n}) \to 1].$
    It holds that
    \begin{align}
        \Pr_{\phi \gets \sigma_m}\left[
            f(\phi) \ge \Exp_{\psi \gets \sigma_m}[f(\psi)] +t
        \right] \le \exp\left(-\frac{t^2 (2^m-2)}{24n^2}\right).
    \end{align}
\end{lemma}
\begin{proof}
    The same inequality for Haar unitaries is in \cite{TQC:Kre21,BHMV25}. The lemma holds because $U\ket{0}$ for a Haar random unitary $U$ becomes a Haar random state.
\end{proof}

\section{$\otimes$PRUs, $\otimes$PRUFs, and $\otimes$PRUEs}\label{sec:def}
In this section, we introduce definitions of $\otimes$PRUs, $\otimes$PRUFs, and $\otimes$PRUEs.

\subsection{$\otimes$PRUs}
We first define $\otimes$PRUs.

\begin{definition}[Product Pseudorandom Unitaries ($\otimes$PRUs)]
\label{def:PPRUs}
    A product pseudorandom unitary (generator) ($\otimes$PRU) is a pair $(\keygen,G)$ of QPT algorithms that work as follows:
    \begin{description}
        \item[$\keygen(1^\secp)\to k$:] It outputs a classical key $k\in \mathcal K_\secp$ on input the security parameter $1^\secp$.
    Here, $\mathcal K_\secp$ is the keyspace for $\secp\in \N$.
        \item[$G(k,b,|\psi\rangle_{\rA\rB})\to |\psi_{k,b}'\rangle_{\rA\rB}$:] 
        As input, it takes a key $k\in \mathcal K_\secp$, a bit $b\in\bit$, and a state $|\psi\rangle_{\rA\rB}$ over two registers $\rA$ and $\rB$,
        where $\rA$ consists of $n=n(\lambda)$ qubits.
If $b=0$, it outputs a state 
\begin{align}
|\psi_{k,0}'\rangle\coloneqq\left[(\mathcal{U}_k)_\rA\otimes I_\rB\right]|\psi\rangle_{\rA\rB},
\end{align}
where 
$\mathcal{U}_k\coloneqq\bigotimes_{i\in[n]}U_{k,i}$
and
$U_{k,i}$ is a single-qubit unitary acting on $i$-th qubit of the register $\rA$.
    If $b=1$, it outputs
    \begin{align}
|\psi_{k,1}'\rangle\coloneqq\left[(\mathcal{U}_k^\dagger)_\rA\otimes I_\rB\right]|\psi\rangle_{\rA\rB}.
    \end{align}
    \end{description}
    As a security requirement, for any oracle QPT algorithm $\cA$ that outputs a bit, it must hold that 
    \begin{align}
    \left|
        \Exp_{k\gets \keygen(1^\secp)}[1\gets\cA^{G(k,\cdot,\cdot)}(1^\secp)] - 
        \Exp_{V_1,...,V_n\gets \mu_1}[1\gets\cA^{R(\cdot,\cdot)}(1^\secp)]
    \right|=\negl(\secp).
    \label{eqn:oPRU:GvsR}
    \end{align}
    Here $\mu_1$ is the Haar measure over single-qubit unitaries,
    and
    $R$ is the algorithm that takes $b\in\bit$, and a state $|\psi\rangle_{\rA\rB}$ as input, 
    and outputs $[\mathcal{V}_\rA\otimes I_\rB]|\psi\rangle_{\rA\rB}$ if $b=0$ and
    $[(\mathcal{V}^\dagger)_\rA\otimes I_\rB]|\psi\rangle_{\rA\rB}$ if $b=1$,
    where $\mathcal{V}\coloneqq\bigotimes_{i\in[n]}V_i$.
    Note that the query of $b$ is classical.\footnote{For example, we can imagine that the register that stores $b$ is classical or it is measured before
    the query. We could consider the generalized case when the query of $b$ can be quantum, but in this paper, we focus on the classical query.}

    We call a $\otimes$PRU \emph{stretching} if the key length is strictly shorter than $n$.    
\end{definition}
We sometimes write $k \gets \mathcal K_\lambda$ to denote $k \gets \keygen(1^\lambda)$ for simplicity.

\begin{remark}\label{rem: oracle_convention}
    We sometimes use the following convention: 
    $G$ takes $k$ as input and outputs \emph{oracle accesses} to $n$ single-qubit unitaries $U_{k,1},...,U_{k,n}$ with their inverses. We denote this by $(U_{k,1},...,U_{k,n})\gets G(k)$.
\end{remark}

\subsection{$\otimes$PRUFs}
Next we define $\otimes$PRUFs with coherent/quantum access to the input $x$, which is our default definition. The classical-access variant is discussed later.
\begin{definition}[Product Pseudorandom Unitary Functions ($\otimes$PRUFs)]
\label{def:PPRUFs}
    Let $\ell = \omega(\log \lambda)$ and $n$ be the input and output length functions.
    A product pseudorandom unitary function ($\otimes$PRUF) is a pair $(\keygen,F)$ of QPT algorithms that work as follows:
    \begin{description}
        \item[$\keygen(1^\secp)\to k$:] It outputs a classical key $k\in \mathcal K_\secp$ on input the security parameter $1^\secp$.
    Here, $\mathcal K_\secp$ is the keyspace for $\secp\in \N$.
    \item[$F(k,b,|\psi\rangle_{\rX\rA\rB})\to |\psi_{k,b}'\rangle_{\rX\rA\rB}$:] 
        As input, it takes a key $k\in \mathcal K_\secp$, 
        a bit $b\in\bit$, and a state $|\psi\rangle_{\rX\rA\rB}$ over three registers $\rX$, $\rA$, and $\rB$,
        where $\rX$ and $\rA$ consist of $\ell$ and $n$ qubits.
        If $b=0$, it outputs  
        \begin{align}
        |\psi_{k,0}'\rangle\coloneqq
        \left[\sum_{x\in \bit^\ell} \ketbra{x}\otimes \left(\mathcal{U}_{k,x}\right)_\rA\otimes I_\rB\right]
        |\psi\rangle_{\rX\rA\rB},
        \end{align}
        where $\mathcal{U}_{k,x}\coloneqq \bigotimes_{i\in[n]}U_{k,x,i}$ and $U_{k,x,i}$ is a single-qubit unitary acting on the $i$th qubit
        of the register $\rA$.
            If $b=1$, it outputs
            \begin{align}
        |\psi_{k,1}'\rangle\coloneqq\left[\sum_{x\in \bit^\ell} \ketbra{x}\otimes \left(\mathcal{U}_{k,x}^{\dagger}\right)_\rA\otimes I_\rB\right]|\psi\rangle_{\rX\rA\rB}.
            \end{align}
    \end{description}
    As security requirement, for any oracle QPT algorithm $\cA$ that outputs a bit,
    it must hold that 
    \begin{align}\label{eqn: qOPRUF_adv}
\left|
        \Exp_{k\gets \keygen(1^\secp)}[1\gets\cA^{F(k,\cdot,\cdot)}(1^\secp)] - 
        \Exp_{\{V_{x,i}\}_{(x,i)\in\bit^\ell\times[n]}\gets \mu_1}[1\gets\cA^{R(\cdot,\cdot)}(1^\secp)]
    \right|=\negl(\secp).
    \end{align}
    Here $\mu_1$ is the Haar measure over single-qubit unitaries,
    $\{V_{x,i}\}_{(x,i)\in\bit^\ell\times[n]}\gets\mu_1$ means that each $V_{x,i}$ is independently sampled from $\mu_1$,
    and $R$ is the algorithm that takes $b\in\bit$ and a state $|\psi\rangle_{\rX\rA\rB}$ as input, 
    and outputs $[\sum_{x\in \bit^\ell} \ketbra{x}\otimes (\mathcal{V}_x)_\rA\otimes I_\rB]|\psi\rangle_{\rA\rB}$ if $b=0$ and
    $[\sum_{x\in \bit^\ell} \ketbra{x}\otimes (\mathcal{V}_x^\dagger)_\rA\otimes I_\rB]|\psi\rangle_{\rA\rB}$ if $b=1$,
    where $\mathcal{V}_x\coloneqq\bigotimes_{i\in[n]}V_{x,i}$.
\end{definition}

We also define the classical-accessible variant below. For convenience, we use the notation $F(k,x,b,|\psi\rangle_{\rA\rB})$ for the classical input $x$ even for the (quantum-accessible) $\otimes$PRUFs in general.

\begin{definition}[Classical-accessible $\otimes$PRUFs]
\label{def:caPPRUF}
    A classical-accessible $\otimes$PRUF is a pair $(\keygen,F)$ that satisfies a syntax of \cref{def:PPRUFs} except that $F$ does not allow a coherent queries on $x$. More formally:
    \begin{description}
        \item[$F(k,x,b,|\psi\rangle_{\rA\rB})\to |\psi_{k,b}'\rangle_{\rA\rB}$:] 
        As input, it takes a key $k\in \mathcal K_\secp$, a bit string $x\in\bit^\ell$, a bit $b\in\bit$, and a state $|\psi\rangle_{\rA\rB}$ over two registers $\rA$ and $\rB$,
        where $\rA$ consists of $n$ qubits.
If $b=0$, it outputs  
\begin{align}
|\psi_{k,0}'\rangle\coloneqq\left[\left(\mathcal{U}_{k,x}\right)_\rA\otimes I_\rB\right]|\psi\rangle_{\rA\rB},
\end{align}
where $\mathcal{U}_{k,x}\coloneqq \bigotimes_{i\in[n]}U_{k,x,i}$ and $U_{k,x,i}$ is a single-qubit unitary acting on the $i$th qubit
of the register $\rA$.
    If $b=1$, it outputs
    \begin{align}
|\psi_{k,1}'\rangle\coloneqq\left[\left(\mathcal{U}_{k,x}^{\dagger}\right)_\rA\otimes I_\rB\right]|\psi\rangle_{\rA\rB}.
    \end{align}
    \end{description}
    As security requirement, for any oracle QPT algorithm $\cA$ that outputs a bit,
    it must hold that 
    \begin{align}\label{eqn: cOPRUF_adv}
\left|
        \Exp_{k\gets \keygen(1^\secp)}[1\gets\cA^{F(k,\cdot,\cdot,\cdot)}(1^\secp)] - 
        \Exp_{\{V_{x,i}\}_{(x,i)\in\bit^\ell\times[n]}\gets \mu_1}[1\gets\cA^{R(\cdot,\cdot,\cdot)}(1^\secp)]
    \right|=\negl(\secp).
    \end{align}
    Here $\mu_1$ is the Haar measure over single-qubit unitaries,
    $\{V_{x,i}\}_{(x,i)\in\bit^\ell\times[n]}\gets\mu_1$ means that each $V_{x,i}$ is independently sampled from $\mu_1$,
    and $R$ is the algorithm that takes $x\in\bit^\ell$, $b\in\bit$, and a state $|\psi\rangle_{\rA\rB}$ as input, 
    and outputs $[(\mathcal{V}_x)_\rA\otimes I_\rB]|\psi\rangle_{\rA\rB}$ if $b=0$ and
    $[(\mathcal{V}_x^\dagger)_\rA\otimes I_\rB]|\psi\rangle_{\rA\rB}$ if $b=1$,
    where $\mathcal{V}_x\coloneqq\bigotimes_{i\in[n]}V_{x,i}$.
\end{definition}

\begin{definition}[Weak classical-accessible $\otimes$PRUFs]
\label{def:wcaPPRUF} 
    A weak classical-accessible $\otimes$PRUF is a pair $(\keygen,F)$ that satisfies a syntax of \cref{def:caPPRUF}. 
    For an algorithm $f(\cdot,b,|\psi\rangle_{\rA\rB})$, we define an oracle as follows: 
    \begin{description} 
    \item  [$O_{f}(b,|\psi\rangle_{\rA\rB})\to |\psi_{k,b}'\rangle_{\rA\rB}$:] 
            As input, the oracle takes a bit $b\in\bit$ and a state $|\psi\rangle_{\rA\rB}$ over two registers $\rA$ and $\rB$, where $\rA$ consists of $n$ qubits.
            It then chooses a random bit string $x\gets \bit^\ell$ and returns $x$ and $|\psi'\rangle_{\rA\rB} \coloneqq f(x,b,|\psi\rangle_{\rA\rB})$. 
    \end{description}
    As security requirement, for any oracle QPT algorithm $\cA$ that outputs a bit,
    it must hold that 
    \begin{align}
    \left|
        \Exp_{k\gets \keygen(1^\secp)}[1\gets\cA^{O_{F(k,\cdot,\cdot,\cdot)}(\cdot,\cdot)}(1^\secp)] - 
        \Exp_{\{V_{x,i}\}_{(x,i)\in\bit^\ell\times[n]}\gets \mu_1}[1\gets\cA^{O_{R(\cdot,\cdot,\cdot)}(\cdot,\cdot)}(1^\secp)]
    \right|=\negl(\secp).
    \end{align}
    (The definitions of $\mu_1$, $\{V_{x,i}\}$, and $R$ are the same as those in \cref{def:caPPRUF}.) 
\end{definition}

\begin{remark}
    Similarly as \cref{rem: oracle_convention},
we sometimes write $(U_{k,x,1},...,U_{k,x,n})\gets F(k,x)$ indicating that
    $F$ takes $k$ and $x$ as inputs 
    and outputs \emph{oracle accesses} to $n$ single-qubit unitaries 
    $U_{k,x,1},...,U_{k,x,n}$ with their inverses. 
\end{remark}
\begin{remark}\label{rem: input-output tradeoff}
    In the definition, we impose the super-logarithmic input length $\ell$. In this case, for any $t = O(\log \lambda)$, we can construct an input length $\ell - t$ and output length $2^t n$ by treating the last $t$ bits of $x$ as the part of an input index.
    For the input length $\ell = O(\log \lambda)$, we can easily construct $\otimes$PRUFs given $\otimes$PRUs by sampling $2^\ell = \poly(\lambda)$ independent keys, one for each bit.
\end{remark}

The following lemma is straightforward to show.
\begin{lemma}
If $\otimes$PRUFs exist, then $\otimes$PRUs exist.    
\end{lemma}

\subsection{$\otimes$PRUFs from OWFs}

\begin{theorem}\label{thm:QPRG_to_OPRUFs}
    If QPRGs exist, then quantum-accessible $\otimes$PRUFs exist.
\end{theorem}

Our construction uses the following discrete set $\mathbb{DU}_N(2)$ of single-qubit unitary parameterized by $a,b,c,d \in [N]$ as follows:
\begin{align}
    \left\{DU_N(a,b,c,d)=e^{i \delta} 
\begin{pmatrix}
 e^{i\alpha}\sqrt{\gamma} & e^{i\beta}\sqrt{1-\gamma} \\
 -e^{-i\beta}\sqrt{1-\gamma} & e^{-i\alpha}\sqrt{\gamma}
\end{pmatrix}:a,b,c,d\in [N]\right\}
\end{align}
where
\begin{align}
\alpha=\frac{2\pi (a-0.5)}{N} , \beta = \frac{2\pi (b-0.5)}{N}, \gamma = \frac{c-0.5}{N}, \delta=\frac{2\pi (d-0.5)}{N}
\end{align}
Let $D_N$ be the distribution of single-qubit unitary uniformly sampled from $\mathbb{DU}_N(2)$. The following lemma shows that $D_N$ approximates random single qubit unitaries well. 
\begin{lemma}\label{lem:conti_to_discrete}
    For each $x\in\bit^n$, let $V_x\gets D_N$ and $U_x \gets \mu_1$ be independent random samples. Define
    \begin{align}
        O_D := \sum_{x\in \bit^n} \ketbra{x}\otimes V_x,~~
        O_H:=\sum_{x\in \bit^n} \ketbra{x}\otimes U_x.
    \end{align}
    Then, for any $q$-query quantum algorithm $A$, it holds that
    \begin{align}
        \left|
            \Pr[A^{O_D}\to 1] - \Pr[A^{O_H}\to 1]
        \right| = O\left(\frac{q}{\sqrt N}\right).
    \end{align}
\end{lemma}
The proof of this lemma is deferred to the end of this section.

\begin{proof}[Proof of \cref{thm:QPRG_to_OPRUFs}]
    Let $PRF:\bit^n \times \bit^n \to \bit^{4n}$ be QPRFs, which can be constructed by QPRGs \cref{thm: GGMnegl}. We omit the security parameter $\lambda$ for simplicity.
    Let $N=2^n$. We define our $\otimes$PRUFs $(\keygen,F)$ with single-qubit output, which suffices for the other parameters as discussed in \cref{rem: input-output tradeoff}, as follows.
    \begin{itemize}
        \item $\keygen$: It returns the uniform random key in $\bit^n$.
        \item $F(k,b,\ket{\psi}_{\rX\rA\rB}):$ It appends a register $\rY$ initialized as $\ket0$, and computes $PRF(k,\cdot)$ on the register $\rX\rY$:
        \begin{align}
            \ketbra{x}\otimes\ketbra{PRF(k,x)}{0}
        \end{align}
        and applies $\widetilde {DU}_N(PRF(k,x))$ coherently on the register $\rA$ by interpreting $F(k,x)$ as an element in $[N]^4$, where $\widetilde {DU}_N(PRF(k,x))$ is the implementation of $ {DU}_N(PRF(k,x))$ using Solovay-Kitaev theorem (\cref{thm: SK theorem})\footnote{More concretely, we implement the phase $e^{i\delta}$ and $\mathbb{SU}(2)$ parts separately.} with sufficiently small error $\epsilon_{SK}=2^{-\lambda}.$ After then, it uncomputes the register $\rY$ and other ancillary registers.
    \end{itemize}

    We prove the security of $(\keygen,F)$ by considering the following hybrids. Let $O_i$ and $p_i$ be the oracle of the algorithm $A$ and the probability that the $q$-query algorithm $A$ outputs $1$ in the hybrid world $H_i$.
    \begin{description}
        \item[$H_0$:] This is the real world.
        \item[$H_1$:] In this hybrid, QPRF $PRF$ is replaced by the true random oracle $H$, so that $O_1 = \sum_x \ketbra{x} \otimes \widetilde{DU}_N(H(x)).$
        By the security of QPRF, the difference between $p_0$ and $p_1$ is negligibly small.
        \item[$H_2$:] In this hybrid, we remove the implementation error $\epsilon_{SK}$ due to \cref{thm: SK theorem}. In this world, the oracle becomes $O_2 = \sum_x \ketbra{x} \otimes {DU}_N(H(x)).$
        By \cref{eqn:operator_norm_maximum},
        \begin{align}
            \|O_1 -O_2\|_{op} = \max_x \|\widetilde {DU}_N(H(x)) -  {DU}_N(H(x))\|_{op} = \epsilon_{SK}
        \end{align}
        so that $|p_1-p_2| = O(q\cdot\epsilon_{SK})=\negl$.
        \item[$H_3$:] This is the ideal world, where the oracle corresponds to $\sum_x \ketbra{x}\otimes U_x$ where $U_x$ is sampled from $\mu_1$ independently. 
        By \cref{lem:conti_to_discrete}, $|p_2-p_3| = O(q/\sqrt{N})= \negl$.
    \end{description}
    All in all, the real world $(H_0)$ and the ideal world $(H_3)$ are computationally indistinguishable, proving the theorem.
\end{proof}

\begin{proof}[Proof of \cref{lem:conti_to_discrete}]
    Recall the standard parameterization of Haar measure on $\U(2)$:
    \begin{align}
U(\alpha,\beta,\gamma,\delta)=e^{i\delta}
\begin{pmatrix}
 e^{i\alpha}\sqrt \gamma & e^{i\beta}\sqrt{1-\gamma} \\
 -e^{-i\beta}\sqrt{1-\gamma} & e^{-i\alpha}\sqrt \gamma
\end{pmatrix},
    \end{align}
    where $\alpha,\beta,\delta$ are independently and uniformly sampled from $[0,2\pi)$ and $\gamma$ is uniform on $[0,1]$.

    For each $x\in \bit^n$, it holds that $U_x=U(\alpha_x,\beta_x,\gamma_x,\delta_x)$ for some $\alpha_x,\beta_x,\gamma_x,\delta_x$. By rounding each $\alpha_x,\beta_x,\gamma_x,\delta_x$ to the nearest elements
    \begin{align}
        \widehat\alpha_x = \frac{2\pi (a-0.5)}{N},
        \widehat\beta_x = \frac{2\pi (b-0.5)}{N}, \widehat\gamma_x = \frac{c-0.5}{N}, \widehat\delta_x=\frac{2\pi (d-0.5)}{N}
    \end{align}
    for some $a,b,c,d\in [N]$, the following hold:
    \begin{itemize}
        \item $a,b,c,d\in [N]$ are uniformly distributed so that $U(\widehat\alpha_x ,\widehat\beta_x,\widehat\gamma_x,\widehat\delta_x)$ is a uniform random sample from $\mathbb{DU}_N(2).$
        \item Each entry is well approximated:
        \begin{align}
            |\alpha_x-\widehat\alpha_x|\le \frac{\pi}{N},~~
        |\beta_x-\widehat\beta_x|\le \frac{\pi}{N},~~
            |\gamma_x-\widehat \gamma_x|\le \frac{1}{2N},~~
        |\delta_x-\widehat\delta_x|\le \frac{\pi}{N},
        \end{align}
        which implies
        \begin{align}
            |\sqrt{\gamma_x}-\sqrt{\widehat \gamma_x}|
            = \frac{|\gamma_x - \widehat \gamma_x|}{\sqrt{\gamma_x}+\sqrt{\widehat \gamma_x}}
            \le \sqrt{|\gamma_x-\widehat \gamma_x|}
            \le \frac{1}{\sqrt{2N}}
        \end{align}
        with the same bound for $\sqrt{1-\gamma_x}$.
    \end{itemize}
    Therefore, we can consider $V_x=U(\widehat\alpha_x ,\widehat\beta_x,\widehat\gamma_x,\widehat\delta_x)$ as a uniform sample from $D_N$ with a nice approximation of $U_x$.
    With this convention, the operator norm is bounded as follows:
    \begin{align}
        \|U_x - V_x \|_{op} \le C\frac{1}{\sqrt{ N}}
    \end{align}
    for some universal constant $C$.
    By \cref{eqn:operator_norm_maximum}, this implies the operator norm bound $\|O_D-O_H\|_{op}$ by
    \begin{align}
        \left\|
        \sum_x |x\rangle\langle x|\otimes U_x
        -
        \sum_x |x\rangle\langle x|\otimes V_x
        \right\|_{op}
        =\max_x\|U_x-V_x\|_{op}
        =O\left(\frac{1}{\sqrt{N}}\right).
    \end{align}
    This shows that for any $q$-query algorithm $A$, the probability of outputting $1$ having access to $O_D$ and $O_H$ differs by $O(q\cdot \|O_D-O_H\|_{op}) = O(q/\sqrt N)$, concluding the proof.
\end{proof}

\subsection{$\otimes$PRUEs}
We define the expander for single qubit (random) unitaries, which resembles PRGs.

\begin{definition}[$\otimes$PRUEs]
For two positive integers $m>n$, an $(m,n)$-product pseudorandom unitary expander ($\otimes$PRUE) 
is an oracle QPT algorithm $E$ 
such that 
\begin{enumerate}
    \item it has an oracle access to $(U_1,..., U_n)$, where each $U_i$ is a single-qubit unitary and determine single-qubit unitaries $V_i$ for $i\in[m]$;
    \item on input $(i,b,|\psi\rangle_{\rA\rB})$ for $i \in [m]$ and $b \in \bit$, it returns $[(\mathcal{V}_{i})_{\rA} \otimes I_{\rB}] |\psi\rangle_{\rA \rB}$ if $b=0$ and $[(\mathcal{V}_{i}^\dagger)_{\rA} \otimes I_{\rB}] |\psi\rangle_{\rA \rB}$ if $b = 1$ where $\rA$ is $m$-qubit register and $\mathcal{V}_{i} \coloneqq I^{\otimes{(i-1)}} \otimes V_{i} \otimes I^{\otimes (m-i)}$.
\end{enumerate}
Alternatively, $E$ returns the oracle access to $(V_1,...,V_m)$ on the input oracle access $(U_1,...,U_n)$, denoted by $(V_1,...,V_m) \gets E(U_1,...,U_n).$

The security requires that for any oracle QPT algorithm $\cA$, it holds that
\begin{align}
\left|\Exp_{\substack{\{U_i\} \\  (V_i)_{i\in[m]}\gets E(\{U_i\}_{i\in [n]})}}
\left[1 \gets \cA^{V_1 ,...,V_m}(1^\secp)\right]    
-\Exp_{\{W_i\}}
[1 \gets \cA^{W_1,..., W_m}(1^\secp)]    
\right|=\negl(\secp)
\label{eqn:oPRUE:Ext-vs-Ideal}
\end{align}
where $U_1,...,U_n,W_1,...,W_m$ are independently sampled from the Haar measure $\mu_1$ over single-qubit unitaries.
\end{definition}

\ifnum\fullversion=0
The following lemma is proven in the full version of this paper.
\else
The following lemma is proven in \cref{sec:defered3}.
\fi

\begin{lemma} \label{lem:PRUE length extionsion}
If there exist  $(n+1,n)$-$\otimes$PRUEs, 
 then there exist $(m,n)$-$\otimes$PRUEs for any polynomials $m > n$. 
\end{lemma}

\subsection{Classical-accessible $\otimes$PRUFs from $\otimes$PRUs and $\otimes$PRUEs}

We can show that classical-accessible $\otimes$PRUFs are constructed from $\otimes$PRUs and $\otimes$PRUEs following the GGM paradigm. Whether we can prove the quantum-accessible security of the same construction following \cite{FOCS:Zhandry12} is unclear.

\begin{theorem}
    If $\otimes$PRUs and $\otimes$PRUEs exist, then classical-accessible $\otimes$PRUFs exist.
\end{theorem}
\cref{lem:PRUE length extionsion} with the following lemma proves the theorem.

\begin{lemma}[$\otimes$PRUF from $\otimes$PRU and $(2n,n)$-$\otimes$PRUE] 
Let $G$ be a $\otimes$PRU with $n$ single-qubit unitary outputs and $E$ a $(2n,n)$-$\otimes$PRUE.
Let $E_0(\{U_i\}_{i\in[n]})$ and $E_1(\{U_i\}_{i\in[n]})$ denote the first and second half of $E(\{U_i\}_{i\in[n]})$, respectively.  
The construction of classical-accessible $\otimes$PRUF $(\keygen,F)$ is summarized as follows: 
\begin{itemize}
\item $\keygen$: This is the same as that of the $\otimes$PRU $G$.
\item $F(k,x,b,|\psi\rangle_{\rA\rB})$ for $x = (x_1,\dots,x_\ell) \in \bit^\ell$: 
Prepare $(U_i)_{i\in[n]} \gets G(k)$. 
Prepare $(V_i)_{i\in[n]} = E_{x_{\ell}} \big(E_{x_{\ell-1}} \big(\dots (E_{x_2}(E_{x_1}(\{U_i\}_{i\in[n]}))) \dots \big) \big)$. 
On input $|\psi\rangle_{\rA\rB}$, it returns 
\[
 |\psi'\rangle \coloneqq 
 \begin{cases}
 [V_1\otimes \dots \otimes V_n \otimes I_{\rB}] |\psi\rangle_{\rA\rB}& \text{if $b=0$} \\ 
 [V_1^\dagger \otimes \dots \otimes V_n^\dagger \otimes I_{\rB}] |\psi\rangle_{\rA\rB} & \text{if $b=1$} \\ 
 \end{cases}
\]
\end{itemize}
\end{lemma}
\begin{proof}
We show the security of $\otimes$PRUF following the standard method \cite{JACM:GolGolMic86}. 

Fix an adversary $\cA$.
For a string $x\in \{0,1\}^\ell$ and $0\le j\le \ell$, we write $x_{[1,j]}=x_1\|...\|x_j\in \{0,1\}^j$ be the $j$-bit prefix of $x$. We treat $x_{[1,0]}$ as an empty string $\emptyset.$

We consider the following hybrid games:
\begin{itemize}
\item $\mathsf{Real}$: Generate $k \gets \keygen(1^\secp)$ and run $\cA$ with an oracle $F(k,\cdot,\cdot,\cdot)$. 
\item $\mathsf{Hybrid}_j$ for $j=0,\dots,\ell$: Run $\cA$ with an oracle defined as follows: 
\begin{enumerate}
\item Receive the input $x \in \bit^\ell$, $b \in \bit$, and $|\psi\rangle_{\rA\rB}$. 
\item If $j=0$, choose $V_{\emptyset,i} \gets \mu_1$ for $i\in[n]$.
\item If $j\geq 1$ and a prefix $x_{[1,j]} = x_1 \| \dots \| x_j \in \bit^j$ is never seen before in any previous queries, then choose $V_{x_{[1,j]},i} \gets \mu_1$ for $i\in[n]$. 
\item Define 
\[ 
 \mathcal{V}_x \coloneqq E_{x_\ell}\big(E_{x_{\ell-1}}\big( \dots E_{x_{j+1}}\big( \{V_{x_{1..j},i}\}_{i\in[n]}\big) \dots \big)\big). 
\]
\item If $b = 0$, return $|\psi'\rangle \coloneqq \left[ \left(\mathcal{V}_{x} \right)_\rA \otimes I_\rB \right] |\psi\rangle_{\rA\rB}$; 
otherwise, return $|\psi'\rangle \coloneqq \left[ \left(\mathcal{V}_{x}^{\dagger}\right)_\rA \otimes I_\rB \right] |\psi\rangle_{\rA\rB}$.
\end{enumerate}
\item $\mathsf{Ideal}$: Run $\cA$ with an oracle defined as follows: 
\begin{enumerate}
\item Receive $x \in \bit^\ell$, $b \in \bit$, and $|\psi\rangle_{\rA\rB}$. 
\item If a query $x \in \bit^\ell$ is never queried before, then choose $V_{x,i} \gets \mu_1$ for $i\in[n]$ and define $\mathcal{V}_x \coloneqq \bigotimes_{i\in[n]} V_{x,i}$. 
\item If $b=0$, return $|\psi'\rangle \coloneqq \left[ \left(\mathcal{V}_{x}\right)_\rA \otimes I_\rB \right] |\psi\rangle_{\rA\rB}$;
otherwise, return $|\psi'\rangle \coloneqq \left[ \left(\mathcal{V}_{x}^{\dagger}\right)_\rA \otimes I_\rB \right] |\psi\rangle_{\rA\rB}$.
\end{enumerate}
\end{itemize}
It is easy to check if $\mathsf{Hybrid}_{\ell}$ is the same as $\mathsf{Ideal}$, which is the same as the ideal security, except for lazily sampling $\mathcal V_x$.

\ifnum\fullversion=0
The proofs of the following lemmas can be found in the full version.
\else
The following two lemmas, proven in \cref{sec:defered3}, complete the proofs. 
\fi
\end{proof}

\begin{lemma} \label{lem:oPRU+oPRUE->oPRUF:Real-vs-Hybrid0}
$\mathsf{Real}$ is computationally indistinguishable from $\mathsf{Hybrid}_0$ if $G$ is $\otimes$PRU.
\end{lemma}

\begin{lemma} \label{lem:oPRU+oPRUE->oPRUF:Hybrids}
For $j=0,\dots,\ell-1$, 
$\mathsf{Hybrid}_j$ and $\mathsf{Hybrid}_{j+1}$ is computationally indistinguishable if $E$ is $\otimes$PRUE. 
\end{lemma}

\section{Applications}
In this section, we construct several applications from $\otimes$PRUs and $\otimes$PRUFs.
We note that classical-accessible $\otimes$PRUFs are sufficient in all of the applications, making the output states unentangled. The quantum-accessible one just strengthens the security.

\subsection{One-Time SKE with $\otimes\mathsf{ct}$ from $\otimes$PRUs}
\begin{definition}[One-Time SKE with $\otimes\mathsf{ct}$]
A one-time secret-key encryption (SKE) with $\otimes\mathsf{ct}$ is a set $(\KeyGen,\Enc,\Dec)$    
of algorithms that work as follows.
\begin{itemize}
    \item 
    $\KeyGen(1^\secp)\to\sk:$
    It is a QPT algorithm that takes the security parameter $1^\secp$ as input and outputs a classical secret key $\sk$.
    \item 
    $\Enc(\sk,m)\to\ct:$
    It is a QPT algorithm that takes the plain text $m\in\bit^n$ and $\sk$ as input 
    and outputs a quantum ciphertext $\ct$, which is a tensor product of single-qubit states.
    Here $n$ is longer than the length of $\sk$.
    \item 
    $\Dec(\sk,\ct)\to m:$
    It is a QPT algorithm that takes $\sk$ and $\ct$ as input 
    and outputs $m$.
\end{itemize}
We require the following two properties.

\paragraph{\bf Perfect Correctness.}
For any $m\in\bit^n$,
\begin{align}
\Pr[m\gets\Dec(\sk,\ct):\sk\gets\KeyGen(1^\secp),\ct\gets\Enc(\sk,m)]=1.    
\end{align}

\paragraph{\bf Security.}
For any QPT adversary $\cA$, any polynomial $t$, and any plaintexts $m_0,m_1\in\bit^n$, 
\begin{align}
&\left|
\Pr\left[1\gets\cA(1^\secp,\ct^{\otimes t}):
\begin{array}{cc}
\sk\gets\KeyGen(1^\secp)\\
\ct^{\otimes t}\gets\Enc(\sk,m_0)^{\otimes t}
\end{array}
\right]\right.\\
&-\Pr
\left.\left[
1\gets\cA(1^\secp,\ct^{\otimes t}):
\begin{array}{cc}
\sk\gets\KeyGen(1^\secp)\\
\ct^{\otimes t}\gets\Enc(\sk,m_1)^{\otimes t}
\end{array}
\right]
\right|
\le\negl(\secp).    
\end{align}
\end{definition}

\begin{theorem}
If stretching $\otimes$PRUs exist, then one-time SKE with $\otimes\mathsf{ct}$ exist.
\end{theorem}
\begin{proof}
Let $(\KeyGen',G)$ be a stretching $\otimes$PRU.    
From it, we construct a one-time SKE with $\otimes\mathsf{ct}$ $(\KeyGen,\Enc,\Dec)$ as follows.
\begin{itemize}
    \item 
    $\KeyGen(1^\secp)\to\sk:$
    Run $k\gets\KeyGen'(1^\secp)$.
    Output $\sk\coloneqq k$.
    \item 
    $\Enc(\sk,m)\to\ct:$
    Parse $\sk=k$.
    Run $\mathcal{U}_k|m\rangle\gets G(k,0,|m\rangle)$,
    where $\mathcal{U}_k\coloneqq \bigotimes_{i\in[n]}U_{k,i}$ and $U_{k,i}$ is a single-qubit unitary.
    Output $\ct\coloneqq \mathcal{U}_k|m\rangle$.
    \item 
    $\Dec(\sk,\ct)\to m:$
    Parse $\sk=k$ and $\ct=\mathcal{U}_k|m\rangle$.
    Run 
    $|m\rangle\gets G(k,1,\mathcal{U}_k|m\rangle)$.
    Output $m$.
\end{itemize}
Perfect correctness is obvious. 
The ciphertext is clearly a tensor product of single-qubit states.
The security is from the security of the $\otimes$PRU as follows: 
\begin{align}
    &\Exp_{k}\left[\left(\mathcal U_k \ketbra{m_0} \mathcal U_k^{\dagger}\right)^{\otimes t}\right]
    \\&\approx_c \Exp_{V_1,...,V_n \gets \mu_1}\left[\left(\mathcal V \ketbra{m_0} \mathcal V^{\dagger}\right)^{\otimes t}\right]
    \\
    &=  \Exp_{V_1,...,V_n \gets \mu_1}\left[\left(\mathcal V\cdot X^{\otimes (m_0 \oplus m_1)}\ketbra{m_1} (X^\dagger)^{\otimes (m_0 \oplus m_1)}\mathcal \cdot \mathcal V^{\dagger}\right)^{\otimes t}\right]
    \\
    &=\Exp_{V_1,...,V_n \gets \mu_1}\left[\left(\mathcal V\ketbra{m_1} \mathcal V^{\dagger}\right)^{\otimes t}\right]
    \\
    &\approx_c
    \Exp_{k}\left[\left(\mathcal U_k \ketbra{m_1} \mathcal U_k^{\dagger}\right)^{\otimes t}\right],
\end{align}
where we use the $\otimes$PRU security in the first and last $\approx_c$, which denotes the computational indistinguishability.
In the middle, we use the right-invariant property of the Haar measure. Here, $\mathcal V = (V_1\otimes ... \otimes V_n)$ and
we write $X^{\otimes x}:=X^{x_1}\otimes ... \otimes X^{x_n}$ for $x=(x_1\|...\|x_n)\in \{0,1\}^n$.
\end{proof}

\subsection{IND-CPA SKE with $\otimes\mathsf{ct}$ from $\otimes$PRUFs}
\begin{definition}[IND-CPA SKE with $\otimes\mathsf{ct}$]
An IND-CPA secret-key encryption (SKE) with $\otimes\mathsf{ct}$ is a set $(\KeyGen,\Enc,\Dec)$    
of algorithms that work as follows.
\begin{itemize}
    \item 
    $\KeyGen(1^\secp)\to\sk:$
    It is a QPT algorithm that takes the security parameter $1^\secp$ as input and outputs a classical secret key $\sk$.
    \item 
    $\Enc(\sk,m)\to\ct:$
    It is a QPT algorithm that takes a plain text $m\in\bit^n$ and $\sk$ as input 
    and outputs a quantum ciphertext $\ct$, which is a tensor product of single-qubit states. 
    \item 
    $\Dec(\sk,\ct)\to m:$
    It is a QPT algorithm that takes $\sk$ and $\ct$ as input 
    and outputs $m$.
\end{itemize}
We require the following two properties.

\paragraph{\bf Perfect Correctness.}
For any $m\in\bit^n$,
\begin{align}
\Pr[m\gets\Dec(\sk,\ct):\sk\gets\KeyGen(1^\secp),\ct\gets\Enc(\sk,m)]=1.    
\end{align}

\paragraph{\bf Security.}
For any QPT adversary $\cA$,
\begin{align}
\Pr\left[b=b':
\begin{array}{r}
\sk\gets\KeyGen(1^\secp)\\
(m_0,m_1,\st)\gets\cA^{\Enc(\sk,\cdot)}\\
b\gets\bit\\
\ct\gets\Enc(\sk,m_b)\\
b'\gets\cA^{\Enc(\sk,\cdot)}(\st,\ct)
\end{array}
\right]    
\le\frac{1}{2}+\negl(\secp),
\end{align}
where $\cA$ can only classically query $\Enc(\sk,\cdot)$.
\end{definition}

\begin{theorem}
If weak classical-accessible $\otimes$PRUFs exist, then IND-CPA SKE with $\otimes\mathsf{ct}$ exist.
\end{theorem}
\begin{proof}
Let $(\KeyGen',F)$ be a weak $\otimes$PRUF.    
From it, we construct an IND-CPA SKE with $\otimes\mathsf{ct}$ $(\KeyGen,\Enc,\Dec)$ as follows.
\begin{itemize}
    \item 
    $\KeyGen(1^\secp)\to\sk:$
    Run $k\gets\KeyGen'(1^\secp)$.
    Output $\sk\coloneqq k$.
    \item 
    $\Enc(\sk,m)\to\ct:$
    Parse $\sk=k$.
    Choose $x\gets\bit^\ell$.
    Run $\mathcal{U}_{k,x}|m\rangle\gets F(k,x,0,|m\rangle)$,
    where $\mathcal{U}_{k,x}\coloneqq \bigotimes_{i\in[n]}U_{k,x,i}$ and $U_{k,x,i}$ is a single-qubit unitary.
    Output $\ct\coloneqq |x\rangle\otimes\mathcal{U}_{k,x}|m\rangle$.
    \item 
    $\Dec(\sk,\ct)\to m:$
    Parse $\sk=k$ and $\ct=|x\rangle\otimes\mathcal{U}_{k,x}|m\rangle$.
    Run 
    $|m\rangle\gets F(k,x,1,\mathcal{U}_{k,x}|m\rangle)$.
    Output $m$.
\end{itemize}
Perfect correctness is obvious. 
The ciphertexts are clearly tensor products of single-qubit states.

The security is proven as follows: By the weak $\otimes$PRUF security, we can use $R(\cdot,\cdot,\cdot)$ instead of $F(k,\cdot,\cdot,\cdot)$ up to a negligible difference, where $R$ denotes the ideal functionality of $\otimes$PRUFs with randomly chosen input.
Furthermore, for the $q$-query adversary, with probability $O(q^2/2^\ell)=\negl(\lambda)$ given $\ell = \omega(\log \lambda)$, the random choices of $x$ in $\Enc$ never collide. Let $S$ be the set of previously seen $x$'s.
Given this condition,
the ciphertext $\ct$ looks from the adversary's view as follows:
\begin{align}
    &\Exp_{x \gets \{0,1\}^\ell \setminus S}\left[\ketbra{x}\otimes\Exp_{V_{x,1},...,V_{x,n} \gets \mu_1}\left[\mathcal V_x \ketbra{m_0} \mathcal V_x^{\dagger}\right]\right]
    \\
    &=\Exp_{x \gets \{0,1\}^\ell \setminus S}\left[\ketbra{x}\right]\otimes\Exp_{V_{x,1},...,V_{x,n} \gets \mu_1}\left[\mathcal V_x \ketbra{m_0} \mathcal V_x^{\dagger}\right]
    \\
    &=\Exp_{x \gets \{0,1\}^\ell \setminus S}\left[\ketbra{x}\right]\otimes  \Exp_{V_{x,1},...,V_{x,n} \gets \mu_1}\left[\mathcal V_x\cdot X^{\otimes (m_0 \oplus m_1)}\ketbra{m_1} (X^\dagger)^{\otimes (m_0 \oplus m_1)}\mathcal \cdot \mathcal V_x^{\dagger}\right]
    \\
    &=\Exp_{x \gets \{0,1\}^\ell \setminus S}\left[\ketbra{x}\right]\otimes\Exp_{V_{x,1},...,V_{x,n} \gets \mu_1}\left[\mathcal V_x\ketbra{m_1} \mathcal V_x^{\dagger}\right]
    \\
    &=\Exp_{x \gets \{0,1\}^\ell \setminus S}\left[\ketbra{x}\otimes\Exp_{V_{x,1},...,V_{x,n} \gets \mu_1}\left[\mathcal V_x \ketbra{m_1} \mathcal V_x^{\dagger}\right]\right]
\end{align}
where $\mathcal V_x = (V_{x,1}\otimes...\otimes V_{x,n}) $ because $x$ is never queried before and given that independent of $x$. 
This shows that the adversary cannot distinguish the two cases up to negligible advantage, proving the security.
\end{proof}

\subsection{EUF-CMA MACs with $\otimes\mathsf{tag}$ from $\otimes$PRUFs}
\begin{definition}[EUF-CMA MACs with $\otimes\mathsf{tag}$]
An EUF-CMA MAC with $\otimes\mathsf{tag}$ is a set $(\KeyGen,\Tag,\Ver)$ of algorithms such that
\begin{itemize}
    \item 
    $\KeyGen(1^\secp)\to\sigk:$
    It is a QPT algorithm that, on input the security parameter $1^\secp$, outputs a classical signing key $\sigk$.
    \item 
    $\Tag(\sigk,m)\to\tau:$
    It is a QPT algorithm that, on input $\sigk$ and a classical message $m\in\bit^\ell$, 
    outputs an $n$-qubit quantum tag state $\mathsf{tag}$, which is a tensor product of single-qubit states.
    \item 
    $\Ver(\sigk,m,\rho)\to\top/\bot:$
    It is a QPT algorithm that, on input $\sigk$, $m$, and a quantum state $\rho$, outputs $\top/\bot$.
\end{itemize}
   We require the following two properties.
   
   \paragraph{\bf Perfect correctness.}
   For any $m\in\bit^\ell$,
   \begin{align}
    \Pr\left[\top\gets\Ver(\sigk,m,\mathsf{tag}):
    \begin{array}{rr}
    \sigk\gets\KeyGen(1^\secp)\\
    \mathsf{tag}\gets\Tag(\sigk,m)
    \end{array}
    \right]=1. 
   \end{align}

   \paragraph{\bf EUF-CMA security.}
   For any QPT adversary $\cA$,
   \begin{align}
    \Pr\left[\top\gets\Ver(\sigk,m^*,\rho):
    \begin{array}{rr}
    \sigk\gets\KeyGen(1^\secp)\\
    (m^*,\rho)\gets\cA^{\mathsf{Tag}(\sigk,\cdot)}(1^{\lambda})
    \end{array}
    \right]\le\negl(\secp), 
   \end{align}
   where $\cA$ queries the oracle only classically, and 
   $m^*$ is never queried by $\cA$ before.
\end{definition}

\begin{theorem}
If $\otimes$PRUFs exist, then
EUF-CMA MACs with $\otimes\mathsf{tag}$ exist.  
\end{theorem}

\begin{proof}
Let $(\KeyGen',F)$ be a $\otimes$PRUF with output length $n \ge \lambda$ which can be assumed without loss of generality by \cref{rem: input-output tradeoff}.    
From it, we construct an EUF-CMA-secure MAC $(\KeyGen,\Tag,\Ver)$ as follows.
\begin{itemize}
    \item 
    $\KeyGen(1^\secp)\to\sk:$
    Run $k\gets\KeyGen'(1^\secp)$.
    Output $\sigk\coloneqq k$.
    \item 
    $\Tag(\sigk,m)\to\tau:$
    Parse $\sigk=k$.
    Run $\mathcal{U}_{k,m}|0^n\rangle\gets F(k,m,0,|0^n\rangle)$,
    where $\mathcal{U}_{k,m}\coloneqq \bigotimes_{i\in[n]}U_{k,m,i}$ and $U_{k,m,i}$ is a single-qubit unitary.
    Output $\tau\coloneqq \mathcal{U}_{k,m}|0^n\rangle$.
    \item 
    $\Ver(\sigk,m,\tau)\to \top/\bot:$
    Parse $\sigk=k$ and $\tau$.
    Run 
    $F(k,m,1,\tau)$, and measure the output state in the computational basis.
    If all the results are 0, output $\top$.
    Otherwise, output $\bot$.
\end{itemize}
Perfect correctness is obvious. 
The tags are clearly a tensor product of single-qubit states. 

We sketch the security proof. 
By the $\otimes$PRUF security, 
we can replace the $\otimes$PRF 
$F(k,\cdot,\cdot,\cdot)$ by the ideal functionality $R(\cdot,\cdot,\cdot)$. By definition, 
$m^*$ is never queried by the adversary so that $\mathcal V_{m^*}=V_{m^*,1}\otimes ...\otimes V_{m^*,n}$ looks the product of single-qubit Haar random unitaries from $\cA$'s view. This makes the corresponding ${\sf tag}$ as the product of single-qubit Haar random state. The probability that any guess by $\cA$ passes the verification is $1/2^n=\negl(\lambda)$, so that the overall advantage must be $\negl(\lambda).$
\end{proof}

\subsection{$\otimes$OWSGs from One-Time SKE with $\otimes\mathsf{ct}$}
We introduce product OWSGs ($\otimes$OWSGs), which are a variant of OWSGs~\cite{C:MorYam22} where the one-way states are product states.
\begin{definition}[Product One-Way States Generators ($\otimes$OWSGs)]
    A product one-way states generator ($\otimes$OWSG) is a set 
    $(\KeyGen,\StateGen,\Ver)$ 
    of algorithms 
    such that
    \begin{itemize}
        \item $\KeyGen(1^\secp)\to k:$ It is a QPT algorithm that, on input the security parameter $1^\secp$, outputs a classical key $k$.
        \item $\StateGen(k)\to\phi_k:$ It is a QPT algorithm that, on input $k$, outputs a quantum state $\phi_k=\bigotimes_{i=1}^n\phi_{k,i}$,
        where each $\phi_{k,i}$ is a single-qubit state.
        \item $\Ver(k',\phi_k)\to\top/\bot:$ It is a QPT algorithm that, on input $\phi_k$ and a bit string $k'$, outputs $\top$ or $\bot$.
    \end{itemize}
    We require the following properties.
    
    \paragraph{\bf Perfect Correctness.}
    \begin{align}
        \Pr[\top\gets\Ver(k,\phi_k):k\gets\KeyGen(1^\secp),\phi_k\gets\StateGen(k)]=1.
    \end{align}

    \paragraph{\bf Security.}
    For any QPT adversary $\cA$ and any polynomial $t$,
    \begin{align}
        \Pr\left[
        \top\gets\Ver(k',\phi_k):
        \begin{array}{c}
        k\gets\KeyGen(1^\secp)\\
        \phi^{\otimes t}_k\gets\StateGen(k)^{\otimes t}\\
        k'\gets\cA(1^\secp,\phi^{\otimes t}_k)
        \end{array}
        \right]\le\negl(\secp).
    \end{align}
    Here, $\phi^{\otimes t}_k\gets\StateGen(k)^{\otimes t}$
    means that the $\StateGen$ algorithm is run $t$ times.
\end{definition}

\begin{theorem}
If one-time-secure SKE with $\otimes\mathsf{ct}$ exist, then $\otimes$OWSGs exist.    
\end{theorem}

\begin{proof}
In \cite{TQC:MorYam24}, weak OWSGs are defined\footnote{The security of weak OWSGs is as follows: there exists a polynomial $p$ 
such that for any QPT adversary $\cA$ and any polynomial $t$,
the probability that $\cA$ wins given $t$ copies of the state is less than $1-\frac{1}{p(\secp)}$.}, 
and they are shown to be existentially equivalent to OWSGs.
In a similar way, we can define weak $\otimes$OWSGs and can show that they are existentially equivalent to $\otimes$OWSGs.
Therefore we construct weak $\otimes$OWSGs from one-time SKE with $\otimes\mathsf{ct}$.

The construction is similar to that of OWSGs from one-times SKE shown in \cite{TQC:MorYam24}. 
Let $(\KeyGen',\Enc,\Dec)$ be a one-time SKE with $\otimes\mathsf{ct}$ for $n$-bit messages. 
From it, we construct a weak $\otimes$OWSG $(\KeyGen,\StateGen,\Ver)$    
as follows.
\begin{itemize}
    \item 
    $\KeyGen(1^\secp)\to k:$
    Run $\sk\gets\KeyGen'(1^\secp)$.
    Choose $m\gets\bit^n$.
    Output $k\coloneqq(\sk,m)$.
    \item
    $\StateGen(k)\to\phi_k:$
    Parse $k=(\sk,m)$.
    Run $\ct_{\sk,m}\gets\Enc(\sk,m)$.
    Output $\phi_k\coloneqq \ct_{\sk,m}\otimes|m\rangle\langle m|$.
    \item
    $\Ver(k',\phi_k)\to\top/\bot:$
    Parse $k'=(\sk',m')$.
    Parse $\phi_k=\ct_{\sk,m}\otimes|m\rangle\langle m|$.
    Run $m''\gets\Dec(\sk',\ct_{\sk,m})$.
    If $m''=m'=m$, output $\top$. Otherwise, output $\bot$.
\end{itemize}
The correctness is clear.
Let us show the security. Assume that it is not secure.
It means that for any polynomial $p$ there exist a QPT adversary $\cA$ and a polynomial $t$ such that
\begin{eqnarray}
\Pr
\left[
    m'= m''=m:
    \begin{array}{ll}
    \sk\gets\KeyGen'(1^\secp)\\
    m\gets\bit^n\\
    \ct_{\sk,m}\gets\Enc(\sk,m)\\
    (\sk',m')\gets\cA(\ct_{\sk,m}^{\otimes t}\otimes |m\rangle\langle m|^{\otimes t})\\
    m''\gets\Dec(\sk',\ct_{\sk,m})
    \end{array}
    \right]\ge1-\frac{1}{p(\secp)}
    \label{eq:OWSGfromQPOTP1}
    \end{eqnarray}
    for infinitely many $\secp\in\mathbb{N}$.
    From this $\cA$, we construct a QPT adversary $\mathcal{B}$ that breaks the security of the one-time SKE as follows.
    Let $m_0,m_1\in\bit^n$.
   \begin{enumerate}
       \item
       Get $\ct_{\sk,m_b}^{\otimes t+1}$ as input.
       \item
      Run $(\sk',m')\gets\cA(\ct_{\sk,m_b}^{\otimes t}\otimes|m_0\rangle\langle m_0|^{\otimes t})$. 
      \item
     Run $m''\gets\Dec(\sk',\ct_{k,m_b})$. 
     If $m'=m''=m_0$, output $b'=0$.
     Otherwise, output $b'=1$.
   \end{enumerate} 
   It is clear that $\Pr[b'=0|b=0]$ is equivalent to the left-hand-side of Eq.~(\ref{eq:OWSGfromQPOTP1}).
   On the other hand,
   \begin{eqnarray*}
&&   \Pr[b'=0|b=1]\\
&=&
\frac{1}{2^{2n}}\sum_{m_0,m_1,\sk,\sk'}
   \Pr[\sk\gets\KeyGen'(1^\secp)]
   \Pr[\sk'\gets\cA(\ct_{\sk,m_1}^{\otimes t}\otimes|m_0\rangle\langle m_0|^{\otimes t})]\\
&&\times    \Pr[x_0 \gets\Dec(\sk',\ct_{\sk,m_1})]\\
&\le&\frac{1}{2^{2n}}\sum_{m_0,m_1,\sk,\sk'}
   \Pr[\sk\gets\KeyGen'(1^\secp)]
   \Pr[m_0 \gets\Dec(\sk',\ct_{\sk,m_1})]\\
 &=&\frac{1}{2^{2n}}\sum_{m_1,\sk,\sk'}
   \Pr[\sk\gets\KeyGen'(1^\secp)]
   \sum_{m_0}\Pr[m_0 \gets\Dec(\sk',\ct_{\sk,m_1})]\\
  &=&\frac{1}{2^{2n}}\sum_{m_1,\sk,\sk'}
   \Pr[\sk\gets\KeyGen'(1^\secp)]\\
&=&\frac{2^\kappa}{2^n}
\le\frac{1}{2},
   \end{eqnarray*}
   where $\kappa$ is the key length.
   Therefore 
$|\Pr[b'=0|b=0]-\Pr[b'=0|b=1]|$ is non-negligible, which means that the $\mathcal{B}$ breaks the security of
the one-time SKE.
\end{proof}

\subsection{EV-OWPuzzs from $\otimes$OWSGs}
\begin{definition}[EV-OWPuzzs]
An efficient-verifier one-way puzzle (EV-OWPuzz) is a set $(\Samp,\Ver)$ of algorithms that work as follows.
\begin{itemize}
    \item 
    $\Samp(1^\secp)\to(\ans,\puzzle):$
    It is a QPT algorithm that takes the security parameter $1^\secp$ as input, and outputs two bit strings
    $\ans$ and $\puzzle$.
    \item 
    $\Ver(\ans,\puzzle)\to\top/\bot:$
    It is a QPT algorithm that takes $\puzzle$ and $\ans$ as input, and outputs $\top/\bot$.
\end{itemize}
We require the following two properties.

\paragraph{\bf Correctness.}
\begin{align}
\Pr[\top\gets\Ver(\ans,\puzzle):(\ans,\puzzle)\gets\Samp(1^\secp)]\ge1-\negl(\secp).    
\end{align}

\paragraph{\bf Security.}
For any QPT adversary $\cA$,
\begin{align}
\Pr[\top\gets\Ver(\ans',\puzzle):(\ans,\puzzle)\gets\Samp(1^\secp),\ans'\gets\cA(1^\secp,\puzzle)]\le\negl(\secp).    
\end{align}
\end{definition}

\begin{theorem}
If $\otimes$OWSGs exist, then EV-OWPuzzs exist.    
\end{theorem}

\begin{proof}
Let $(\KeyGen,\StateGen,\Ver')$ be a $\otimes$OWSG. From it, we construct an EV-OWPuzz $(\Samp,\Ver)$ as follows.    
\begin{itemize}
    \item 
    $\Samp(1^\secp)\to (\ans,\puzzle):$
    Run $k\gets\KeyGen(1^\secp)$.
    Run $\bigotimes_{i\in[n]}\phi_{k,i}\gets\StateGen(k)$ sufficiently-many times.
    Do the tomography (\cref{thm:state_tomography}) $m$ times to get the classical description 
    $[\phi_{k,i}]^{(j)}$ that is $\epsilon$-approximation of $\phi_{k,i}$ for each $i\in[n]$ and $j\in [m]$ for sufficiently small $\epsilon$.
    Output $\ans\coloneqq k$ and $\puzzle\coloneqq \{[\phi_{k,i}]^{(j)}\}_{i\in[n],j\in [m]}$.
    \item 
    $\Ver(\ans,\puzzle)\to\top/\bot:$
    Parse $\ans= k'$ and $\puzzle= \{[\phi_{k,i}]^{(j)}\}_{i\in[n],j\in [m]}$.
    Generate $\phi_k^{(j)}\coloneqq\bigotimes_{i\in[n]}\phi^{(j)}_{k,i}$.
    Run $\Ver'(k',\phi_k^{(j)})$ for all $j\in[m]$ and output $\top$ if at least $1/2$ of the outputs are $\top$. Otherwise, outputs $\bot$.
\end{itemize}
Correctness is shown by the concentration inequality (\cref{lem: Chernoff}).
Security is also straightforward from the security of the $\otimes$OWSG.
\end{proof}

\section{Separation of QPRGs from $\otimes$PRUFs}\label{sec: sep QPRG}

\ifnum\fullversion=0
We prove the following theorem in the full version of this paper.
\begin{theorem}\label{thm:sepfromclassical}
There exists a unitary oracle relative to which there exist $\otimes$PRUFs but no negligible-error QPRGs exist.
\end{theorem}
\else
In this section, we show a quantum oracle world where $\otimes$PRUFs exist, while any constructions of QPRGs must suffer from an inverse-polynomially large correctness (or pseudodeterminism) error.

The main theorem of this section is as follows.
\begin{theorem}\label{thm:sepfromclassical}
There exists a unitary oracle relative to which there exist $\otimes$PRUFs but no negligible-error QPRGs exist.
\end{theorem}

\subsection{Oracles} 
Consider a family of single-qubit unitaries $\mathfrak U=\{U_x\}_{x\in \{0,1\}^*}$ that is defined for each bit string $x$. 
We define a family of oracles $O_{\mathfrak U}:=\{O_{\mathfrak U}^\lambda\}_{\lambda}$ that acts as follows:
On the input query $\ket{\rho}_{\mathbf{AB}}$ over two registers $\mathbf A$ and $\mathbf B$, where $\mathbf A$ consists of $\lambda+2$ qubits, the oracle $O^\lambda$ returns
\begin{align}\label{eqn: Q1U oracle}
    \left[\left(\sum_{x\in\{0,1\}^\lambda,b\in\{0,1\}} \ketbra{x,b} \otimes (U_x)^{1-2b}\right)_{\mathbf A} \otimes  I_{\mathbf B}\right] \ket{\rho}_{\mathbf{AB}}.
\end{align}
We call $O_{\mathfrak U}$ the quantum single-qubit unitary (Q1U) oracle. 
We define a uniform random distribution over Q1U oracles by independently sampling each $U_x$ from $\mu_1$.
If $\mathfrak U$ is sampled from the uniform random distribution,
we call the oracle $O_{\mathfrak U}$ the quantum single-qubit Haar random unitary oracle (Q1HRO). 
We occasionally omit the subscript $\mathfrak U$ and write $O=\{O^\lambda\}$ to denote a Q1U oracle.

We also consider an oracle $\PSPACE$ for the $\PSPACE$-complete problem.
Our oracle will be a pair $(O,\PSPACE)$ where $O$ is a delicately chosen Q1U oracle. The choice of $O$ will be described in \cref{subsec: oracle_construction}.

For a family of Q1U oracle $O = \{O^\lambda\}_{\lambda}$ and integers $a<b$, we write $O[a,b]$ to denote the partial Q1U oracle $\{O^\lambda\}_{\lambda \in [a,b]}$. Let $\mathcal O[a,b]$ be the set of all partial oracles $O[a,b]$. 
Also, for any $O\in \mathcal O[a,b]$, we define ${\sf Q1U}[O]$ be the set of all Q1U oracles that match $O$ for all input length $\lambda \in [a,b]$. The set ${\sf Q1U}[O]$ has a natural probability measure, denoted by $\mu_{{\sf Q1U}[O]}$, defined by the product Haar measure.

The following lemma says that if one can extract a classical bit from most of the Q1U oracles, then it must be independent of the oracle with high probability.

\begin{lemma}\label{lem: classical_bit_independent_Q1HRO}
    Let $O \in \mathcal O[a,b]$ be a partial Q1U oracle for any constant $0<a<b$.
    Let $\cA^{S,\PSPACE}$ be a $T$-query QPT oracle algorithm where $S \in {\sf Q1U}[O]$.
    Suppose that there exist $b_{S} \in \bit$ for each $S \in {\sf Q1U}[O]$ such that
    \begin{align}\label{eqn: condition_removingoracle}
        \Pr_{S\gets \mu_{{\sf Q1U}[O]}}\left[\Pr(\cA^{S,\PSPACE}(1^\lambda) \to b_{S} )\ge \frac 23\right]=1-\epsilon.
    \end{align}
    Then, there exists $b\in\bit$ such that 
    \begin{align}
        \Pr_{S}\left(b=b_S \right)\ge 1-c \cdot T \epsilon
    \end{align}
    for some universal constant $c>0$.
\end{lemma}

\ifnum\fullversion=0
The proof is deferred to the full version.
\else
The proof is deferred to \cref{subsec:sep_deferred_proofs}.
\fi

\subsection{Construction of $\otimes$PRUFs}\label{subsec: construction A}
We first describe the construction of $\otimes$PRUFs. 
For a Q1U oracle $O_{\mathfrak U}=\{O^\lambda\}$ parameterized by $\mathfrak U=\{U_x\}_{x\in \{0,1\}^*}$, 
we define the following $\otimes$PRUFs, denoted by {\sf Construction A}, where the key length and input length are
$|k|=|x|=\lambda$ and the output length is $n=2^{\lfloor \log_2 \lambda\rfloor}\le \lambda$.

\begin{description}
    \item[$\keygen(1^\lambda)\to k$:] It outputs a uniform random string $k\in\{0,1\}^\lambda$.
    \item[$F^{O_\mathfrak{U}}(k,x,b,\ket{\psi}_{\bf AB})$:] 
    For each $i\in[n]$, let $V_{k,x,i}:=U_{k\|x\|i}$ and apply $V_{k,x,i}^{1-2b}$ on the $i$-th bit of the register $\bf A$.\footnote{We encode $i\in[n]$ by the
$\lfloor\log_2\lambda\rfloor$-bit binary representation of $i-1$ in the subscripts.}
\end{description}

We state the following lemma regarding the security of {\sf Construction A} below, which will be used later. 
Note that we cannot directly use the second item in this section, because our separating oracle $O$ will not be sampled from the Q1HRO distribution.
\ifnum\fullversion=0
The proof can be found in the full version.
\else
The proof can be found in \cref{subsec:sep_deferred_proofs}.
\fi
\begin{lemma}\label{lem: security_OPRFs}
    Let $\cA$ be an oracle QPT adversary for {\sf Construction A} having oracle access to $O_{\mathfrak U}$ (and possibly other independent oracles). 
    For $\lambda \in \mathbb N,$ let $E_\lambda[\cA]$ be the event that $\cA$ achieves the advantage better than $2^{-\lambda/4}$ for the parameter $\lambda$.
    Let $f(\lambda)=2\lambda+\log_2 n(\lambda)$.
    The following hold:
    \begin{itemize}
        \item 
        Fix $O^r$ for $r\neq f(\lambda)$ and other independent oracles. 
        For sufficiently large $\lambda$, 
        if $O^{f(\lambda)}$ is chosen uniformly at random,
        it holds that
        \begin{align}\label{eqn: E_lambda}
            \Pr[E_{\lambda}[\cA]] \le 2^{-\lambda/4}.
        \end{align}
        \item {\sf Construction A} is a secure $\otimes$PRUFs with probability 1 over the Q1HRO.
        \item For sufficiently large $a$ and $b>a$, it holds that
        \begin{align}
            \Pr[\bigvee\limits_{\lambda:f(\lambda) \in [a,b]} E_\lambda[\cA]]  \le \frac{7}{2^{a/12}}.
        \end{align}
    \end{itemize}
\end{lemma}

\subsection{Analysis of QPRGs}
Enumerate all candidate QPRG constructions
\begin{align}
    G^{(1)} ,G^{(2)}, G^{(3)}, ...
\end{align}
which is possible because there are only countably many oracle QPT algorithms. 
Define the following sequence of algorithms
\begin{align}
    &H^{(1)} = G^{(1)}, &&H^{(2)} = G^{(1)}, H^{(3)} = G^{(2)},\\ 
    &H^{(4)}=G^{(1)}, H^{(5)}=G^{(2)}, H^{(6)}=G^{(3)},&&H^{(7)}=G^{(1)}, ...
\end{align}
so that in the sequence $(H^{(i)})_{i \in \mathbb N}$ each $G^{(j)}$ appears infinitely many times. 

\subsubsection{Setup.}
Suppose that $H^{(i)}(1^\lambda,\cdot)$ runs in time $p_i(\lambda)$ and outputs an $m_i(\lambda)$-bit string for $m_i(\lambda) \le p_i(\lambda)$.
We assume that $p_i(\lambda)=\lambda^{d_i}$ for $d_i\ge 2$ to simplify the calculations.\footnote{E.g, $100^{10}\lambda^3+100^{20}\lambda+100^{30} \le \lambda^{13} + \lambda^{21}+\lambda^{30} \le \lambda^{31}$ for $\lambda\ge100$.}
We choose the parameters $n_i,a_i,z_i$ (as functions of $\lambda$) for $i \in\mathbb N$ as follows. 
\begin{itemize}
    \item As an initialization, set $a_0=1$, $n_1$ large enough.\footnote{$n_1 > 72d_1 \log n_1$ suffices.}
    \item For each $i \ge1$, we choose
    \begin{itemize}
        \item $a_i(\lambda):= \lfloor 72 d_i \log \lambda \rfloor$;
        \item $z_i(\lambda):= \frac{1}{20000 c^2 \lambda^2 m_i(\lambda)^2 p_i(\lambda)^2}$ where $c$ is from \cref{lem: classical_bit_independent_Q1HRO};
        \item Set $a_i:=a_i(n_i)$ and $z_i:=z_i(n_i)$;
        \item $n_{i+1}$ be such that $n_{i+1}>\lfloor 72 d_{i+1} \log n_{i+1} \rfloor > p_i(n_i)=n_i^{d_i}$.
    \end{itemize}
\end{itemize}
We define the functions $a_i,z_i$ to ensure the uniformity of the adversary: 
If $H_i=H_j$, $d_i=d_j$ holds and the parameters $a_i(\lambda)=a_j(\lambda)$, $m_i(\lambda)=m_j(\lambda)$, $z_i(\lambda)=z_j(\lambda)$ are the same as functions of $\lambda$. The readers may assume $\lambda=n_i$ in most places, which is the main target of the analysis.

This parameterization ensures
\begin{align}
    a_1<n_1<p_1(n_1)<a_2<n_2<p_2(n_2)<a_3<\cdots.
\end{align}
We use the following inequality later:
\begin{align}\label{eqn: z_i_bound}
 z_i^{-1}
 =20000c^2 n_i^2 m_i(n_i)^2p_i(n_i)^2
 \le 20000c^2 n_i^{4d_i+2}
 \le 20000c^2\cdot 2^{(a_i+1)/12}.
\end{align}
where we use $m_i(n_i)\le p_i(n_i)=n_i^{d_i}$ and $d_i-1 \ge 1.$


Recall $\mathcal O[a,b]$ be the set of all partial Q1U oracles $\{O^\lambda\}_{\lambda\in [a,b]}$.
We iteratively construct $O_i=\{O_i^\lambda\}_{\lambda \in [a_i,a_{i+1}-1]}$ for each $i=0,1,\cdots$. 
Our final oracle will be
\begin{align}
        O = \{O^\lambda\}_\lambda \text{ where }O^\lambda = O_i^\lambda \text{ if }\lambda \in [a_i,a_{i+1}).
\end{align}

We first choose an arbitrary $O_0 = \{O_0^\lambda\}_{\lambda \in [1,a_{1}-1]}\in \mathcal O[a_0,a_1-1].$
Given $O_0,...,O_{t-1}$, we write the combined oracle
\begin{align}
        O_{<t} = \{O^\lambda\}_{\lambda\in [a_0,a_{t}-1]} \text{ where }O^\lambda = O_i^\lambda \text{ if }\lambda \in [a_i,a_{i+1})\text{ for }i< t.
\end{align}

\subsubsection{QPRG analysis wrt oracle $O_{<i}$.}
Fix $i$. Suppose $O_{<i}$ is fixed.
For notational simplicity, write $H=H^{(i)}$, and similarly drop the index $i$ from the parameters.
Let $m=m(\lambda)=m_i(\lambda)$ be the output length of $H$. 
We write the $j$-th output bit of $H$ by $H_j$ for $j\in[m]$. 
    
For a Q1U oracle $S\in {\sf Q1U}[O_{<i}]$ and an input bit string $x$ of length $\lambda$, we say $S$ is \emph{$x$-bad}
if 
\begin{align}
        \frac1{100mi^2} \le \Pr\left[
            H_j^S(1^{\lambda},x) \to 0
        \right] \le 1-\frac1{100mi^2} \text{ for some }j \in [m]
\end{align}
which means that some output bit is not pseudodeterministic.
We call $S$ is \emph{good} if $\Pr_{x \in \{0,1\}^{n_i}}[S\text{ is }x\text{-bad}]\le z=z_i$. If $S$ is not good, we call $S$ is \emph{bad}.

We consider the following two cases regarding the portion of bad oracles $S$. If $\Pr_S[S:\text{ good}]> 1-z$, we will show that $H=H^{(i)}$ is insecure for most $S$ at the parameter $n_i$. 
For the formal statement, 
we define the event
\begin{align}
    F_i:\Pr_S[S:\text{ good}]> 1-z\text{ holds at parameter $i$}.
\end{align}
Note that this event only depends on the previous oracle choices $O_{<i}$. 

\ifnum\fullversion=0
We prove the following lemma in the full version.
\else
We prove the following lemma in \cref{subsec:sep_deferred_proofs}.
\fi
\begin{lemma}\label{lem: breaking QPRG}
    Fix a QPRG candidate $H$ and consider the index $i$ (in the diagonal argument) for which 
    $H^{(i)}=H$.
    There exists an oracle QPT algorithm $\cA_H$, given oracle access to $S$ and $\PSPACE,$ satisfying the following:
    If the event $F_i$ occurs for sufficiently large $i$, then it holds that
    \begin{align}
        \Pr_{S}\left[
        {\sf Adv}_H(S,\cA_H,1^{n_i}) \ge \frac{3}{4}
        \right]\ge 1-\frac{1}{10i^2}
    \end{align}
    where ${\sf Adv}_H(S,\cA_H,1^{\lambda})$ is defined by
    \begin{align}
        2\left|
            \Pr_{x\gets \{0,1\}^{\lambda}, y\gets H^S(x)}[\cA_H(1^{\lambda},y))\to1]
            -
            \Pr_{y\gets \{0,1\}^{m(\lambda)}}[\cA_H(1^{\lambda},y)\to1]
        \right|.
    \end{align}
\end{lemma}

On the other hand, the other case, i.e., $\lnot F_i$ so that $\Pr_S[S:\text{ bad}]\ge z$, we choose oracles among bad $S$ so that $H^S$ is (obviously) not pseudodeterministic; compare \cref{def: QPRG} to the following claim, which is true by choosing $x \in K_{n_i}'$ such that $S$ is $x$-bad. We use $m\ge n_i \ge i.$
\begin{claim}\label{claim: no good set}
    For a bad $S$, for any set $K'_{n_i}\subset\{0,1\}^{n_i}$ of density at least $1-z/2$, there exists $x\in K'_{n_i}$ such that
    \begin{align}
        \max_{y \in \{0,1\}^m}\Pr[y\gets H^S(x)] \le 1- \frac{1}{100m^3}.
    \end{align}
\end{claim}

\subsection{Constructing Q1U Oracle}\label{subsec: oracle_construction}
As outlined before, we construct the oracle iteratively. 
As above, suppose that $O_0,...,O_{i-1}$ are already fixed so as $O_{<i}$. We describe how to choose $O_i \in \mathcal O[a_i,a_{i+1}-1]$. Alternatively, we describe how to choose $S$ from ${\sf Q1U}[O_{<i}]$ and set $O_i=S[a_i,a_{i+1}-1].$
\begin{itemize}
    \item Case 1: The event $F_i$ occurs, that is, $\Pr_S[S:\text{ good}] > 1-z$.
    In this case, we sample $S$ from the product Haar random distribution $\mu_{{\sf Q1U}[O_{<i}]}$, and set $O_i=S[a_i,a_{i+1}-1].$
    \item Case 2: The event $F_i$ does not occur, that is, $\Pr_S[S:\text{ bad}] \ge z$.
    In this case, we sample random $S$ from $\mu_{{\sf Q1U}[O_{<i}]}$ conditioned on $O_{<i+1}$ being bad, and set $O_i=S[a_i,a_{i+1}-1].$
\end{itemize}

\ifnum\fullversion=0
We will show that $O$ sampled as above satisfies the following security claim for {\sf Construction A},
whose proofs are placed in in the full version of this paper.
\else
We will show that $O$ sampled as above satisfies the following security claim for {\sf Construction A},
whose proofs are placed in \cref{subsec:sep_deferred_proofs_claims}.
\fi
\begin{claim}\label{claim: PPRUF security}
    {\sf Construction A} is a secure $\otimes$PRUF with probability 1 over the above iterative construction of $O$.
\end{claim}

We next consider a QPRG candidate $G$, which must appear in sequence $(H^{(i)})_i$ infinitely many times. We show the following two claims.
\begin{claim}\label{claim: F events}
    Suppose that there is an infinite sequence $(i_j)_{j\in \mathbb N}$ such that $G=H^{(i_j)}$ and $F_{i_j}$ occurs. Then, $G$ is not a secure QPRG with probability 1.
\end{claim}

\begin{claim}\label{claim: notF events}
    Suppose that there is an infinite sequence $(i_j)_{j\in \mathbb N}$ such that $G=H^{(i_j)}$ and $\lnot F_{i_j}$ occurs. Then, $G$ is not a pseudodeterministic QPRG.
\end{claim}

Combining the three claims, with probability 1 over a randomly chosen $O$, there exists a secure $\otimes$PRUF while any QPRG candidate is insecure or not pseudodeterministic. 
By choosing random $O$, we conclude the proof of \cref{thm:sepfromclassical}.

\fi
\section{$\otimes$PRUFs and PRSGs/PRUs}\label{sec:sep_PRU}

\begin{definition}[Quantum-accessible PRFSGs]
Let $\ell=\ell(\lambda)$ and $m=m(\lambda)$ be polynomially bounded functions.
A quantum-accessible pseudorandom function-like state generator (PRFSGs) is a pair of QPT algorithms
$(\keygen,\gen)$ such that:
\begin{description}
    \item[$\keygen(1^\lambda)\to k$:] It is a QPT algorithm that takes the security parameter $1^\lambda$ as input and outputs a classical key $k\in \mathcal K_\lambda$.
    \item[$\gen(k,\ket{\rho}_{\rX\rA})\to \ket{\rho'_{k}}_{\rX\rY\rA}$:] As input, it takes a key $k\in \mathcal K_\lambda$ and a state $\ket{\rho}_{\rX\rA}$ over two registers $\rX$ and $\rA$ where $\rX$ consists of $\ell$ qubits. It appends an $m$-qubit register $\rY$ by applying the map
    \begin{align}
        \ket{x}_\rX\mapsto
    \ket{x}_\rX\ket{\phi_{k,x}}_\rY.
    \end{align}
\end{description}
As a security requirements, it holds that
\begin{align}
\left|
    \Pr_{k\gets \keygen(1^\lambda)}
    \left[
        \mathcal A^{\gen(k,\cdot)}(1^\lambda)\to 1
    \right]
    -
    \Pr
    \left[
        \mathcal A^{\mathcal O_{\rm Haar}(\cdot)}(1^\lambda)\to 1
    \right]
\right|=\negl(\lambda)
\end{align}
where $\mathcal O_{\rm Haar}(\cdot)$ applies the map
    \begin{align}
        \ket{x}_\rX\mapsto
    \ket{x}_\rX\ket{\psi_{x}}_\rY.
    \end{align}
    where $\{\psi_{x}\}_x$ is a set of independent Haar-random $m$-qubit states.
\end{definition}

\begin{theorem}\label{thm:PRFSGs from OPRUFs}
    If quantum-accessible $\otimes$PRUFs exist, then quantum-accessible PRFSGs exist.
\end{theorem}
\begin{proof}
    Let $(\keygen,F)$ be a quantum-accessible $\otimes$PRUFs. 
    For a fixed (random) key $k$, we write $\mathcal \mathcal U_{k,x} = U_{k,x,1}\otimes ... \otimes U_{k,x,n}$ by $U_x^{(k)}$ for simplicity. This makes the algorithm $F$ apply the unitary
    \begin{align}
        U^{(k)}:=\sum_{x\in \bit^\ell} \ketbra{x} \otimes U_x^{(k)}.
    \end{align}

    Let $\ket{\alpha} = \frac{\ket{01}-\ket{10}}{\sqrt 2}$ and 
    let $U$ be a single-qubit unitary.
    Observe that 
    \begin{align}\label{eqn:trick}
        U\otimes U\ket{\alpha} = \det(U) \ket{\alpha}.
    \end{align}
    Assume that $\ell$ is even. Our quantum accessible PRFSG construction is as follows.
    \begin{description}
        \item[$\keygen(1^\lambda)\to k$:] It is the same as the $\keygen$ of $\otimes$PRUFs.
        \item[$\gen_k(\cdot)$:] It coherently takes $\ell/2$-bit input $x$ and applies the map
        \begin{align}
            \ket{x}\to \ket{x}\ket{\phi_{k,x}} = \ket{x}\otimes \frac{1}{\sqrt{2^{\ell/2}}}\sum_{y\in \bit^{\ell/2}} \det(U_{x\|y}^{(k)})\ket{y} 
        \end{align}
        by appending the output state $\ket{\phi_{k,x}}$.
        This can be implemented using the ancilla state $\ket{\alpha}^{\otimes n}$ and applying $U^{(k)}$ twice on $ \ket{x}H^{\otimes \ell/2}\ket{0^{\ell/2}}\ket{\alpha}^{\otimes n}$ with even and odd qubits so that $U_{k,x\|y,i}$ is applied on the first and second qubits of the $i$-th copy of $\ket{\alpha}$. This gives the phase 
        \begin{align}
            \prod_{i=1}^n \det(U_{k,x\|y,i}) = \det(U^{(k)}_{x\|y}).
        \end{align}
    \end{description}
    The efficiency of the construction is obvious. 
    To prove the security, we will define the hybrid experiments 
    $H_0,...,H_3$ and the corresponding advantage $p_0,...,p_3$ of the PRFSG experiments.

    \begin{description}
        \item[$H_0$:] This is the real world experiment with our construction.
        \item[$H_1$:] This is a hybrid world where the $\otimes$PRUFs is replaced by its ideal version. In other words, $U_{x\|y}^{(k)}$ behaves independent random element in $\mathbb U(2)$.
    \end{description}
    In $H_1$, the generated state can be written as
    \begin{align}\label{eqn:phase}
            \ket{\phi_{k,x}^{(1)}} = \frac{1}{\sqrt{2^{\ell/2}}}\sum_{y\in \bit^{\ell/2}} e^{i \theta_{x,y}^{(k)}}\ket{y} 
    \end{align}
    where $\theta_{x,y}^{(k)}$ is uniformly random in $[0,2\pi)$, because the determinant of (the products of $n$) uniform random element in $\mathbb U(2)$ is a uniform random unit complex number. 

    We consider two more hybrids $H_2,H_3$ and the corresponding PRFSG states $\ket{\phi^{(2)}}$ and $\ket{\phi^{(3)}}$
    as follows:
    \begin{description}
        \item[$H_2$:] In this world, the state $\ket{\phi^{(2)}_{k,x}}$ is instantiated with the (private) random oracle $H:
        [2^\ell] \to [2^\ell]$ by
        \begin{align}
            \ket{\phi^{(2)}_{k,x}} = \frac{1}{\sqrt{2^{\ell/2}}}\sum_{y\in \bit^{\ell/2}} w^{H(x\|y)}\ket{y} 
        \end{align}
        where $w$ is the $2^{\ell/2}$-th root of unity.
        \item[$H_3$:] This is the ideal world where $\ket{\phi^{(3)}_{k,x}}$ is the $\ell/2$-qubit Haar random states.
    \end{description}
    
    We prove the following claim later.
    \begin{claim}\label{claim:hybrids}
        $|p_0-p_1|=\negl$, $p_1=p_2$, and $|p_2-p_3|=\negl$.
    \end{claim}
    The security of the construction follows from this claim.
\end{proof}

Before presenting the proof of \cref{claim:hybrids}, we give the following conjecture.
\begin{conjecture}
    If quantum-accessible $\otimes$PRUFs exist, then PRUs exist.
\end{conjecture}
In fact, we have an explicit candidate construction. Given \cref{eqn:trick}, the map $U^{(k)}$ gives a random phase map
\begin{align}
    P^{(k)}:\sum_x \alpha_x \ket{x} \to \sum_x \alpha_x e^{i \theta_x^{(k)}} \ket{x}.
\end{align}
Our candidate construction is the continuous variant of \cite{C:JiLiuSon18}:
\begin{align}
    P^{(k_t)} \cdot H^{\otimes \ell} \cdot ...\cdot P^{(k_1)} \cdot H^{\otimes \ell}
\end{align}
which iterates $P^{(k)} H^{\otimes \ell}$ $t$ times for different keys $k$.

    \begin{proof}[Proof of \cref{claim:hybrids}]
        Let $q=\poly(\lambda)$ be the number of queries made by the PRFSG adversary $A$.
        Recall $\ell = \omega(\log \lambda)$ so that $2^{\ell/2}=:L$ is superpolynomial. 

        \paragraph{$|p_0-p_1|=\negl$.} This is a direct consequence of the security of $\otimes$PRUFs.

        \paragraph{$p_1=p_2$.}
        Observe that for $\eta=e^{i\theta}$, the continuous case,
        \begin{align}
            \Exp_{\theta\in[0,2\pi)}\left[\eta^d\right]= \frac{1}{2\pi}\int_0^{2\pi} e^{id\theta} d\theta = \begin{cases}
                1&\text{ if }d=0\\0&\text{ if }d\neq0
            \end{cases}
        \end{align}
        and for $\chi=w^r$ for the $L$-th root of unity $w$, the discrete case,
        \begin{align}
            \Exp_{r\in [L]}\left[
            \chi^d
            \right]=\begin{cases}
                1&\text{ if }d=0 \bmod L\\0&\text{ if }d\neq0 \bmod L
            \end{cases}
        \end{align}
        where $(\bmod L)$ can be removed for when $|d|<L.$
        Since the number of queries $q$ is polynomial, $q<L=2^{\ell/2}$ holds for all sufficiently large $\lambda$, thereby the conditions $d=0\bmod L$ and $d=0$ coincide for every integer $d$ with $|d|\le q$. 
        This implies that, for sufficiently large $\lambda$:
        \begin{align}\label{eqn: chi_eta_same_exp}
            \Exp\left[\eta^d\right]=\Exp\left[
            \chi^d
            \right].
        \end{align}
            
        Now we compare the adversary's density matrix for two hybrids $H_1$ and $H_2$. 
        For an adversary's query to the $\gen_k,$ the state is evolved as
        \begin{align}
            \sum_{x}\alpha_x\ket{x} \to \begin{cases}
            \sum_{x}\alpha_x\frac{1}{\sqrt{2^{\ell/2}}}\ket{x} \sum_{y} \eta_{x,y}\ket{y}&\text{ in $H_1$}\\
            \sum_{x}\alpha_x\frac{1}{\sqrt{2^{\ell/2}}}\ket{x} \sum_{y} \chi_{x,y}\ket{y}&\text{ in $H_2$}
            \end{cases}
        \end{align}
        where $\eta_{x,y}=e^{i\theta_{x,y}^{(k)}}$ and $\chi_{x,y}=w^{H(x\|y)}$. Therefore, after making $q$ quantum queries, each entry of the adversary's density matrix is the linear combination of the monomials
        \begin{align}\label{eqn: monomials}
            \prod_{x,y} \eta_{x,y}^{e_{x,y}} \cdot \overline{\eta_{x,y}}^{d_{x,y}} = \prod_{x,y} \eta_{x,y}^{e_{x,y}-d_{x,y}} \text{ or }
            \prod_{x,y} \chi_{x,y}^{e_{x,y}} \cdot \overline{\chi_{x,y}}^{d_{x,y}} = \prod_{x,y} \chi_{x,y}^{e_{x,y}-d_{x,y}}
        \end{align}
        depending on the oracles,
        where $\sum_{x,y}e_{x,y}\le q$ and $\sum_{x,y}d_{x,y}\le q$. This remains true for adaptive queries: by induction on the number of queries, the oracle-independent operations of $\mathcal A$ only change the coefficients of these monomials, while each new query increases their degree by at most one.

        The coefficients of the monomials depend only on the oracle-independent
        unitaries. Given the independence of each variable and
        \cref{eqn: chi_eta_same_exp}, after grouping together repeated
        variables, the expectation of each monomial is the same in the two
        cases. In particular, for arbitrary $x_1,\ldots,x_q,y_1,\ldots,y_q$,
        \begin{align}
            \Exp\left[\bigotimes_{i=1}^q
            \ket{\phi^{(1)}_{k,x_i}}\bra{\phi^{(1)}_{k,y_i}}\right]
            =
            \Exp\left[\bigotimes_{i=1}^q
            \ket{\phi^{(2)}_{k,x_i}}\bra{\phi^{(2)}_{k,y_i}}\right].
        \end{align}
        This equality is also sufficient for adaptive
        security. 
        Thus, the adversary's density matrices averaged over the oracle
        randomness are identical in the two hybrids, showing that $p_1=p_2$.


        \paragraph{$|p_2-p_3|=\negl$.}
        This is the $L$-th phase extension of the binary-phase version in \cite{TCC:AGQY22}, and the proof also follows their ideas.
        We use the following fact from \cite{C:JiLiuSon18}: For a random function $h:\bit^{n} \to \bit^{n}$, it holds that
        \begin{align}\label{eqn:td_bound}
            \left\|\rho_\mu^{\otimes t}-\rho_{h}^{\otimes t}\right\|_1 = O\left(\frac{t^2}{2^n}\right)
        \end{align}
        where $\rho_{\mu}$ is an $n$-qubit Haar random state, and $\rho_h^{\otimes t}$ is the expectation of the $t$-copy of the state
        \begin{align}
            \frac{1}{\sqrt{2^n}}\sum_{x\in \bit^n} w_{2^n}^{h(x)}\ket{x}.
        \end{align}

        Let $r=\sqrt{2^{\ell/2}}$. To invoke the indistinguishability between the unitary version of the small-range indistinguishability \cite{FOCS:Zhandry12},
        we define the small-range variant worlds as follows for $i=0,...,r$:
        \begin{description}
            \item[${SR}_i$:] In this hybrid, we sample a random function $f:\bit^{\ell/2} \to [r]$, and sample independent random functions $h_1,...,h_r:\bit^{\ell/2} \to \bit^{\ell/2}$. Define the output states for $j=1,...,r,$
            \begin{align}
                \ket{\phi^{SR,j}_{k,x}}=\begin{cases}
                    \frac{1}{\sqrt{2^{\ell/2}}} \sum_{y\in \bit^{\ell/2}} w^{h_j(y)}\ket{y}&\text{ if }j>i,
                    \\
                    \text{a $\ell/2$-qubit Haar random state}&\text{ if }j\le i.
                \end{cases}
            \end{align}
        \end{description}
        Here, $SR_0$ corresponds to the small range variant of $H_2$, and $SR_r$ corresponds to the small range variant of $H_3$. By the unitary small-range indistinguishability \cite[Theorem A.6]{TCC:AGQY22}, two cases are indistinguishable up to advantage $O(q^3/r)$.

        To complete the proof, compare $SR_{i-1}$ and $SR_{i}$. In these two worlds, the only difference is the $i$-th entry of the oracle. By \cref{eqn:td_bound}, this only changes $O(q^2/2^{\ell/2})$ advantage for any $q$ query algorithm.
        All together, we conclude that
        \begin{align}
            |p_2-p_3| \le O\left( \frac{q^3}{r}\right) + r \cdot O\left(\frac{q^2}{2^{\ell/2}}\right) +O\left( \frac{q^3}{r}\right)  = O\left(\frac{q^3}{2^{\ell/4}}\right)
        \end{align}
        which is negligibly small. This concludes the proof of the claim.
    \end{proof}

\section{Candidate Constructions and Cryptanalysis}
\ifnum\fullversion=0
We present candidate constructions of our new primitives.
We explain a sketch here, and we refer the detailed discussion to the full version of this paper.
Our main candidates follow the following two templates: Given random single-qubit unitaries $R_1,...,R_\nu$ with unit determinants, apply some random compositions to compute the output, e.g.,
\begin{align}
    R_i \cdot R_j \cdot R_k , ~~ R_{1,x_1}\cdot R_{2,x_2}\cdot ...,~~\text{ etc.}
\end{align}
This computation path is very similar to the matrix branching programs~\cite{CCS:AGIS14,STOC:Barrington86}, which are widely used in cryptography, e.g., in~\cite{JACM:GorVaiWee15,TCC:IshPas07}---particularly in the context of indistinguishability obfuscation~\cite{TCC:BGMZ18,TCC:CHVW19,C:CheVaiWee18,SICOMP:GGHRSW16,TCC:GMMSSZ16,TCC:GenGorHal15}. 
The direct use of matrix products as cryptographic primitives was studied in \cite{TCC:CHVW19}. 
More related works based on group structure \cite{EC:BBKK18,C:CheJun03,C:KLCHKP00,C:TilZem94}, mostly admitting matrix representations, are surveyed in the same paper.

The following two papers studied the most closely related notions along with the potential cryptanalysis.
\begin{itemize}
    \item In \cite{EC:BBKK18}, over a non-abelian simple group, the authors suggested a simple PRG, whose output is of the form $x_i * x_j * x_k$ where $*$ denotes the group operation. A non-negligible portion of indices is broken when the group admits an efficient representation to a matrix group \cite{TCC:CHVW19}.
    \item The matrix PRFs in \cite{TCC:CHVW19} computes the output using matrix multiplications. Some nontrivial linear-algebraic attacks are suggested.
\end{itemize}
We discussed the attacks in the previous papers in our context in the full version of this paper.

\begin{remark}
    Unlike $\otimes$PRUs and $\otimes$PRUFs, we do not have any oracle constructions of $\otimes$PRUEs. The (im)possibility of $\otimes$PRUEs is open. One potential attack avenue is to exploit the continuous space, e.g., as in the optimization algorithms, of the single-qubit unitaries, which are unavailable for the other primitives (except for the candidates $\otimes$PRUs from the candidates $\otimes$PRUEs).
\end{remark}

\else
We present candidate constructions of our new primitives. 
Our main candidates follow the following two templates: Given random single-qubit unitaries $R_1,...,R_\nu$ with unit determinants, apply some random compositions to compute the output, e.g.,
\begin{align}
    R_i \cdot R_j \cdot R_k , ~~ R_{1,x_1}\cdot R_{2,x_2}\cdot ...,~~\text{ etc.}
\end{align}
This computation path is very similar to the matrix branching programs~\cite{CCS:AGIS14,STOC:Barrington86}, which are widely used in cryptography, e.g., in~\cite{JACM:GorVaiWee15,TCC:IshPas07}---particularly in the context of indistinguishability obfuscation~\cite{TCC:BGMZ18,TCC:CHVW19,C:CheVaiWee18,SICOMP:GGHRSW16,TCC:GMMSSZ16,TCC:GenGorHal15}. 
The direct use of matrix products as cryptographic primitives was studied in \cite{TCC:CHVW19}. 
More related works based on group structure \cite{EC:BBKK18,C:CheJun03,C:KLCHKP00,C:TilZem94}, mostly admitting matrix representations, are surveyed in the same paper.

The following two papers studied the most closely related notions along with the potential cryptanalysis.
\begin{itemize}
    \item In \cite{EC:BBKK18}, over a non-abelian simple group, the authors suggested a simple PRG, whose output is of the form $x_i * x_j * x_k$ where $*$ denotes the group operation. A non-negligible portion of indices is broken when the group admits an efficient representation to a matrix group \cite{TCC:CHVW19}.
    \item The matrix PRFs in \cite{TCC:CHVW19} computes the output using matrix multiplications. Some nontrivial linear-algebraic attacks are suggested.
\end{itemize}
We will discuss the attacks in the previous papers in our context.


\subsection{$\otimes$PRU Candidates from Random Products}
We use the oracle output convention in \cref{rem: oracle_convention}.
In most cases, $\gen$ is the uniform random sampling and omitted.

Suppose the fixed random unitaries $P_1,...,P_\nu$ are publicly available. When $\nu=\poly(\lambda)$, any constant-length product
\begin{align}
    P_{i_1} \cdot P_{i_2} \cdot ... \cdot P_{i_c}
\end{align}
can be distinguished from random by enumerating all constant-degree products. We also remark that the outputs must not be in an efficiently recognizable discrete space (e.g., polynomial-size spaces), otherwise the tomography could lead to a potential weakness.
We present the following candidates that avoid the enumeration attack.

\begin{candidate}
Let $n,m$ be the input and output lengths, respectively. 
Fix public $\{P_{i,j,b}\}_{i\in[m], j\in [n], b\in \{0,1\}}$. Define
\begin{align}
    G_1(r_1,...,r_n) \to\left( V_{i} = \prod_{j=1}^{n} P_{i,j,r_j}\right)_{i\in [m]}.
\end{align}
\end{candidate}

More drastically, we suggest a log-depth candidate than the above depth $n$.
\begin{candidate}
Let $n,m$ be the input and output lengths, and $d=\Omega(\log \lambda)$ be the degree. 
Fix public $\{P_{k}\}_{k \in [\nu]}$ for some large $\nu=\poly(\lambda)$.
Choose public functions (e.g., random affine map) $\{h_{i,j}:\{0,1\}^n \to [\nu]\}_{i\in [m], j\in [d]}$. Define
\begin{align}
    G_2(r) \to \left(V_{i} = \prod_{j=1}^{d} P_{h_{i,j}(r)}\right)_{i\in[m]}.
\end{align}
\end{candidate}

We are not aware of any other attacks for the above candidates. 

In the above candidates, we have considered the public unitaries and secret indices. Another class of candidates can be thought of as the dual: Choose the public indices and secret unitaries.
\begin{candidate}\label{candidate BBKK_PRUG}
    Let $n,m$ and $\nu$ be the input, output lengths and partition parameter such that $m^{2/3} \ll \nu \ll n$.
    Let $j_{t},k_t,\ell_t \in [\nu]$ for $t\in [m]$ be randomly chosen indices that are publicly known. From the input $r\in \{0,1\}^n$, we parse it into $\nu$ strings $r_1,...,r_\nu$ of length $n/\nu$ that corresponds to a single qubit unitary $S_1,...,S_\nu$. Then, define
    \begin{align}
        G_3(r) \to \left(V_i = S_{j_i} \cdot S_{k_i} \cdot S_{\ell_i}\right)_{i\in[m]}.
    \end{align}
\end{candidate}
Note that a single qubit unitary can be represented by three real values. The correspondence between $r_i$ and $S_i$ can be done using any such formula with approximation.

This candidate is essentially the \emph{classical-ized} version of the $\otimes$PRUE candidate below in \cref{candidate BBKK_PRUE}. Because of the known indices, several combinatorial and algebraic attacks are possible. We will discuss them in the $\otimes$PRUE candidate section.

\subsection{Classical-accessible $\otimes$PRUF Candidates from Matrix PRFs}
We suggest using the matrix PRF-style constructions as candidates classical-accessible $\otimes$PRUFs. In this template, the secret key $k$ is used to select the random single-qubit unitaries, and the input string $x$ is to describe the composition. The following is the simplest \emph{read-$h$} candidate, which means that $\{R_{i,j,0},R_{i,j,1}\}$ is read $h$ times in computation.

\begin{candidate}
    Let $\ell$ and $m$ be the input and output lengths, respectively. Let $h=\omega(\log \lambda)$ be the repetition parameter. For a classical secret key $k$, we compute the corresponding secret single-qubit unitaries $\mathcal R_k = \{R_{i,j,b}\}_{i \in [m], j\in[h\ell],b\in \{0,1\}}$ randomly sampled from unit-determinant unitaries. Define
    \begin{align}\label{candidate:PPRUF_matrix}
        F(k,x) \to \left(V_{k,x,i} = \prod_{j=0}^{h-1} \prod_{t=1}^{\ell} R_{i,j\cdot \ell + t, x_t}\right)_{i\in [m]}
    \end{align}
\end{candidate}

For the $\otimes$PRUFs, there are new attack avenues as the adversary controls the input string $x$. 
There are two direct attacks in \cite{TCC:CHVW19} as follows, which are unlikely to apply to $\otimes$PRUF settings:
\begin{itemize}
    \item The \emph{determinant} attack exploits the determinant together with the property ${\sf det}(AB)={\sf det}(A){\sf det}(B)$. This attack does not apply to our candidate because all $R$'s have unit determinant. To avoid this attack, we choose all the components with unit determinants. This forces the construction classical-accessible security.
    \item The \emph{order} attack exploits the discrete group structure of the underlying matrix space, whose order is well-known. In our case, the unitaries are continuous; their choice is essentially discrete due to the approximation, but without group structure. The tomography error worsens this approach. In summary, the order attack appears infeasible to apply to our candidates.
\end{itemize}

Another notable attack class is called the \emph{rank} attack, which originated from \cite{ICALP:ADGM17,C:CheVaiWee18,PKC:CLLT17}. Here, we summarize the attack for the read-once case $h=1$. 
Assume $\ell$ is even for simplicity. Choose two single-qubit states $\ket{\alpha},\ket{\beta}$.
Fix $k,i$. Let
\begin{align}
    f(x)=\bra{\alpha} V_{k,x,i} \ket{\beta}.
\end{align}
We assume that $f$ is perfectly computable without tomography/estimation errors, which only strengthens the adversary.

\begin{enumerate}
    \item Let $\rho>2$. Divide the input bits $[\ell]$ into two intervals $X=[\ell/2]$ and $Y=[\ell]\setminus[\ell/2]$.
    \item For $1\le r,s\le \rho$, choose $\rho^2$ distinct inputs $u_{r,s} = x^{(r)}|y^{(s)}$ for $x^{(r)},y^{(s)} \in \{0,1\}^{\ell/2}$. Compute $v_{r,s} = f(u_{r,s})$.
    \item Compute the rank of the $\rho \times \rho$ matrix $V=(v_{r,s})_{r,s}$.
\end{enumerate}

If $F$ is the random unitary function, $f(x)$ behaves as independent random variables (with a certain distribution), thus the matrix $V$ is of full rank with high probability. On the other hand, if $F$ is computed as \cref{candidate:PPRUF_matrix} with $h=1$, the rank is at most $2$ because
\begin{align}
    V = \begin{pmatrix}
        \bra{\alpha} V_{k,x^{(1)},i}\\
        \vdots\\
        \bra{\alpha} V_{k,x{(\rho)},i}
    \end{pmatrix}
    \cdot\begin{pmatrix}
        V_{k,y^{(1)},i}\ket{\beta}&
        \cdots&
        V_{k,y^{(\rho)},i}\ket{\beta}
    \end{pmatrix}
\end{align}
is the product of two rank-2 matrices,
where 
\begin{align}
    V_{k,x^{(r)},i} = \prod_{t=1}^{\ell/2} R_{i,t,x^{(r)}_t},\text{ and }V_{k,y^{(s)},i} = \prod_{t=\ell/2+1}^{\ell} R_{i,t,y^{(s)}_t}.
\end{align}

The extension to the read-$h$ was introduced in~\cite{ICALP:ADGM17,PKC:CLLT17} and is simplified in \cite[Section 3]{TCC:CHVW19}.\footnote{They use a slightly different notion of flattening (the vectorization to the row vector).} 
Briefly, we can turn a sequence of matrix (or unitary) multiplications into a smaller but larger matrix (or unitary) multiplications, reducing the repetition. 
In this transformation, the dimension of the matrices increases from 2 to $2^h$. 
Because of this, the parameter $\rho$ for the read-$h$ case must be at least $2^h$ in the attack, so that the attack complexity is proportional to $2^h$. This is the reason behind the choice $h=\omega(\log \lambda)$.

The computation of $f$ without error is overly optimistic. With the errors, it is known that the decision problem between the approximate rank 1 and full with the entry-wise error (i.e., $\ell_\infty$) is the worst-case NP-hard problem \cite{GS19}. 
The choice $h=\omega(\log \lambda)$ is conservative, and we do not know how to execute the rank attack even for $h=1$ in the presence of the noise.

\subsection{$\otimes$PRUE Candidates}
We turn to the candidate constructions for $\otimes$PRUEs.
The first candidate is the degree-3 generator similar to the group-theoretic generator in \cite{EC:BBKK18}. This can also be seen as a $\otimes$PRUE analogue of the 3-local block PRG, whose best-known generic attack only applies for $m=n^{1.5-\epsilon}$

\begin{candidate}\label{candidate BBKK_PRUE}
    Let $\epsilon>0$ be a small constant. Let $n$ and $m=n^{1.5-\epsilon}$ be the input and output lengths, respectively. 
    Let $j_{t},k_t,\ell_t \in [n]$ for $t\in [m]$ be randomly chosen indices that are publicly known. 
    Define
    \begin{align}
        E_1(U_1,...,U_n) \to \left(V_i = U_{j_i} \cdot U_{k_i} \cdot U_{\ell_i}\right)_{i\in [m]}.
    \end{align}
\end{candidate}
As mentioned before, this candidate becomes into the $\otimes$PRU construction in \cref{candidate BBKK_PRUG} if we use the classical descriptions of $U_1,...,U_n$ as input.
The cryptanalysis presented here also applies to that candidate.

We present two classes of attacks, both exploiting the publicly known indices. The first class is called the \emph{cancellation} attacks.
This class tests the identity, which is unlikely to hold for random unitaries.
For example, if indices $(a,b,c),(d,b,c),(a,e,f),(d,e,f)$ appear with the corresponding $V_1,V_2,V_3,V_4,$ we have the identity
\begin{align}
    V_1 \cdot V_2^{-1} &=( U_a \cdot U_b \cdot U_c) \cdot (U_c^{-1} \cdot U_b^{-1} \cdot U_d^{-1}) 
    \\&= U_a \cdot U_d^{-1} =( U_a \cdot U_e \cdot U_f) \cdot (U_f^{-1} \cdot U_e^{-1} \cdot U_d^{-1})= V_3 \cdot V_4^{-1}.
\end{align}
More generally, if the multiple index patterns $(a_i,x_i,y_i),(b_i,x_i,y_i)$ appear, we can compute
\begin{align}
    W_{a_i,b_i}=U_{a_i} \cdot U_{b_i}^{-1}.
\end{align}
We write $a_i \to b_i$ to denote the event that we can compute this. Once there is a \emph{cycle} $a_1 \to a_2 \to ...\to a_k\to a_1$, we have a nontrivial identity
\begin{align}
    W_{a_1,a_2} \cdot W_{a_2,a_3} \cdot ... \cdot W_{a_k,a_1} = (U_{a_1} \cdot U_{a_2}^{-1})\cdot ... \cdot (U_{a_k} \cdot U_{a_1}^{-1}) = I.
\end{align}
The expected number of the event $a_i \to b_i$ in the random indices is about $e=O( m^2/n^2)$.
We can consider this setting as a random graph, and the cycle has a sharp threshold phenomenon: For some constants $c<C$, 
there is a cycle with high probability if $e>Cn$, while there is no cycle with high probability if $e<cn$.
Overall, if $m^2 \ll n^3$, there is no cycle in the parameters. This leads to the condition $m \ll n^{1.5}$.

Another small non-negligible fraction of indices is insecure due to the \emph{characteristic} attack~\cite[Section 5]{TCC:CHVW19}. 
For example, if $(a,b,c),(d,e,f),(b,c,d),(e,f,a)$ appear in the indices corresponding to $V_1,V_2,V_3,V_4$, we can estimate the matrix representations $M_1,M_2,M_3,M_4$ of $V_1,V_2,V_3,V_4$ and check if the characteristic polynomials agree:
\begin{align}
    \chi (M_1 M_2) \approx \chi (M_3 M_4)
\end{align}
which is true for the $\otimes$PRU output because of the cyclic invariant property of the characteristic polynomial.

Among the above attacks, the cycle attack with the cancellation enforces the strongest constraint $m\ll n^{1.5}$, which is the reason behind the parameters suggested in \cref{candidate BBKK_PRUE}.

It is also worth noting that certain attacks (like sum-of-squares or Gaussian elimination) exhibit limitations at least for the general non-abelian groups as discussed in \cite[Section 7]{EC:BBKK18}.
We will discuss the cancellation attack more with the $\otimes$PRUE candidates.

We also present the following two more candidates for the $\otimes$PRUEs based on the matrix assumptions in \cite[Section 4]{TCC:CHVW19}.
\begin{candidate}
    Let $k=\Omega(\lambda)$.
    Define $(2k+2,2k+1)$-$\otimes$PRUE $E_2$ as follows:
    \begin{align}
        E_2(U,\{U_{i,b}\}_{i\in [k],b\in \{0,1\}}) \to \left(\prod_{i=1}^k (U_{i,0} U),\prod_{i=1}^k (U_{i,1} U),\{U_{i,b}\}_{i\in [k],b\in \{0,1\}}\right)
    \end{align}
\end{candidate}

\begin{candidate}
    Let $n,k=\Omega(\lambda)$ be parameters such that $2k<n$. Define $(n^2,2kn)$-$\otimes$PRUE $E_3$ as follows:
    \begin{align}
        E_3 \left(\{U_{i,t}\}_{i\in [n],t\in[k]},\{V_{j,t}\}_{j\in [n],t\in[k]}\right)
        \to \left(
            \left\{\prod_{t=1}^k (U_{i,t} V_{j,t})\right\}_{i,j \in [n]}
        \right)
    \end{align}
\end{candidate}


\begin{remark}
    Unlike $\otimes$PRUs and $\otimes$PRUFs, we do not have any oracle constructions of $\otimes$PRUEs. The (im)possibility of $\otimes$PRUEs is open. One potential attack avenue is to exploit the continuous space, e.g., as in the optimization algorithms, of the single-qubit unitaries, which are unavailable for the other primitives (except for the candidates $\otimes$PRUs from the candidates $\otimes$PRUEs).
\end{remark}

\subsection{Random Circuits as $\otimes$PRUs}
We briefly remark on a natural candidate for $\otimes$PRUs based on the random circuits. Here, $\gen$ is an algorithm that outputs a description ${\sf str}=([U_1],...,[U_n])$ of multiple random circuits on a single qubit. 
The algorithm $G$ on input ${\sf str}$ just applies $U_1\otimes ...\otimes U_n$ on the target state. 
This is, however, not stretching, making this candidate less attractive. 
We are unaware of instantiating $\otimes$PRUEs or $\otimes$PRUFs using random circuits or other related primitives.
\fi
\ifnum\anonymous=1
\else
\paragraph{Acknowledgments.}
MH is supported by Electronics and Telecommunications Research Institute (ETRI) grant funded by the Korean government [26ZS1320, Research on Quantum-Based New Cryptographic System for Ensuring Perfect Data Privacy].
TM is supported by
JST CREST JPMJCR23I3,
JST Moonshot R\verb|&|D JPMJMS2061-5-1-1, 
JST FOREST, 
MEXT QLEAP, 
the Grant-in Aid for Transformative Research Areas (A) 21H05183,
and 
the Grant-in-Aid for Scientific Research (A) No.22H00522.
\fi

\bibliographystyle{abbrv}
\bibliography{abbrev3,crypto,ref,reference}

\ifnum\fullversion=1
\appendix
\section{Deferred Proofs in \cref{sec:def}}\label{sec:defered3}

\begin{proof}[Proof of \cref{lem:PRUE length extionsion}]
We show that if there exist $(n+1,n)$-$\otimes$PRUE $E_{\mathrm{base}}$ and $(k,n)$-$\otimes$PRUE $E_k$, then there exists $(k+1,n)$-$\otimes$PRUE $E_{k+1}$. By induction, this implies $(m,n)$-$\otimes$PRUE for any $m > n$. 

We construct $(k+1,n)$-$\otimes$PRUE $E_{k+1}$ as follows: 
\begin{itemize}
\item Receiving $U_1,\dots,U_n$, it computes $(V_i)_{i\in[k]} \gets E_k(\{U_i\}_{i\in[n]})$.
\item It additionally computes $(V'_i)_{i\in[n+1]} \gets E_{\mathrm{base}}(V_{k-n+1},\dots,V_{k})$.
\item Output $(\tilde{V}_i)_{i\in[k+1]}$ defined by 
$\tilde{V}_i \coloneqq V_i$ for $i=1,\dots,k-n$
and $\tilde{V}_{k-n+i} \coloneqq V'_i$ for $i=1,\dots,n+1$. 
\end{itemize}
The standard hybrid games show that $E_{k+1}$ is $(k+1,n)$-$\otimes$PRUE: 
\begin{align*}
    &\left|
    \Exp_{\substack{\{U_i\}_{i\in[n]} \gets \mu_1 \\ (\tilde V_i)_{i\in [k+1]}\gets E_{k+1}(\{U_i\}_{i\in [n]})}}\left[
        1\gets \cA^{\tilde V_1,...,\tilde V_{k+1}}
    \right]
    -
    \Exp_{\{W_i\}}\left[
        1\gets \cA^{W_1,...,W_{k+1}}
    \right]
    \right|
    \\
    &\le
    \left|
        \Exp_{\substack{
        \{V_i\}_{i\in [k]}\gets \mu_1\\
        (V_i')_{i\in [n+1]}\gets 
        E_{\mathrm{base}}(V_{k-n+1},...,V_k)}}
        \left[
            1\gets \cA^{\tilde V_1,...,\tilde V_{k+1}}
        \right]
        -
        \Exp_{\{W_i\}}\left[
            1\gets \cA^{W_1,...,W_{k+1}}
        \right]
    \right|
    +\negl(\secp)
    \\
    &\le \negl(\secp) + \negl(\secp), 
\end{align*}
where the first inequality follows from the security of $E_k$ and the second one follows from the security of $E_{\mathrm{base}}$. 
Here $W_1,...,W_{k+1}$ are all sampled from $\mu_1$.
\end{proof}

\begin{proof}[Proof of \cref{lem:oPRU+oPRUE->oPRUF:Real-vs-Hybrid0}]
Let $\cA$ be a QPT adversary distinguishing $\mathsf{Real}$ from $\mathsf{Hybrid}_0$. 
We construct another adversary $\mathcal{B}$ distinguishing the output unitaries inside of $G(k,\cdot,\cdot)$ with $R(\cdot,\cdot)$ in \cref{eqn:oPRU:GvsR}.

We formally define the reduction algorithm $\mathcal{B}$ as follows: 
\begin{itemize}
\item Receiving an access to oracle implemented with $\{U_i\}_{i\in[n]}$, it runs $\cA$ and simulates the oracle as follows: 
\begin{enumerate}
\item Let query be $x \in \bit^\ell$, $b \in \bit$, and $|\psi\rangle_{\rA\rB}$. 
\item Define 
\[ 
 \mathcal{V}_x \coloneqq E_{x_\ell}\big(E_{x_{\ell-1}}\big( \dots E_{x_{1}}\big( \{U_i\}_{i\in[n]}\big) \dots \big)\big). 
\]
\item If $b=0$, return $|\psi'\rangle \coloneqq \left[ \left(\mathcal{V}_{x}\right)_\rA \otimes I_\rB \right] |\psi\rangle_{\rA\rB}$;
 otherwise, return $|\psi'\rangle \coloneqq \left[ \left(\mathcal{V}_{x}^{\dagger} \right)_\rA \otimes I_\rB \right] |\psi\rangle_{\rA\rB}$.
\end{enumerate}
\end{itemize}
If $U_i$'s are generated by $G(k,\cdot,\cdot)$, then $\mathcal{B}$ perfectly simulates $\mathsf{Real}$. 
Otherwise, if $U_i$'s are generated randomly, then $\mathcal{B}$ perfectly simulates $\mathsf{Hybrid}_0$. 
Hence, we have
\begin{align*}
 &\left\lvert 
 \mathbb{E}_{k \gets \mathcal{K}_{\secp}}[1 \gets \mathsf{Real}] 
 - \mathbb{E}_{\{U_i\} \gets \mu_1} [1 \gets \mathsf{Hybrid}_0] 
 \right\rvert \\
 &= 
 \left\lvert 
 \mathbb{E}_{k \gets \mathcal{K}_{\secp}} [1 \gets \mathcal{B}^{G(k,\cdot,\cdot)}()] 
 - \mathbb{E}_{\{V_i\} \gets \mu_1} [1 \gets \mathcal{B}^{R(\cdot,\cdot)}()] 
 \right\rvert \\
 &\leq \negl(\secp), 
\end{align*}
where we use \cref{eqn:oPRU:GvsR}.
\end{proof}

\begin{proof}[Proof of \cref{lem:oPRU+oPRUE->oPRUF:Hybrids}]
Let $Q$ be the number of queries $\cA$ makes. 
We consider the following intermediate hybrid games between $\mathsf{Hybrid}_j$ and $\mathsf{Hybrid}_{j+1}$, where the oracle modifies the application of $E_{x_{j+1}}$ gradually. 
\begin{itemize}
\item $\mathsf{Hybrid}'_a$ for $a=0,\dots,Q$: Run $\cA$ with an oracle defined as follows: 
\begin{enumerate}
\item Receive $x \in \bit^\ell$, $b \in \bit$, and $|\psi\rangle_{\rA\rB}$. 
\item If $j=0$, choose $V_{\emptyset,i} \gets \mu_1$ for $i\in[n]$. (We treat $x_{1..0} = \emptyset$.) 
\item If $j\geq 1$, a partial string $x_{1..j} = (x_1,\dots,x_j) \in \bit^j$ is new, then store the partial string to $\mathcal{Q}$. 
\begin{itemize}
    \item If $\lvert \mathcal{Q} \rvert \leq a$, then choose $V_{x_{1..j}\|0,i}, V_{x_{1..j}\|1,i} \gets \mu_1$ for $i\in[n]$. 
    Define 
    \[ 
     \mathcal{V}_x \coloneqq E_{x_\ell}\big(E_{x_{\ell-1}}\big( \dots E_{x_{j+2}}\big( \{V_{x_{1..j+1},i}\}_{i\in[n]}\big) \dots \big)\big). 
    \]
    \item If $\lvert \mathcal{Q} \rvert > a$, then choose $V_{x_{1..j},i} \gets \mu_1$ for $i\in[n]$. 
    Define 
    \[ 
     \mathcal{V}_x \coloneqq E_{x_\ell}\big(E_{x_{\ell-1}}\big( \dots E_{x_{j+2}}\big( E_{x_{j+1}}\big( \{V_{x_{1..j},i}\}_{i\in[n]}\big)\big) \dots \big)\big). 
    \]    
\end{itemize}
\item If $b = 0$, return 
$|\psi'\rangle \coloneqq \left[ \left(\mathcal{V}_{x} \right)_\rA \otimes I_\rB \right] |\psi\rangle_{\rA\rB}$; 
otherwise, return $|\psi'\rangle \coloneqq \left[ \left(\mathcal{V}_{x}^{\dagger}\right)_\rA \otimes I_\rB \right] |\psi\rangle_{\rA\rB}$. 
\end{enumerate}
\end{itemize}
By the definition, $\mathsf{Hybrid}'_0 = \mathsf{Hybrid}_j$ and $\mathsf{Hybrid}'_Q = \mathsf{Hybrid}_{j+1}$ hold. 
Thus, what we need to show is for any $a = 0,\dots,Q-1$, we have $\mathsf{Hybrid}'_a$ and $\mathsf{Hybrid}'_{a+1}$ are computationally indistinguishable. 

Let us consider the reduction algorithm $\mathcal{B}$, which receives an oracle access to $\{V_i\}_{i\in [2n]} \gets E(\{U_i\}_{i\in[n]})$ or $\{W_i\}_{i\in[2n]}$ with $U_i,W_i \gets \mu_1$. 
Starting with an oracle access to $\{Y_i\}_{i\in[2n]}$, it simulates the hybrid games $\mathsf{Hybrid}'_a$ or $\mathsf{Hybrid}'_{a+1}$ as follows: 

\begin{itemize}
\item $\mathcal{B}$ runs $\cA$ and simulates the oracle as follows: 
\begin{enumerate}
\item Receive $x \in \bit^\ell$, $b \in \bit$, and $|\psi\rangle_{\rA\rB}$. 
\item If $j=0$, choose $V_{\emptyset,i} \gets \mu_1$ for $i\in[n]$. (We treat $x_{1..0} = \emptyset$.) 
\item If $j\geq 1$, a partial string $x_{1..j} = (x_1,\dots,x_j) \in \bit^j$ is new, then store the partial string to $\mathcal{Q}$. 
\begin{itemize}
    \item If $\lvert \mathcal{Q} \rvert \le a$, then choose $V_{x_{1..j}\|0,i}, V_{x_{1..j}\|1,i} \gets \mu_1$ for $i\in[n]$. 
    Define 
    \[ 
     \mathcal{V}_x \coloneqq E_{x_\ell}\big(E_{x_{\ell-1}}\big( \dots E_{x_{j+2}}\big( \{V_{x_{1..j+1},i}\}_{i\in[n]}\big) \dots \big)\big). 
    \]
    \item If $\lvert \mathcal{Q} \rvert = a+1$, then let $V_{x_{1..j}\|0,i} \coloneqq Y_{i}$ and $V_{x_{1..j}\|1,i} \coloneqq Y_{n+i}$. 
    Define 
    \[ 
     \mathcal{V}_x \coloneqq E_{x_\ell}\big(E_{x_{\ell-1}}\big( \dots E_{x_{j+2}}\big( \{V_{x_{1..j+1},i}\}_{i\in[n]}\big) \dots \big)\big). 
    \]
    \item If $\lvert \mathcal{Q} \rvert > a+1$, then choose $V_{x_{1..j},i} \gets \mu_1$ for $i\in[n]$. 
    Define 
    \[ 
     \mathcal{V}_x \coloneqq E_{x_\ell}\big(E_{x_{\ell-1}}\big( \dots E_{x_{j+2}}\big( E_{x_{j+1}}\big( \{V_{x_{1..j},i}\}_{i\in[n]}\big)\big) \dots \big)\big). 
    \]    
\end{itemize}
\item If $b=0$, return $|\psi'\rangle \coloneqq \left[ \left(\mathcal{V}_{x}\right)_\rA \otimes I_\rB \right] |\psi\rangle_{\rA\rB}$; 
otherwise, return $|\psi'\rangle \coloneqq \left[ \left(\mathcal{V}_{x}^{\dagger}\right)_\rA \otimes I_\rB \right] |\psi\rangle_{\rA\rB}$.
\end{enumerate}
\end{itemize}
It is easy to check that $\mathcal{B}$ perfectly simulates $\mathsf{Hybrid}'_a$ (or $\mathsf{Hybrid}'_{a+1}$, resp.) if its input is $\{V_i\}_{i\in [2n]}$ (or $\{W_i\}_{i\in[2n]}$, resp.). 
Hence, we have
\begin{align*}
 &\left\lvert 
 \mathbb{E}_{k \gets \mathcal{K}_{\secp}} [1 \gets \mathsf{Hybrid}'_a] 
 - \mathbb{E}_{\{U_i\} \gets \mu_1} [1 \gets \mathsf{Hybrid}'_{a+1}] 
 \right\rvert \\
 &\leq 
 \left\lvert \begin{matrix}
 \mathbb{E}_{U_1,\dots,U_n \gets \mu_1, } [\{V_i\}_{i\in[2n]} \gets E(\{U_i\}_{i\in[n]}); 1 \gets \mathcal{B}(\{V_i\}_{i\in[2n]})] \\ 
 - \mathbb{E}_{W_1,\dots,W_{2n} \gets \mu_1} [1 \gets \mathcal{B}(\{W_i\}_{i\in[2n]})] 
 \end{matrix}
 \right\rvert \\
 &\leq \negl(\secp), 
\end{align*}
where we use \cref{eqn:oPRUE:Ext-vs-Ideal}.
\end{proof}
\section{Deferred Proofs in \cref{sec: sep QPRG}}

\subsection{Deferred Proofs of Claims}\label{subsec:sep_deferred_proofs_claims}

\noindent\textit{\cref{claim: PPRUF security}.}
    {\sf Construction A} is a secure $\otimes$PRUF with probability 1 over the above iterative construction of $O$.

\begin{proof}[Proof of \cref{claim: PPRUF security}]
    Fix an oracle QPT adversary $\cA$ against {\sf Construction A}. 
    Let $r=r(\lambda)\ge f(\lambda)$ be a polynomial upper bound on the length of every query that $\cA$ makes to $O$. Then $E_\lambda[\cA]$ depends only on $O[1,r]$.

    Let $S$ be sampled from $\mu_{{\sf Q1U}[O_0]}$. 
    Fix $O_{<i}$ and let $S\gets\mu_{{\sf Q1U}[O_{<i}]}$. 
    In Case~1, we set $O_i=S[a_i,a_{i+1}-1]$. 
    In Case~2, we sample $S$ conditioned on $S$ being bad and again set $O_i=S[a_i,a_{i+1}-1]$.
    Thus, for every event $E$ determined by the oracle on lengths at most $r$,
    \begin{align*}
        \Pr_O[E]
        \le \Pr_S[E]\prod_{i\ge 1:\,a_i\le r} z_i^{-1}
        \le 2^{O(r^2)}\Pr_S[E].
    \end{align*}
The last inequality follows from \cref{eqn: z_i_bound}, since the
$a_i$ are distinct integers.

For sufficiently large $\lambda$, we have $f(\lambda)\ge a_1$.
Applying \cref{eqn: E_lambda_product} with all lengths other than
$f(\lambda)$ fixed and then averaging over those lengths gives
\begin{align*}
    \Pr_O[E_\lambda[\cA]]
    \le 2^{O(r^2)-r^3}
    \le 2^{-\lambda/4}.
\end{align*}
    By the Borel--Cantelli lemma, with probability~$1$, the event
    $E_\lambda[\cA]$ occurs for only finitely many $\lambda$.
    Since there are countably many oracle QPT adversaries, the claim follows.
\end{proof}

\noindent{\textit{\cref{claim: F events}.}}
    Suppose that there is an infinite sequence $(i_j)_{j\in \mathbb N}$ such that $G=H^{(i_j)}$ and $F_{i_j}$ occurs. Then, $G$ is not a secure QPRG with probability 1.
\begin{proof}[Proof of \cref{claim: F events}]
Fix a QPRG candidate $G$ and let $\cA_G$ be the adversary in
\cref{lem: breaking QPRG}. For each $i$ such that $H^{(i)}=G$, let
\[
    D_i=F_i\cap
    \bigl\{ {\sf Adv}_G(O,\cA_G,1^{n_i})<3/4 \bigr\}.
\]
The event $F_i$ is determined by $O_{<i}$. If $F_i$ occurs, then
$O_i$ is sampled as in Case~1, and the experiment at $n_i$ only
uses oracle lengths below $a_{i+1}$. Hence
\cref{lem: breaking QPRG} gives $\Pr[D_i]\le 1/(10i^2)$ for all
sufficiently large $i$.

By the Borel--Cantelli lemma, with probability~$1$, only finitely
many $D_i$ occur. Thus, if $F_i$ occurs for infinitely many $i$
with $H^{(i)}=G$, then $\cA_G$ has advantage at least $3/4$ at
infinitely many parameters $n_i$.
\end{proof}

\noindent\textit{\cref{claim: notF events}.}
    Suppose that there is an infinite sequence $(i_j)_{j\in \mathbb N}$ such that $G=H^{(i_j)}$ and $\lnot F_{i_j}$ occurs. Then, $G$ is not a pseudodeterministic QPRG.
\begin{proof}[Proof of \cref{claim: notF events}]
\cref{claim: no good set} says that for any $j$, the size of
$K_{n_{i_j}}$ of good keys is bounded above by
$1-0.5z = 1-1/\poly(n_{i_j}).$ This means that $G$ cannot be
$(1-\epsilon)$-pseudodeterminism for any negligible $\epsilon$
in \cref{def: QPRG}.
\end{proof}

\subsection{Deferred Proofs of Lemmas}\label{subsec:sep_deferred_proofs}
We prove \cref{lem: classical_bit_independent_Q1HRO,lem: breaking QPRG,lem: security_OPRFs} in this section. Along the way, we introduce several other technical lemmas.

We first state the barrier lemma for unitaries before proving \cref{lem: classical_bit_independent_Q1HRO}.
This lemma says that there is a dimension-independent (of $n_i$ and $k$ where $n_i$ is small) ``barrier'' in the middle of two disjoint subsets of $X$. 
We consider the space of product unitaries
\begin{align}\label{eqn:space_of_product_unitaries}
    X=\mathbb{U}({n_1}) \times ...\times \mathbb{U}({n_k})    
\end{align}
equipped with the corresponding product Haar measure $\mu$. Here, $\mathbb{U}({n})$ denotes the $n$-dimensional unitary space. For two elements $\mathcal U = (U_1,...,U_k)$ and $\mathfrak V = (V_1,...,V_k)$, we define the max-operator distance
\begin{align}
    d_{\infty}(\mathcal U,\mathfrak V) = \max_{i\in [k]} \|U_i-V_i\|_{op}. 
\end{align}
For two subsets $S,T$ of $X$, their distance is naturally defined by $d_{\infty}(S,T) = \inf_{\mathcal U \in S,\mathfrak V \in T} d_\infty(\mathcal U,\mathcal{V})$.

\begin{lemma}[Barrier lemma]\label{lem:barrier}
    Let $X=\mathbb{U}({n_1}) \times ...\times \mathbb{U}({n_k})$.
    Let $A,B \in X$ be two disjoint measurable sets such that $\mu(A),\mu(B) \ge \Gamma$. Suppose that $d_{\infty}(A,B) \ge \Delta$. If $n_i \le n$ for some constant $n$, it holds that
    \begin{align}
        \mu(X \setminus (A\cup B)) \ge c_n \Gamma \Delta
    \end{align}
    where $c_n>0$ is a constant only depending on $n$.
\end{lemma}

The proof of this lemma can be found in \cref{subsec: dg} together with some differential geometry.

\subsubsection{Proof of \cref{lem: classical_bit_independent_Q1HRO}.}

\begin{proof}
    Let $p(\lambda)$ be the polynomial such that $\cA(1^\lambda)$ runs in time $p(\lambda)$. 
    $\cA(1^\lambda)$ only accesses unitaries $U_x$ for $|x|\le p(\lambda)$ in the oracle $S$.
    Let $X=\otimes_{i=1}^k\mathbb{U}({2})$ for $k=O(p\cdot 2^p)$ be the space of product unitaries to define our oracle $S$ up to input length $p$.\footnote{Formally, $X$ and other parameters must depend on $\lambda$, which are implicit in the proof.}
    The space $X$ possesses the corresponding product Haar measure $\mu = \times_{i=1}^{k} \mu_1^{(i)}$.
    For elements $\mathcal U \in X$, we write $O_{\mathcal U}$ to denote any Q1U oracle $S$ whose unitaries coincide with $\mathcal U$ up to length $p$. 
    The other choice of unitaries in $S$ does not affect the output of $\cA$, because the algorithm $\cA$ never accesses the other parts. 
    By abusing the notation, we also write $b_{\mathcal U}$ to denote $b_{S}$.
    
    We define two subsets $Q_0,Q_1\subseteq X$ by
    \begin{align}
        Q_b\eqdef \left\{ \mathcal U\in X :\Pr(\cA^{O_{\mathcal U}}(1^\lambda)\rightarrow b)\geq2/3\right\}\text{ for }b\in\{0,1\}.
    \end{align}
    From~\cref{eqn: condition_removingoracle}, $\mu(X\setminus(Q_0\cup Q_1))\le \epsilon$ holds.

    We will prove the lemma by contradiction.
    Fix $c>0$ to be determined later.
    Suppose that, for all sufficiently large $\lambda$, 
    \begin{align}\label{eqn:barrier_assumption}
    \mu(Q_b)\le 1-(cT+1)\epsilon
    \end{align}
    holds for both $b=0,1$, which means neither of $Q_0$ and $Q_1$ dominates.
    Then it holds that $\mu(Q_b) = \mu(Q_0 \cup Q_1) - \mu(Q_{1-b}) \ge (1-\epsilon) - (1-(cT+1)\epsilon) \ge cT\epsilon =: \Gamma.$
    
    Recall $T$ be the number of queries made by the algorithm $\cA$. 
    Let $\mathcal U,\mathcal U' \in X$.
    By the subadditivity of the diamond norm, we have
    \begin{align}
        \left|\Pr[A^{O_{\mathcal U}}(1^\lambda)\to1] - \Pr[A^{O_{\mathcal U'}}(1^\lambda)\to1]\right| \le T \cdot \|\mathcal O_{\mathcal U} - \mathcal O_{\mathcal U'}
        \|_{\diamond} \le 2T\cdot d_{\infty}(\mathcal U , \mathcal U')
    \end{align}
    where we use, from \cref{eqn: diamond<operator,eqn:operator_norm_maximum},
    \begin{align}\label{eqn: dimond norm bound}
        \|\mathcal O_{\mathcal U} - \mathcal O_{\mathcal U'}\|_{\diamond} \le 2 \|O_{\mathcal U} - O_{\mathcal U'}\|_{op} =2 \max_x \|U_x - U'_x\|_{op} = 2d_{\infty}(\mathcal U,\mathcal U').
    \end{align}
    This implies that for $\mathcal U \in Q_0$ and $\mathcal U' \in Q_1$, it must holds that
    \begin{align}
        d_{\infty}(\mathcal U,\mathcal U') \ge \frac{\left|\Pr[\cA^{O_{\mathcal U}}(1^\lambda)\to1] - \Pr[\cA^{O_{\mathcal U'}}(1^\lambda)\to1]\right|}{2T} \ge \frac{1}{6T}.
    \end{align}
    This means $d_\infty(Q_0,Q_1)$ is at least $\Delta=1/6T$. Given $\mu(Q_0),\mu(Q_1) \ge \Gamma$, the barrier lemma (\cref{lem:barrier}) shows that 
    \begin{align}
     \mu(X\setminus(Q_0\cup Q_1))\ge \Omega(\Delta \Gamma) = \Omega\left(c \epsilon\right).   
    \end{align}
    Choosing large enough $c$, we have $\mu(X\setminus(Q_0\cup Q_1)) > \epsilon$. However, this contradicts \cref{eqn: condition_removingoracle}. This means that \cref{eqn:barrier_assumption} is false for some $c$, i.e., for some $b=0$ or $1$, we have
    \begin{align}
        \Pr_{\mathcal U \gets \mu}\left(b_{\mathcal U}=b\right)\ge 1- (cT+1)\epsilon = 1-O(T\epsilon).
    \end{align}
    This concludes the proof.
\end{proof}

\subsubsection{Proof of \cref{lem: security_OPRFs}.}
\begin{proof}
    Suppose that \cref{eqn: E_lambda} holds.
    By the Borel-Cantelli lemma, $E_\lambda[\cA]$ occurs only finitely many times for any $\cA$, proving the second item. For the last item, we use the union bound:
    \begin{align}
        \Pr[\bigvee\limits_{\lambda:f(\lambda) \in [a,b]} E_\lambda[\cA]] \le \sum_{\lambda \in [a/3,\infty]} \Pr[E_{\lambda}[\cA]]\le\sum_{\lambda =a/3}^{\infty}\frac{1}{2^{\lambda/4}} \le \frac{7}{2^{a/12}}
    \end{align}
    where we use $\{\lambda:f(\lambda) \in [a,b]\} \subset [a/3,\infty]$ because $f(\lambda)=2\lambda+\log_2 n(\lambda) \le 3\lambda$.

    It remains to prove \cref{eqn: E_lambda}.
    Fix the oracle at all lengths other than $f(\lambda)$ and fix the
    other independent oracles. Let $q$ bound the total number of queries that $\cA$ makes to the Q1U oracle and to its challenge oracle.
    Let ${\sf Adv}[\mathcal A,O_{\mathfrak U}]$ be
    \begin{align}\label{eqn: adv_cAOu}
        \Exp_{k\gets \keygen(1^\secp)}[1\gets\cA^{F(k,\cdot,\cdot,\cdot)}(1^\secp)] - 
        \Exp_{\{V_{x,i}\}_{(x,i)\in\bit^\lambda \times [n]}\gets \mu_1}[1\gets\cA^{R(\cdot,\cdot,\cdot)}(1^\secp)]
    \end{align}
    where we omit the oracles $O_{\mathfrak U}$ and $\PSPACE$ in the algorithms. 
    For a fixed $O_{\mathfrak U}$, the event $E_\lambda[\mathcal A]$ denotes $\left | 
                {\sf Adv}[\mathcal A,O_{\mathfrak U}]
            \right | \ge 2^{-\lambda/4}$.

    Let $r=r(\lambda)\ge f(\lambda)$ be a polynomial upper bound on the query lengths, and let $\delta=2^{-\lambda/4}$. We show that,
for all sufficiently large $\lambda$,
\begin{align}\label{eqn: E_lambda_product}
    \Pr_{O^{f(\lambda)}}[E_\lambda[\cA]]\le 2^{-r^3}.
\end{align}
Suppose this is not the case. Sample $L=2^{r^3}$ independent choices of
$O^{f(\lambda)}$. With probability at least $1-e^{-1}$, one of
them gives $\cA$ advantage at least $\delta$ in absolute value.

Let $M=2^{2\lambda}$. Round each Haar unitary at length $f(\lambda)$,
and each Haar unitary in the ideal challenge, to $D_M$ as in the
proof of \cref{lem:conti_to_discrete}. The operator norm error is
$O(1/\sqrt M)$ for each unitary and its inverse. A challenge query
applies at most $n$ such unitaries, so rounding changes
\cref{eqn: adv_cAOu} by $O(qn/\sqrt M)=o(\delta)$ for each choice
of the public oracle. Let $\Delta_j$ denote the difference in
\cref{eqn: adv_cAOu} after rounding for the $j$-th oracle. Then
\[
    \Exp\bigl[\max_{j\in[L]}|\Delta_j|\bigr]
    \ge (1-e^{-1})(\delta-o(\delta)).
\]

We construct an adversary for the PRG game of a random function $H$
with domain $\bit^\lambda$. For each $k$, let $H(k)$ consist of
independent uniform elements of $[M]^4$, one for each
$(j,x,i)\in[L]\times\bit^\lambda\times[n]$. The element indexed
by $(j,x,i)$ specifies the unitary $U_{k\|x\|i}$ in the $j$-th
oracle. The advice gives an index $j$ maximizing $|\Delta_j|$ and
one bit indicating its sign.

Given a challenge $Y$, the adversary runs $\cA$ with the $j$-th
public oracle. It simulates a public query at length $f(\lambda)$
by computing $H(k)$, applying the indicated unitary or its inverse,
and uncomputing $H(k)$. It answers challenge queries using the
unitaries indexed by $(j,x,i)$ in $Y$. Thus $Y=H(K)$ for a uniform
key $K$ gives the real experiment, and an independent uniform $Y$
gives the ideal experiment. Complementing the output when
$\Delta_j<0$ gives distinguishing advantage
$\Exp[\max_j|\Delta_j|]$.

The adversary uses $S=r^3+1$ advice bits and at most $T=2q+2$
queries to $H$. By the nonuniform PRG bound of~\cite{EC:Liu23},
\[
    \Exp\bigl[\max_j|\Delta_j|\bigr]
    =O\left(\frac{T}{2^{\lambda/2}}
       +\left(\frac{ST}{2^\lambda}\right)^{1/3}\right)
    =o(2^{-\lambda/4}),
\]
a contradiction. This proves \cref{eqn: E_lambda_product} and
hence \cref{eqn: E_lambda}.
\end{proof}

\subsubsection{Proof of \cref{lem: breaking QPRG}}
\begin{proof}
    We first show that for most $x$, $H^S$ is not pseudodeterministic only for a small fraction of $S$.
    \begin{claim}
        For at least $(1-(2z)^{0.5})$-fraction of $x$, at most $(2z)^{0.5}$-fraction of $S$ is $x$-bad.
    \end{claim}
    \begin{proof}[Proof of claim]
        Let $I_{S,x}$ be the indicator variable for $S$ being $x$-bad. 
        Recall $S$ is good means that $\Exp_x[I_{S,x}]=\Pr_{x \in \{0,1\}^{n_i}}[S\text{ is }x\text{-bad}] \le z$, the condition says that
        \begin{align}
            \Exp_{S,x}[1-I_{S,x}] \ge \Pr_S[S:\text{ good}] \cdot (1-z)
            \ge 1-2z.
        \end{align}
        By the standard averaging argument,
        the following holds at least $(1-(2z)^{0.5})$-fraction of $x$:
        \begin{align}
            \Exp_{S}[1-I_{S,x}] \ge1-(2z)^{0.5}~\Longleftrightarrow ~\Exp_S [I_{S,x}] \le (2z)^{0.5}
        \end{align}
        which implies that at most $(2z)^{0.5}$-fraction of $S$ is $x$-bad.
    \end{proof}
    We call $x$ satisfying the above claim \emph{semi-deterministic}.
    Recall $H$ runs in polynomial time $p(\lambda)$.
    We consider the following {\sf Preprocessing} given oracle access to $S=\{S^{\lambda}\}$ on the input parameter $n$:
    \begin{enumerate}
        \item For all $\lambda \le a_i (n)$, it runs the process tomography (\cref{thm: process_tomography}) to obtain an approximation $\tilde S^\lambda$ of $S^\lambda$ with parameter $\epsilon=\frac{1}{ 2400 n^2a_i(n)m(n)p(n)}$ and $\delta=\frac{1}{2400 n^2a_i(n) m(n)}$. 
        \item For each $\lambda \in [a_i(n)+1,p(n)],$ it defines an algorithm $\mathcal S_\lambda$ which generates a $1$-qubit $\epsilon_d$-approximate unitary phase-invariant $p(n)$-design described in \cref{lem:efficient_unitary_designs} for $\epsilon_d(n) = \frac1{2000n^2m(n)p(n)\cdot 2^{p(n)}}$. 
        Suppose that $\mathcal S_\lambda$ takes an $m_\lambda$-bit random seed.
        It also samples, for each $\lambda\in[a_i(n)+1,p(n)]$, $2p(n)$-wise independent random functions $\{f_\lambda:\{0,1\}^\lambda \to \{0,1\}^{m_\lambda}\}$.
        \item It defines a new oracle $\hat S=\{\hat S^\lambda\}_\lambda$ as follows:
        \begin{align}
            \hat S^\lambda = \begin{cases}
                \tilde S^\lambda & \text{ if }\lambda \le a_i(n)
                \\
                \sum\limits_{x\in\{0,1\}^{\lambda},b\in\{0,1\}} \ketbra{x,b} \otimes (\mathcal S_\lambda(f_\lambda(x)))^{1-2b}& \text{ if }\lambda\in[a_i(n) +1,p(n)]
                \\
                I&\text{ if }\lambda>p(n)
            \end{cases}
        \end{align}
    \end{enumerate}
    Looking ahead, {\sf Preprocessing} will be the adversary's first step. The following lemma shows the correctness of the simulation of $H^S$ using $\hat S$.

    \begin{lemma}\label{lem: simulation_good}
        Suppose that $S$ is sampled from $\mu_{{\sf Q1U}[O_{<t}]}$.
        For a semi-deterministic $x\in \{0,1\}^{n_i}$, 
        with probability at least $1-(2z)^{0.5}$, there exists an $m$-bit string $y_{S,x}$ such that $\Pr[H^S(x) \to y_{S,x}]\ge 1-1/100i^2$.

        Furthermore, for at least $(1-1/10i^2)$-fraction of $S$, 
        the above $y_{S,x}$ exists and, 
        it holds that 
        \begin{align}
            \Pr_{\hat S \gets {\sf Preprocessing}}\left[\Pr_{H}[H^{\hat S}(1^{n_i},x) \to y_{S,x}]\ge \frac{2}{3}\right ] \ge 1-\frac{1}{10i^2}.
        \end{align}
    \end{lemma}
    This lemma will be proved later.

    We are ready to present the algorithm $\cA_H$ breaking the security of $H$ at the parameter $\lambda=n_i$. 
    
    Let $y$ be the input of the adversary. We first consider $y$ is generated by $H^S$.
    Consider the following attack procedure of $\cA_H$.
    \begin{enumerate}
        \item It runs {\sf Preprocessing} and obtain the description of $\hat S= \{\hat S^\lambda\}_{\lambda}$.
        \item It determines if there exists $x'\in \{0,1\}^{n_i}$ such that
        \begin{align}\label{eqn: search_condition}
            \Pr_H[H^{\hat S}(1^{n_i},x') \to y ] \ge \frac{2}{3}.
        \end{align}
        If it is true, $\cA$ outputs 1. Otherwise, it outputs $0$.
    \end{enumerate}
    \begin{claim}
        Given $\PSPACE$ oracle, $\cA_H$ runs in polynomial time.
    \end{claim}
    \begin{proof}
        In the first step, {\sf Preprocessing}, it runs 1) the process tomography $a_i(n) \le n$ times where $1/\epsilon,1/\delta = \poly(n)$ and 2) generates $O(p(n)$ different $2p(n)$-wise independent functions, which are all done in $\poly(n)$ time. (The designs and oracles are definitional and take no time.)

        Note that \cref{eqn: search_condition} does not involve the oracle $S$ in the second step. Thus $H^{\hat S}=H'$ is an oracle QPT algorithm having access to $\PSPACE$. Enumerating all $x'$ and checking if $\Pr[H'(x)\to y]\ge 2/3$ can be done in polynomial space. Therefore, the overall procedure is done in polynomial time.
    \end{proof}

For each semi-deterministic $x$, let $w_x$ be the string in the
proof of \cref{lem: simulation_good}. Let $d(S)$ be the fraction
of keys $x$ for which $x$ is not semi-deterministic, $S$ is
$x$-bad, or $y_{S,x}\ne w_x$. The first condition holds for at
most a $\sqrt{2z}$-fraction of keys. For each remaining $x$, the
second condition has probability at most $\sqrt{2z}$ over $S$,
and the third has probability at most $1/(100n_i)$ by the union
bound over the $m$ output bits. Hence
\[
    \Exp_S[d(S)]\le 2\sqrt{2z}+\frac{1}{100n_i}=O(1/n_i).
\]
Since $n_{i+1}>n_i^2$, Markov's inequality gives
\[
    \Pr_S\left[d(S)>\frac{1}{100i^2}\right]
    \le 100i^2\Exp_S[d(S)]\le \frac{1}{10i^2}
\]
for all sufficiently large $i$.

Fix $S$ with $d(S)\le 1/(100i^2)$. For every key outside the
fraction counted by $d(S)$, the generator outputs $w_x$ with
probability at least $1-1/(100i^2)$. Moreover, the proof of
\cref{lem: simulation_good} gives
\[
    \Pr_{\hat S\gets{\sf Preprocessing}}
    \left[\Pr_H[H^{\hat S}(1^{n_i},x)\to w_x]\ge 2/3\right]
    \ge 1-\frac{1}{10i^2}.
\]
This probability depends only on $O_{<i}$, since ${\sf Preprocessing}$
queries $S$ only at lengths below $a_i$. Taking $x'=x$ in
\cref{eqn: search_condition}, the acceptance probability on a
generator output is therefore at least
\[
    \left(1-\frac{1}{100i^2}\right)^2
    \left(1-\frac{1}{10i^2}\right)
    \ge 1-\frac{1}{8i^2}.
\]
    
    

    Consider $y$ is from the random $m$-bit string for $m>n_i$. Note that for each $x' \in \{0,1\}^{n_i}$, the number of $y$ satisfying \cref{eqn: search_condition} is at most 1. Therefore, in this case, the probability that $\cA$ outputs 1 is bounded above by $2^{n_i}/2^m \le 1/2$. This implies that, for at least $(1-1/10i^2)$-fraction of $S$,
    \begin{align}
        {\sf Adv}_H(\cA_H,1^{n_i}) \ge 1-\frac{1}{4i^2} \ge \frac{3}{4}.
    \end{align}
    This concludes the proof.
\end{proof}

    \begin{proof}[Proof of \cref{lem: simulation_good}]
        Fix a semi-deterministic $x$. For each $S$ and $j\in[m]$, let
$b_{S,x,j}$ be a most likely output of $H_j^S(1^{n_i},x)$,
breaking ties arbitrarily. With probability at least $1-\sqrt{2z}$
over $S$, the oracle $S$ is not $x$-bad, in which case every
$j\in[m]$ satisfies, which happens with probability $1-(2z)^{0.5}$, for each $j\in[m]$ there exists a bit $b_{S,x,j}$ such that
        \begin{align}
            \Pr[H^S_j(1^{n_i},x)\to b_{S,x,j}]\ge 1-\frac{1}{100mi^2}.
        \end{align}
        Let use write $y_{S,x}:=b_{S,x,1}\|...\|b_{S,x,m}$. By the union bound, we have
        \begin{align}
            \Pr[H^S(1^{n_i},x)\to y_{S,x}]\ge1-\frac{1}{100i^2}
        \end{align}
        which proves the first statement.

        We next show that, with high probability over $S$, $y_{S,x}$ can be obtained using $\hat S$ instead.
        For a semi-deterministic $x$ and $j\in[m]$, it holds that 
        \begin{align}\label{eqn: output_bit_indep_oracle}
            \Pr_{S\gets \mu_{{\sf Q1U}[O_{<i}]}}\left [\Pr[H^S_j(1^{n_i},x)\to b_{S,x,j}]\ge 1-\frac{1}{100mi^2}\right]
            \ge 1-(2z)^{0.5}.
        \end{align}
        By \cref{lem: classical_bit_independent_Q1HRO}, there exists a bit $c_{x,j}$ independent of $S$ such that
        \begin{align}
            \Pr_{S}[c_{x,j}=b_{S,x,j} ] \ge 1-c\cdot p(n_i) \cdot (2z)^{0.5} = 1- \frac{1}{100 mn_i} \ge 1-\frac{1}{100 mi^2}
        \end{align}
        where we plug $z=1/20000 c^2 n_i^2 m(n_i)^2p(n_i)^2$ and
        use $n_i > i^2$ that is easily shown by the induction.
        This implies that for $j\in[m]$,
        \begin{align}
            \Pr_{S\gets \mu_{{\sf Q1U}[O_{<i}]},H}[H^S_j(1^{n_i},x)\to c_{x,j}]\ge 1-\frac{1}{50mi^2}.
        \end{align}
        Let us write $w_x$ to denote $c_{x,1}\|...\|c_{x,m}$. 
        By the union bound, we have
        \begin{align}\label{eqn: output_indep_oracle}
            \Pr_{S\gets \mu_{{\sf Q1U}[O_{<i}]},H}[H^S(1^{n_i},x)\to w_{x}]\ge 1-\frac{1}{50i^2}.
        \end{align}

        For this $x$, the probability over $S$ that $S$ is $x$-bad or
    $y_{S,x}\ne w_x$ is at most
    \[
        \sqrt{2z}+\frac{1}{100n_i}\le \frac{1}{10i^2}
    \]
    for all sufficiently large $i$, by the union bound over $j\in[m]$.
    Since ${\sf Preprocessing}$ queries $S$ only at lengths below $a_i$,
    the distribution of $\hat S$ depends only on $O_{<i}$. It therefore
    suffices to show that
        \begin{align}\label{eqn: target_equation}
            \Pr_{\hat S\gets \textsf{Preprocessing},H}[H^{\hat S}(1^{n_i},x) \to w_x]\ge 1-\frac{1}{30i^2}
        \end{align}
        which gives, by the standard averaging argument, that
        \begin{align}
            \Pr_{\hat S\gets \textsf{Preprocessing}}\left[\Pr_{H}[H^{\hat S}(1^{n_i},x) \to w_x]\ge \frac{2}{3}\right]\ge1-\frac{1}{10i^2}.
        \end{align}
        This is the final statement.


        It remains to prove \cref{eqn: target_equation}.
        We consider the intermediate oracle $S_{1}=\{\hat S_1^\lambda\}_\lambda$ as follows:
        \begin{align}
            S_1^\lambda = \begin{cases}
                S^\lambda & \text{ if }\lambda \le a_i
                \\
                \sum\limits_{x\in\{0,1\}^{\lambda},b\in\{0,1\}} \ketbra{x,b} \otimes (\mathcal S_\lambda(f_\lambda(x)))^{1-2b}& \text{ if }\lambda\in[a_i +1,p(n_i)]
                \\
                I&\text{ if }\lambda>p(n_i)
            \end{cases}
        \end{align}
        and we will show that, for all $j\in [m]$,
        \begin{align}\label{eqn: replacing_design}
            \Pr_{S_1,H}[H^{S_1}_j(1^{n_i},x)\to c_{x,j}]\ge 1-\frac{1}{40mi^2}.
        \end{align}
        As $2p(n_i)$-wise independent hash function is perfectly indistinguishable from the random oracle \cite{C:Zhandry12}, we can regard $f_\lambda$ above as a random function. For each $x\in \{0,1\}^\lambda$, $\mathcal S_\lambda(f_\lambda(x))$ is a sample from the unitary design, thus \cref{lem:efficient_unitary_designs} implies that the error by replacing $U_x$ to $\mathcal S_\lambda(f_\lambda(x))$ is bounded by $\epsilon_d=\frac1{2000m p(n_i)\cdot 2^{p(n_i)}n_i^2}$. As the number of $x\in \{0,1\}^\lambda$ for $\lambda \in [a_i(n_i)+1,p(n_i)]$ is bounded by $p(n_i)\cdot 2^{p(n_i)}$, the overall error is bounded by $\frac1{2000mn_i^2} \le \frac1{2000mi^2}$. 
        Comparing $H^S$ in \cref{eqn: output_indep_oracle} and $H^{S_1}$,
        we prove \cref{eqn: replacing_design}.

        Finally, we compare $S_1$ and $\hat S$. 
        Except with probability at most $a_i\delta=1/(2400mn_i^2)$,
        process tomography gives an $\epsilon$-approximation of $S^\lambda$
        in diamond norm for every $\lambda<a_i$.
        In that case, by the subadditivity of the diamond norm, the error is bounded by $a_i \cdot p(n_i) \cdot \epsilon =\frac 1{2400mn_i^2} \le \frac 1{2400mi^2}$. Comparing \cref{eqn: replacing_design}, this gives
        \begin{align}
            \Pr_{\hat S,H}[H^{\hat S}_j(1^{n_i},x)\to c_{x,j}]\ge 1-\frac{1}{30mi^2}.
        \end{align}
        This proves \cref{eqn: target_equation}.
    \end{proof}




\subsection{Barrier Lemma and Differential Geometry}\label{subsec: dg}
We first consider the alternative barrier lemma based on the Cheeger constant on the Riemannian manifold.

For a smooth manifold $M$, a \emph{Riemannian metric} $g$ on $M$ assigns to each point $ p\in M$ a positive-definite symmetric bilinear form $g_p:T_pM \times T_pM \to \mathbb R$, where $T_pM$ denotes the tangent space at $p$. 
We call $(M,g)$ a \emph{Riemannian manifold}, which gives the corresponding \emph{geodesic distance} $d_g.$\footnote{We never use \emph{metric} to denote distances to avoid the confusion.}

\paragraph{Cheeger isoperimetric constant.}
    For a measurable set $E \subset M$, define the open $r$-neighborhood and the upper boundary measure (or \emph{area}) $\mu^+$ of $E$ by
    \begin{align}
        E[r]:=\left\{
            p \in M: d_g(p,E)<r
        \right\}~\text{ and }~\mu^+(E) := \liminf_{t\downarrow 0}\frac{\mu(E[t])-\mu(E)}{t}.
    \end{align}
    The Cheeger isoperimetric constant is then defined by
    \begin{align}
        h_M := \inf_{E:0<\mu(E)<1} \frac{\mu^+(E)}{\min(\mu(E),1-\mu(E))}.
    \end{align}
    This in particular implies that
    \begin{align}\label{eqn:Cheeger_lower}
        \mu^+(E) \ge h_M \cdot \min(\mu(E),1-\mu(E)).
    \end{align}

The Cheeger version of the barrier lemma is stated as follows.
Note some differences between this lemma for $X=\mathbb{U}(n_1)\times ...\times \mathbb{U}(n_k)$ and \cref{lem:barrier}. The above lemma uses the geodesic distance $d_g$ induced by the Riemannian metric (to be specified later), not the max-operator distance. We also need to show the dimension-independent lower bound $h_X \ge c_n>0$ given $n_i \le n$.

After proving this lemma, we show how to connect the two barrier lemmas.
We first discuss the relation between two distances in the product space, and establish a lemma sufficient to show $h_X \ge c_n>0$ assuming some technical condition on the Ricci curvature. At the end of this section, we explicitly study the natural Riemannian metric in $\mathbb {SU}(n)$ and show that such a condition holds in $\mathbb {SU}(n)$ with that metric.

\begin{lemma}\label{lem:barrier_Cheeger}
    Let $(M,g,\mu)$ be a Riemannian manifold with the probabilistic measure $\mu$. 
    Let $A,B \in M$ be two disjoint measurable sets such that $\mu(A),\mu(B) \ge \Gamma$. Suppose that $d_{g}(A,B) \ge \Delta$. 
    Then, the following holds:
    \begin{align}\label{eqn: gen_barrier}
        \mu(M \setminus (A\cup B)) \ge h_M\Gamma \Delta.
    \end{align}
\end{lemma}
\begin{proof}[Proof of \cref{lem:barrier_Cheeger}]
    Define $v(r):=\mu(A[r])$. For $0\le r <\Delta$, the sets $A[r]$ and $B$ is disjoint, which shows
    \begin{align}\label{eqn:v_lower_bound}
        v(r) = \mu(A[r]) \ge \mu(A) \ge \Gamma, ~~~
        1-v(r) = \mu (M \setminus A[r]) \ge \mu(B) \ge \Gamma.
    \end{align}
    We assume that $v$ is differentiable.\footnote{The proof without this assumption is given in \cite{BHMV25}. We omit this detail to simplify the analysis.} This gives that $v'(r)=\mu^+(A[r])$ holds for all $0\le r<\Delta$. 
    From \cref{eqn:Cheeger_lower} and \cref{eqn:v_lower_bound}, we have
    \begin{align}
        v'(r) = \mu^+(A[r]) \ge h_M \cdot \min(\mu(A[r]),1-\mu(A[r])) \ge h_M \Gamma.
    \end{align}
    Noting that $A[\Delta] \setminus A \subset M\setminus(A\cup B)$, integrating $v'$ over $[0,\Delta]$ shows the lower bound of $\mu(M\setminus(A\cup B)) $ by
    \begin{align}
        \mu(A[\Delta] \setminus A) = v(\Delta) - v(0) = \int_{0}^{\Delta} v'(r) dr \ge \int_{0}^{\Delta}  h_M \Gamma dr = h_M \Gamma \Delta.
    \end{align}
    This completes the proof.
\end{proof}


\paragraph{Distances in the product space of $\mathbb{U}(n)$.}
We describe the distances in the product space $X=\mathbb{U}(n_1)\times ...\times \mathbb{U}(n_k)$ and their relations. The detailed explanation of the Riemannian manifold structure at the end of this section.
A canonical metric $g_i=g_{\mathbb{U}(n_i)}$ for $\mathbb{U}(n_i)$ is known to be induced by the Hilbert-Schmidt inner product $\langle A,B \rangle_{HS} = {\rm Re} \Tr(B^* A)$. 
It is known \cite[Lemma 1.3]{Mec19} that the geodesic distance $d_{g_i}$ induced by $g_i$ is lower bounded by the operator distance
\begin{align}\label{eqn: dg_bound_by_op}
    d_{g_i} (U,V) \ge d_{HS}(U,V) = \|U-V\|_{F} \ge \|U-V\|_{op}
\end{align}
where $d_{HS}$ is the Hilbert-Schmidt distance and $\|\cdot\|_F$ is the Frobenius norm.

As the Riemannian manifold, the product space $X=\mathbb{U}(n_1)\times ...\times \mathbb{U}(n_k)$ possesses 
the geodesic distance for $\mathcal U=(U_1,...,U_k), \mathcal V=(V_1,...,V_k) \in X$ is 
\begin{align}
    d_g(\mathcal U,\mathcal V) = \sqrt{\sum_{i=1}^k d_{g_i} (U_i,V_i)^2}
\end{align}
which is induced by the Riemannian metric $g=\oplus_{i\in[k]} g_i$.

By \cref{eqn: dg_bound_by_op}, we have
\begin{align}\label{eqn: dinf_bound_by_dg}
    d_\infty(\mathcal U,\mathcal V) 
    = \max_{i\in [k]} \|U_i-V_i\|_{op} \le 
    \max_{i\in [k]} d_{g_i}(U_i,V_i)  \le
    \sqrt{\sum_{i=1}^k d_{g_i} (U_i,V_i)^2} =d_g(\mathcal U,\mathcal V) 
\end{align}
which ensures that the condition $d_\infty(A,B) \ge \Delta$ implies 
$d_g(A,B) \ge \Delta$. This allows us to use \cref{lem:barrier_Cheeger} to prove \cref{lem:barrier}.

\paragraph{Cheeger constant bounds in the product spaces.}
We outline the proof of the following lemma, with the relevant notions.
\begin{lemma}\label{lem: product_space_Cheeger}
    Let $(M_1,g_1),...,(M_k,g_k)$ be Riemannian manifolds. 
    Let $X$ be the product Riemannian manifold $M_1 \times ...\times M_k$.
    Suppose that $\Ric_{M_i}\ge 0$ for each $i$. Then, it holds that
    \begin{align}
        h_X \ge \frac{1}{2\sqrt{10}}\min_i h_{M_i}.
    \end{align}
    where $h_X$ and $h_{M_i}$ are the Cheeger constants of $X$ and $M_i$, respectively.
\end{lemma}
\begin{proof}
We use the following notions and facts in a black-box way. 
The \emph{Laplace-Beltrami operator} $-\Delta$, which is defined uniquely for each Riemannian manifold, is the divergence of gradient: $-\Delta f = -{\sf div}(\nabla f)$ where $\nabla$ is the gradient operator. It is well-known that the eigenvalues of $-\Delta$ are nonnegative, and for a connected compact space, $0$ is an eigenvalue with multiplicity 1.\footnote{To see this, suppose that $f$ is an eigenfunction with eigenvalue $\lambda$, i.e., $-\Delta f=\lambda f$. Then, by multiplying $f$ and integrating, we have \begin{align}
\lambda \int_M |f|^2 dV = \int_M -\Delta f \cdot f dV = \int_M |\nabla f|^2 dV \ge 0.    
\end{align} Further, if $\lambda=0$, we have $\nabla f\equiv 0$, making $f$ constant function. Thus, the multiplicity of $0$ is 1.
}

The \emph{first nonzero eigenvalue} of the Laplace-Beltrami operator, which always exists except for the point space, is denoted by $\lambda_1(M)$.
It is know that\footnote{It can be shown using the two facts: 1) non-negativity of the eigenvalues, and 2) any eigenvalue of the product space $M\times N$ is represented by the sum of two eigenvalues from $M$ and $N$ (See, e.g. \cite[Section 4.6]{Can13}).}
\begin{align}\label{eqn: first_eigen_product_manifold}
    \lambda_1(M_1 \times ...\times M_k) = \min_{i\in [k]} (\lambda_1(M_i)).
\end{align}
Cheeger's inequality~\cite{Che70} gives the upper bound of $h_M$ in terms of $\lambda_1(M)$:
\begin{align}\label{eqn: Cheeger inequality}
    h_M \le 2 \sqrt{\lambda_1(M)}.
\end{align}

Another uniquely defined notion on a Riemannian manifold is
the \emph{Ricci curvature tensor} $\Ric$. 
For the space $X$, it gives a symmetric bilinear form $\Ric_p: T_pX\times T_pX \to \mathbb R$ for each point $p\in X$. 
In the product of Riemannian manifolds $X=M_1 \times ... \times M_k$,
let $p=(p_1,...,p_k)\in X$ a point and ${\bf v}=(v_1,...,v_k) \in T_{p}X$ the tangent vector, the Ricci curvature satisfies
\begin{align}\label{eqn:Ricci_product}
	\Ric_p^X({\bf v},{\bf v}) = \sum_{i=1}^k {\Ric}_{p_i}^{M_i} (v_i,v_i).
\end{align}
This shows that, if the Ricci curvature on $M_i$ is nonnegative for all $i$, i.e., 
$\Ric^{M_i}_{p_i}(v_i,v_i)\ge 0 $ for all $v_i$, $p_i\in M_i$ and $i$, then the Ricci curvature on the product space is also nonnegative.

If the Ricci curvature is nonnegative, a special version of Buser's inequality~\cite{Bus82}\footnote{The original version says $\lambda_1\le 2a(n-1)h_M + 10h_M^2$ given the condition $\Ric\ge -(n-1)a^2$.} shows the lower bound of $h_M$ in terms of $\lambda_1$ as follows:
\begin{align}\label{eqn: Buser inequality}
    h_M \ge \sqrt{\frac{\lambda_1(M)}{10}}>0.
\end{align}

Now we are ready to prove the lemma. The condition $\Ric_{M_i} \ge 0$ gives $\Ric_{X} \ge 0$, then we have
\begin{align}
    h_X \ge \sqrt{\frac{\lambda_1(X)}{10}} =  
    \sqrt{\frac{\min_i\lambda_1(M_i)}{10}}\ge \frac{\min_i h_{M_i}}{2\sqrt{10}}
\end{align}
where we use \cref{eqn: Buser inequality} in the first inequality, \cref{eqn: first_eigen_product_manifold} in the middle equality, and \cref{eqn: Cheeger inequality} in the last inequality. This proves the lemma.
\end{proof}

\paragraph{Riemannian metric and Ricci curvature in $\mathbb{U}(n)$.}
Finally, we explain the Riemannian metric in $\mathbb{U}(n)$ in a bit of detail, and prove the non-negativity of the Ricci curvature of $\mathbb{U}(n)$. 
Let $\mathfrak{u}:=\{X \in \mathbb C^{n\times n}: X^*=-X\}$ be the set of skew-Hermitian matrices.
With the standard Euclidean geometry, the tangent space at $U \in \mathbb{U}(n)$ is
\begin{align}
    T_U \mathbb{U}(n) = \left\{
        UX:X \in \mathfrak {u}(n)
    \right\}
\end{align}
with the constraint $U^*U=I$. The Hilbert-Schmidt inner product $\langle X,Y\rangle_{HS}={\rm Re}\Tr(X^*Y)$ gives the Riemannian metric $g_U$ by the left translation:
\begin{align}
    g_U(UX,UY) := \langle X,Y\rangle_{HS}= {\rm Re}\Tr(X^*Y)
\end{align}
for $X,Y \in \mathfrak {u}(n)$,
or equivalently, $g_U(X,Y)={\rm Re}\Tr((U^*X)^*(U^*Y))$ for $X,Y \in T_U \mathbb{U}(n)$.
By simple calculation, for $U,V \in \mathbb{U}(n)$ and $A,B \in T_U \mathbb{U}(n)$,
the Riemannian metric
$g_{VU}(VA,VB)$ is computed by
\begin{align}
    {\rm Re}\Tr(((VU)^* VA)^* ((VU)^* VB)) ={\rm Re}\Tr((U^* A)^* (U^* B)) = g_U(A,B).
\end{align}
Similarly, we have $g_{UV}(AV,BV)=g_U(A,B)$. This gives the following claim.
\begin{claim}
    $g$ is bi-invariant, i.e., $g_{VU}(VA,VB)=g_U(A,B)=g_{UV}(AV,BV)$ holds for $U,V \in \mathbb{U}(n)$ and $A,B \in T_U \mathbb{U}(n)$.
\end{claim}
Let $E_1,...,E_m$ be any orthonormal basis of $T_U \mathbb{U}(n)$. The Ricci curvature for $X,Y \in T_U \mathbb{U}(n)$ at $U\in \mathbb{U}(n)$ can be written as
\begin{align}
    \Ric_U(X,Y)=\sum_{i=1}^m \langle R_U(E_i,X)Y,E_i\rangle
\end{align}
for the Riemann curvature $R$.
For the bi-invariant metric, it is known that $\langle R_U(E_i,X)X,E_i\rangle=\frac{1}4 \|[X,E_i]\|^2$ (See e.g. \cite[Proposition 2.26]{AB15}). Plugging this, we have
\begin{align}\label{eqn: Ricci_nonnegative}
    \Ric_U(X,X)=\sum_{i=1}^m \langle R_U(E_i,X)X,E_i\rangle = \sum_{i=1}^m \frac{\|[X,E_i]\|^2}{4} \ge 0.
\end{align}
This proves the non-negativity of the Ricci curvature of $\mathbb{U}(n)$.

\paragraph{Summary of proof.}
We summarize the proof of \cref{lem:barrier}. Consider $X=\mathbb{U}(n_1)\times ...\times \mathbb{U}(n_k)$ together with the natural Riemannian manifold structure.
We can apply \cref{lem:barrier_Cheeger} because of the non-negativeness of Ricci curvatures shown in \cref{eqn: Ricci_nonnegative}. Also, \cref{eqn: dinf_bound_by_dg} shows that the original condition $d_\infty(A,B) \ge \Delta$ implies $d_{g}(A,B)$.
Finally, $h_X \ge \frac1{2\sqrt{10}}\min_i h_{\mathbb{U}(n_i)}$ holds by \cref{lem: product_space_Cheeger}. As $n_i \le n$ for a constant $n$, we can choose
\begin{align}
    c_n  = \min_{i\in [2,n]} \frac{1}{2\sqrt{10}} h_{\mathbb{U}(i)},
\end{align}
which is a positive constant, where the positivity of $h_{\mathbb{U}(i)}$ is proven in \cref{eqn: Buser inequality}.
\fi

\end{document}